\documentclass[screen=true, nonacm=true, sigplan]{acmart}
\usepackage[utf8]{inputenc}
\usepackage[T1]{fontenc}

\newcommand{\packageGraphicx}{\usepackage{graphicx}}
\newcommand{\packageHyperref}{\usepackage{hyperref}}
\newcommand{\renewrmdefault}{\renewcommand{\rmdefault}{ptm}}
\newcommand{\packageRelsize}{\usepackage{relsize}}
\newcommand{\packageAmsmath}{\usepackage{amsmath}}
\newcommand{\packageMathabx}{\usepackage{mathabx}}
\newcommand{\packageWasysym}{
  \let\leftmoon\relax \let\rightmoon\relax \let\fullmoon\relax \let\newmoon\relax \let\diameter\relax
  \usepackage[nointegrals]{wasysym}}
\newcommand{\packageTxfonts}{
  \let\widering\relax
  \let\oldwidebar\widebar
  \let\widebar\relax
  \usepackage{newtxmath}
  \ifx\widebar\relax
    \let\widebar\oldwidebar
  \fi
}
\newcommand{\packageTextcomp}{\usepackage{textcomp}}
\newcommand{\packageFramed}{\usepackage{framed}}
\newcommand{\packageHyphenat}{\usepackage[htt]{hyphenat}}
\newcommand{\packageColor}{\usepackage[usenames,dvipsnames]{color}}
\newcommand{\doHypersetup}{\hypersetup{bookmarks=true,bookmarksopen=true,bookmarksnumbered=true}}
\newcommand{\packageTocstyle}{}
\newcommand{\packageCJK}{\IfFileExists{CJK.sty}{\usepackage{CJK}}{}}
\renewcommand\packageColor\relax
\renewcommand\packageTocstyle\relax
\renewcommand\packageMathabx{\ifx\bigtimes\undefined \usepackage{mathabx} \else \relax \fi}
\renewcommand\packageTxfonts\relax

\renewcommand{\renewrmdefault}{}

\packageGraphicx
\packageHyperref
\renewrmdefault
\packageRelsize
\packageAmsmath
\packageMathabx
\packageWasysym
\packageTxfonts
\packageTextcomp
\packageFramed
\packageHyphenat
\packageColor
\doHypersetup
\packageTocstyle
\packageCJK

\newcommand{\sectionNewpage}{}

\newcommand{\preDoc}{}
\newcommand{\postDoc}{}

\newcommand{\BookRef}[2]{\emph{#2}}
\newcommand{\ChapRef}[2]{\SecRef{#1}{#2}}
\newcommand{\SecRef}[2]{section~#1}
\newcommand{\PartRef}[2]{part~#1}
\newcommand{\BookRefUC}[2]{\BookRef{#1}{#2}}
\newcommand{\ChapRefUC}[2]{\SecRefUC{#1}{#2}}
\newcommand{\SecRefUC}[2]{Section~#1}
\newcommand{\PartRefUC}[2]{Part~#1}

\newcommand{\BookRefLocal}[3]{\hyperref[#1]{\BookRef{#2}{#3}}}
\newcommand{\ChapRefLocal}[3]{\hyperref[#1]{\ChapRef{#2}{#3}}}
\newcommand{\SecRefLocal}[3]{\hyperref[#1]{\SecRef{#2}{#3}}}
\newcommand{\PartRefLocal}[3]{\hyperref[#1]{\PartRef{#2}{#3}}}
\newcommand{\BookRefLocalUC}[3]{\hyperref[#1]{\BookRefUC{#2}{#3}}}
\newcommand{\ChapRefLocalUC}[3]{\hyperref[#1]{\ChapRefUC{#2}{#3}}}
\newcommand{\SecRefLocalUC}[3]{\hyperref[#1]{\SecRefUC{#2}{#3}}}
\newcommand{\PartRefLocalUC}[3]{\hyperref[#1]{\PartRefUC{#2}{#3}}}

\newcommand{\BookRefUN}[1]{\BookRef{}{#1}}

\newcommand{\SecRefUN}[1]{``#1''}

\newcommand{\BookRefLocalUN}[2]{\hyperref[#1]{\BookRefUN{#2}}}

\newcommand{\SecRefLocalUN}[2]{\hyperref[#1]{\SecRefUN{#2}}}

\newcommand{\SectionNumberLink}[2]{\hyperref[#1]{#2}}

\newcommand{\planetName}[1]{PLane\hspace{-0.1ex}T}

\makeatletter
\def\empty@finalstrut#1{%
  \unskip\ifhmode\nobreak\fi\vrule\@width\z@\@height\z@\@depth\z@}
\def\no@strut{\global\setbox\@arstrutbox\hbox{%
    \vrule \@height\z@
           \@depth\z@
           \@width\z@}%
    \gdef\@endpbox{\empty@finalstrut\@arstrutbox\par\egroup\hfil}%
}%
\def\yes@strut{\global\setbox\@arstrutbox\hbox{%
    \vrule \@height\arraystretch \ht\strutbox
           \@depth\arraystretch \dp\strutbox
           \@width\z@}%
    \gdef\@endpbox{\@finalstrut\@arstrutbox\par\egroup\hfil}%
}%
\def\@mkpream#1{\@firstamptrue\@lastchclass6
  \let\@preamble\@empty\def\empty@preamble{\add@ins}%
  \let\protect\@unexpandable@protect
  \let\@sharp\relax\let\add@ins\relax
  \let\@startpbox\relax\let\@endpbox\relax
  \@expast{#1}%
  \expandafter\@tfor \expandafter
    \@nextchar \expandafter:\expandafter=\reserved@a\do
       {\@testpach\@nextchar
    \ifcase \@chclass \@classz \or \@classi \or \@classii \or \@classiii
      \or \@classiv \or\@classv \fi\@lastchclass\@chclass}%
  \ifcase \@lastchclass \@acol
      \or \or \@preamerr \@ne\or \@preamerr \tw@\or \or \@acol \fi}
\def\@addamp{%
  \if@firstamp
    \@firstampfalse
    \edef\empty@preamble{\add@ins}%
  \else
    \edef\@preamble{\@preamble &}%
    \edef\empty@preamble{\expandafter\noexpand\empty@preamble &\add@ins}%
  \fi}
\newif\iftw@hlines \tw@hlinesfalse
\def\@xhline{\ifx\reserved@a\hline
               \tw@hlinestrue
             \else\ifx\reserved@a\Hline
               \tw@hlinestrue
             \else
               \tw@hlinesfalse
             \fi\fi
      \iftw@hlines
        \aftergroup\do@after
      \fi
      \ifnum0=`{\fi}%
}
\def\do@after{\emptyrow[\the\doublerulesep]}
\def\emptyrow{\noalign\bgroup\@ifnextchar[\@emptyrow{\@emptyrow[\z@]}}
\def\@emptyrow[#1]{\no@strut\gdef\add@ins{\vrule \@height\z@ \@depth#1 \@width\z@}\egroup%
\empty@preamble\\
\noalign{\yes@strut\gdef\add@ins{\vrule \@height\z@ \@depth\z@ \@width\z@}}%
}
\def\tabrow#1{\noalign\bgroup\@ifnextchar[{\@tabrow{#1}}{\@tabrow{#1}[]}}
\def\@tabrow#1[#2]{\no@strut\egroup#1\ifx.#2.\\\else\\[#2]\fi\noalign{\yes@strut}}
\def\endpltstabular{\crcr\egroup\egroup \egroup}
\expandafter \let \csname endpltstabular*\endcsname = \endpltstabular
\def\pltstabular{\let\@halignto\@empty\@pltstabular}
\@namedef{pltstabular*}#1{\def\@halignto{to#1}\@pltstabular}
\def\@pltstabular{\leavevmode \bgroup \let\@acol\@tabacol
   \let\@classz\@tabclassz
   \let\@classiv\@tabclassiv \let\\\@tabularcr\@stabarray}
\def\@stabarray{\m@th\@ifnextchar[\@sarray{\@sarray[c]}}
\def\@sarray[#1]#2{%
  \bgroup
  \setbox\@arstrutbox\hbox{%
    \vrule \@height\arraystretch\ht\strutbox
           \@depth\arraystretch \dp\strutbox
           \@width\z@}%
  \@mkpream{#2}%
  \edef\@preamble{%
    \ialign \noexpand\@halignto
      \bgroup \@arstrut \@preamble \tabskip\z@skip \cr}%
  \let\@startpbox\@@startpbox \let\@endpbox\@@endpbox
  \let\tabularnewline\\%
    \let\@sharp##%
    \set@typeset@protect
    \lineskip\z@skip\baselineskip\z@skip
    \@preamble}

\makeatother

\newlength{\stabLeft}

\newcommand{\atItemizeStart}[0]{\addtolength{\stabLeft}{\labelsep}
                                \addtolength{\stabLeft}{\labelwidth}}

\newenvironment{SingleColumn}{\begin{list}{}{\topsep=0pt\partopsep=0pt%
\listparindent=0pt\itemindent=0pt\labelwidth=0pt\leftmargin=0pt\rightmargin=0pt%
\itemsep=0pt\parsep=0pt}\item}{\end{list}}

\newcommand{\Sendabbrev}[1]{#1\@}

\newcommand{\SCodePreSkip}{\vskip\abovedisplayskip}
\newcommand{\SCodePostSkip}{\vskip\belowdisplayskip}

\newcommand{\SVInsetPreSkip}{\vskip\abovedisplayskip}
\newcommand{\SVInsetPostSkip}{\vskip\belowdisplayskip}

\newcommand{\titleAndVersionAndAuthors}[3]{\title{#1\\{\normalsize \SVersionBefore{}#2}}\author{#3}\maketitle}

\newcommand{\titleAndEmptyVersionAndAuthors}[3]{\title{#1}\author{#3}\maketitle}

\newcommand{\SAuthor}[1]{#1}
\newcommand{\SAuthorSep}[1]{\qquad}
\newcommand{\SVersionBefore}[1]{Version }

\newcommand{\SNumberOfAuthors}[1]{}

\let\SOriginalthesubsection\thesubsection
\let\SOriginalthesubsubsection\thesubsubsection

\newcommand{\SNextTitlePlain}[1]{\def\theNextTitlePlain{#1}}
\newcommand{\STexOrPDFTitle}[1]{\texorpdfstring{#1}{\theNextTitlePlain}}

\newcommand{\Ssection}[2]{\section[\STexOrPDFTitle{#1}]{#2}\let\thesubsection\SOriginalthesubsection}
\newcommand{\Ssubsection}[2]{\subsection[\STexOrPDFTitle{#1}]{#2}\let\thesubsubsection\SOriginalthesubsubsection}

\newcommand{\Ssubsubsectionstar}[1]{\subsubsection*{#1}}

\newcommand{\Ssubsubsectionstarx}[2]{\Ssubsubsectionstar{#2}\phantomsection\addcontentsline{toc}{subsubsection}{\STexOrPDFTitle{#1}}}

\newcounter{GrouperTemp}

\newcommand{\Snolinkurl}[1]{\nolinkurl{#1}}

\newcommand{\SAuthorinfo}[4]{#1}
\newcommand{\SAuthorPlace}[1]{#1}
\newcommand{\SAuthorEmail}[1]{#1}

\newcommand{\SConferenceInfo}[2]{}
\newcommand{\SCopyrightYear}[1]{}
\newcommand{\SCopyrightData}[1]{}
\newcommand{\Sdoi}[1]{}

\newcommand{\SCategory}[3]{}
\newcommand{\SCategoryPlus}[4]{}
\newcommand{\STerms}[1]{}
\newcommand{\SKeywords}[1]{}

\newcommand{\AutobibLink}[1]{\color{ACMPurple}{#1}}
\IfFileExists{needspace.sty}{%
  \usepackage{needspace}%
}{%
  \providecommand{\Needspace}[1]{}%
}

\newenvironment{AutoBibliography}
  {\begin{small}}
  {\end{small}}

\newcount\AutobibNeedlines
\newcommand{\AutobibEntrySetup}{}

\newlength{\ABindent}
\newlength{\AutobibParindent}
\newlength{\AutobibNumberWidth}
\newenvironment{Autobibentry}{%
  \par
  \ifnum\AutobibNeedlines>0
    \Needspace{\AutobibNeedlines\baselineskip}%
  \fi
  \begin{list}{}{%
    \setlength{\leftmargin}{\ABindent}%
    \setlength{\rightmargin}{0pt}%
    \setlength{\itemindent}{-\ABindent}%
    \setlength{\listparindent}{\AutobibParindent}%
    \setlength{\labelwidth}{0pt}%
    \setlength{\labelsep}{0pt}%
    \setlength{\topsep}{0pt}%
    \setlength{\partopsep}{0pt}%
    \setlength{\parsep}{0pt}%
    \setlength{\itemsep}{0pt}%
  }%
  \AutobibEntrySetup
  \item\relax
  \ignorespaces
}{%
  \end{list}%
  \addvspace{1ex}%
}

\newcommand{\Autobibtarget}[1]{\phantomsection#1}
\newcommand{\Autobibref}[1]{#1}
\providecommand{\AutobibLink}[1]{#1}

\newcommand{\pseudodoi}[1]{#1}

\providecommand{\BibtexGroup}[1]{{#1}}

\newcommand{\NoteBox}[1]{\footnote{#1}}
\newcommand{\NoteContent}[1]{#1}

\newcommand{\FootnoteRef}[1]{}

\newcommand{\FootnoteTarget}[1]{}

\newcommand{\FootnoteBlockContent}[1]{}

\renewcommand{\titleAndVersionAndAuthors}[3]{\title{#1}#3\maketitle}
\renewcommand{\titleAndEmptyVersionAndAuthors}[3]{\titleAndVersionAndAuthors{#1}{#2}{#3}}

\def\SAuthor#1{\SAutoAuthor#1\SAutoAuthorDone{#1}}
\def\SAutoAuthorDone#1{}
\def\SAutoAuthor{\futurelet\next\SAutoAuthorX}
\def\SAutoAuthorX{\ifx\next\SAuthorinfo \let\Snext\relax \else \let\Snext\SToAuthorDone \fi \Snext}
\def\SToAuthorDone{\futurelet\next\SToAuthorDoneX}
\def\SToAuthorDoneX#1{\ifx\next\SAutoAuthorDone \let\Snext\SAddAuthorInfo \else \let\Snext\SToAuthorDone \fi \Snext}
\newcommand{\SAddAuthorInfo}[1]{\SAuthorinfo{#1}{}{}}

\renewcommand{\SAuthorinfo}[4]{\author{#1}#2#3#4}
\renewcommand{\SAuthorSep}[1]{}

\renewcommand{\SAuthorPlace}[1]{\affiliation{#1}}
\renewcommand{\SAuthorEmail}[1]{\email{#1}}

\renewcommand{\SConferenceInfo}[2]{\conferenceinfo{#1}{#2}}
\renewcommand{\SCopyrightYear}[1]{\copyrightyear{#1}}
\renewcommand{\SCopyrightData}[1]{\copyrightdata{#1}}

\renewcommand{\SCategory}[3]{\category{#1}{#2}{#3}}
\renewcommand{\SCategoryPlus}[4]{\category{#1}{#2}{#3}[#4]}
\renewcommand{\STerms}[1]{\terms{#1}}
\renewcommand{\SKeywords}[1]{\keywords{#1}}

\begin{document}
\preDoc

\subtitle{Three Axes of Runtime Reflection for Simpler, Safer Computing}

\begin{abstract}Orthogonal persistence, migration of processes across heterogeneous machines,
live reoptimization, dynamic software upgrades and fine{-}grained object capabilities{---}these features
have each been separately achieved before through heroic engineering.
I argue that a reflective architecture can automatically provide
all these features together to every program,
thereby significantly simplifying software development.

To make reflection more principled, I break down the conflated notion of meta{-}level
along three well{-}defined axes:
evaluation stages (\emph{ante}/\emph{post}, what prepares a computation),
implementation layers (\emph{hypo}/\emph{hyper}, what implements it),
and control planes (\emph{back}/\emph{front}, who controls it).

I introduce a general concept of migration, wherein a back{-}computation
changes the implementation of the computation it controls
while preserving that computation{'}s observable behavior.
Not only can back{-}computations and migration provide the features listed above,
but they can also combine the performance of libraries with the isolation of services,
and can surpass both by specializing code to runtime conditions,
while empowering users to adapt and control their computations.

I outline formal concepts of observability and faithful implementation
on which the system{'}s soundness rests.
I have mechanized a theory of implementations in Cubical Agda,
and proved sufficient conditions for properties enabling migration to compose.
I explain why AI{-}generated code checked with formal methods
makes reflective systems newly affordable, and newly necessary.

Finally, I propose Bagatelle, a deliberately minimal prototype, to answer the question:
can a computation be interrupted at an arbitrary point under one implementation
and resumed under a very different one, with mechanically checked guarantees?
Join me in building it to find out.\end{abstract}

\titleAndEmptyVersionAndAuthors{Creators, Turtles and Puppeteers}{}{\SNumberOfAuthors{1}\SAuthor{\SAuthorinfo{Fran\c{c}ois{-}Ren\'{e} Rideau}{}{\SAuthorPlace{\institution{FormalFoundry.ai}\country{USA}}}{\SAuthorEmail{fahree@gmail.com}}}}
\label{t:x28part_x22Creatorsx5fx5fTurtlesx5fandx5fPuppeteersx22x29}

\SNextTitlePlain{Introduction}\sectionNewpage

\Ssection{Introduction}{Introduction}\label{t:x28part_x22Introductionx22x29}

\SNextTitlePlain{Context}\Ssubsection{Context}{Context}\label{t:x28part_x22Contextx22x29}

In the 1990s, I launched the TUNES project \Autobibref{~(\hyperref[t:x28autobib_x22Franxe7oisx2dRenxe9_Rideau_and_othersThe_TUNES_Project1995httpx3ax2fx2ftunesx2eorgx5cn____My_old_dream_for_changing_how_software_is_developedx2ex5cn____Useful_information_is_mostly_in_the_mailingx2dlist_archives_and_the_wikix2ex22x29]{\AutobibLink{Rideau and others}} \hyperref[t:x28autobib_x22Franxe7oisx2dRenxe9_Rideau_and_othersThe_TUNES_Project1995httpx3ax2fx2ftunesx2eorgx5cn____My_old_dream_for_changing_how_software_is_developedx2ex5cn____Useful_information_is_mostly_in_the_mailingx2dlist_archives_and_the_wikix2ex22x29]{\AutobibLink{1995}})}
with the vision of a reflective computing system,
in which persistence, mobility, upgrades and security
would be services the system provides to every program,
rather than features each program must implement for itself.
I further developed the vision in my thesis \Autobibref{~(\hyperref[t:x28autobib_x22Franxe7oisx2dRenxe9_RideauReconciling_Semantics_and_Reflectionx3a_Formalismsx2c_Protocolsx2c_Applications_and_Architecture2018httpsx3ax2fx2ffarex2etunesx2eorgx2ftmpx2fphdx2fthesisx2epdfx5cn____Unfinished_PhD_thesisx2c_first_written_in_1999x2c_extensively_rewritten_in_2016_and_2017x2ex5cn____Develops_the_theory_of_implementations_summarized_in_the_x201cClimbingx201d_paperx2cx5cn____distinguishes_three_axes_of_reflection_andx5cn____discusses_migration_and_the_architecture_of_backx2dcomputationsx2ex5cnx5cn____While_observability_was_explained_in_x201cClimbingx201dx2cx5cn____the_rest_of_the_thesis_is_unpublishedx2c_and_thereforex5cn____the_present_paper_is_the_first_formal_publication_to_introducex5cn____the_three_axes_of_reflectionx2c_generalized_migrationx2cx5cn____and_the_reflective_architecture_around_backx2dcomputationsx2ex5cnx5cn____The_thesis_introduction_explains_my_careful_choice_for_the_prefixes_replacing_meta_and_basex2cx5cn____and_discusses_alternatives_consideredx2c_some_less_suitable_for_polite_company_than_othersx2ex5cnx22x29]{\AutobibLink{Rideau}} \hyperref[t:x28autobib_x22Franxe7oisx2dRenxe9_RideauReconciling_Semantics_and_Reflectionx3a_Formalismsx2c_Protocolsx2c_Applications_and_Architecture2018httpsx3ax2fx2ffarex2etunesx2eorgx2ftmpx2fphdx2fthesisx2epdfx5cn____Unfinished_PhD_thesisx2c_first_written_in_1999x2c_extensively_rewritten_in_2016_and_2017x2ex5cn____Develops_the_theory_of_implementations_summarized_in_the_x201cClimbingx201d_paperx2cx5cn____distinguishes_three_axes_of_reflection_andx5cn____discusses_migration_and_the_architecture_of_backx2dcomputationsx2ex5cnx5cn____While_observability_was_explained_in_x201cClimbingx201dx2cx5cn____the_rest_of_the_thesis_is_unpublishedx2c_and_thereforex5cn____the_present_paper_is_the_first_formal_publication_to_introducex5cn____the_three_axes_of_reflectionx2c_generalized_migrationx2cx5cn____and_the_reflective_architecture_around_backx2dcomputationsx2ex5cnx5cn____The_thesis_introduction_explains_my_careful_choice_for_the_prefixes_replacing_meta_and_basex2cx5cn____and_discusses_alternatives_consideredx2c_some_less_suitable_for_polite_company_than_othersx2ex5cnx22x29]{\AutobibLink{2018\AutobibLink{b}}})},
whose ideas on the three axes, migration and back{-}computations are published here for the first time.
These ideas were sound, but too costly to implement at the time.
Modern AI coding now puts them within reach.
I start with a story of what using a reflective system might feel like,
and how it could improve upon the experience of today{'}s software.
I then develop a theory of the architecture that could make the story possible,
and its consequences for how software may be structured and developed.

Bracha argues that users should be able to reprogram their digital spaces live \Autobibref{~(\hyperref[t:x28autobib_x22Gilad_BrachaSubstratesx3a_Thru_the_Looking_GlassIn_Procx2e_Proceedings_of_the_1st_Workshop_on_Software_Substratesx2e_Praguex2c_Czechia2025httpsx3ax2fx2fsoftwarex2dsubstratesx2egithubx2eiox2fproceedingsx2f2025x2fx5cn____Vision_statementx2c_paper_1x2ex5cn____Argues_for_usersx2019_power_to_reprogram_their_digital_environments_livex2ex5cn____Distinguishes_saving_a_program_on_its_own_from_saving_the_whole_world_of_program_and_statex2cx5cn____and_discusses_object_capabilities_as_a_way_to_protect_usersx2ex22x29]{\AutobibLink{Bracha}} \hyperref[t:x28autobib_x22Gilad_BrachaSubstratesx3a_Thru_the_Looking_GlassIn_Procx2e_Proceedings_of_the_1st_Workshop_on_Software_Substratesx2e_Praguex2c_Czechia2025httpsx3ax2fx2fsoftwarex2dsubstratesx2egithubx2eiox2fproceedingsx2f2025x2fx5cn____Vision_statementx2c_paper_1x2ex5cn____Argues_for_usersx2019_power_to_reprogram_their_digital_environments_livex2ex5cn____Distinguishes_saving_a_program_on_its_own_from_saving_the_whole_world_of_program_and_statex2cx5cn____and_discusses_object_capabilities_as_a_way_to_protect_usersx2ex22x29]{\AutobibLink{2025}})}.
I propose a reflective system as a substrate offering a principled way
to dynamically control running computations.
Each computation is controlled by a back{-}computation
that can intercept its I/O and modify its implementation,
with the user holding full authority over the backmost control plane.
Back{-}computations can be inspected, replaced, combined and recombined at runtime,
inlined with their front{-}computations and untangled from them,
to provide new services or adapt to changing situations.

\SNextTitlePlain{Contributions}\Ssubsection{Contributions}{Contributions}\label{t:x28part_x22Contributionsx22x29}

\SNextTitlePlain{Three Kinds of Meta}\Ssubsubsectionstarx{Three Kinds of Meta}{Three Kinds of Meta}\label{t:x28part_x22Threex5fKindsx5fofx5fMetax22x29}

I disentangle three notions traditionally conflated under the term {``}meta{-}level{''}:
  evaluation stages, implementation layers and control planes,
  for which I introduce the respective prefix pairs
  {``}ante/post{''}, {``}hypo/hyper{''} and {``}back/front{''}.

\SNextTitlePlain{Principled Reflection}\Ssubsubsectionstarx{Principled Reflection}{Principled Reflection}\label{t:x28part_x22Principledx5fReflectionx22x29}

I describe a reflective architecture based on these three axes
  and outline two formal concepts underlying its correctness:
  faithful implementation to preserve semantic constraints
  when descending the implementation tower,
  and observability to recover higher{-}level states when ascending it.

\SNextTitlePlain{Generalized Migration}\Ssubsubsectionstarx{Generalized Migration}{Generalized Migration}\label{t:x28part_x22Generalizedx5fMigrationx22x29}

I show how this architecture enables a general notion of migration
  that subsumes persistence, mobility, moving garbage collection, JIT compilation,
  console virtualization, instrumentation, and more.
  I explain how migration and back{-}back{-}computations can make reflective architecture
  both more performant and more flexible than service{-}oriented architecture.

\SNextTitlePlain{Finer Division of Authority}\Ssubsubsectionstarx{Finer Division of Authority}{Finer Division of Authority}\label{t:x28part_x22Finerx5fDivisionx5fofx5fAuthorityx22x29}

I show how implementation layers enable the enforcement of
  security policies at the appropriate level of abstraction,
  and how separating back{-}computations from the front{-}computations
  they control allows each to exercise its own authority
  without entrusting either with their combined authority.

\SNextTitlePlain{Mechanized Foundations}\Ssubsubsectionstarx{Mechanized Foundations}{Mechanized Foundations}\label{t:x28part_x22Mechanizedx5fFoundationsx22x29}

I have mechanized a categorical theory of implementations in Cubical Agda
  and proved composition theorems for properties enabling migration.

\SNextTitlePlain{An Opportunity for Reflection}\Ssubsubsectionstarx{An Opportunity for Reflection}{An Opportunity for Reflection}\label{t:x28part_x22Anx5fOpportunityx5fforx5fReflectionx22x29}

I explain why AI makes reflective systems both newly affordable
  and increasingly necessary, by supplying the labor to build them
  while exacerbating the problems of software complexity and security
  that they address.
  Finally, I propose Bagatelle, a deliberately minimal prototype,
  as a first experiment towards such a system.

\SNextTitlePlain{A Little Story}\sectionNewpage

\Ssection{A Little Story}{A Little Story}\label{t:x28part_x22Ax5fLittlex5fStoryx22x29}

You{'}re running a long simulation as part of a research project.
Personal affairs call you away, so
you leave the simulation running on your x86{-}64 desktop at work.
While you{'}re away, someone pulls the plug on your desktop.
No big deal: When the power comes back,
the simulation resumes from where it left off,
even though you and the other developers put exactly zero effort into
saving, restoring or checkpointing the simulation.
[That{'}s orthogonal persistence \Autobibref{~(\hyperref[t:x28autobib_x22Malcolm_Px2e_Atkinson_and_Ronald_MorrisonOrthogonally_Persistent_Object_SystemsThe_VLDB_Journal_4x283x29x2c_ppx2e_319x2dx2d4011995doix3a10x2e1007x2fBF01231642x5cn____Separates_how_long_an_object_lives_from_its_type_and_the_code_that_manipulates_itx2ex5cn____A_programmer_can_use_the_same_operations_on_transient_and_persistent_objectsx2ex5cn____Liedtkex2019s_experience_with_persistent_processes_complements_this_accountx2ex22x29]{\AutobibLink{Atkinson and Morrison}} \hyperref[t:x28autobib_x22Malcolm_Px2e_Atkinson_and_Ronald_MorrisonOrthogonally_Persistent_Object_SystemsThe_VLDB_Journal_4x283x29x2c_ppx2e_319x2dx2d4011995doix3a10x2e1007x2fBF01231642x5cn____Separates_how_long_an_object_lives_from_its_type_and_the_code_that_manipulates_itx2ex5cn____A_programmer_can_use_the_same_operations_on_transient_and_persistent_objectsx2ex5cn____Liedtkex2019s_experience_with_persistent_processes_complements_this_accountx2ex22x29]{\AutobibLink{1995}}; \hyperref[t:x28autobib_x22Jochen_LiedtkeA_Persistent_System_in_Real_Usex3a_Experiences_of_the_First_13_YearsIn_Procx2e_Third_International_Workshop_on_Object_Orientation_in_Operating_Systemsx2c_ppx2e_2x2dx2d11x2e_IEEE1993doix3a10x2e1109x2fIWOOOSx2e1993x2e324932Reports_thirteen_years_of_practical_experience_with_orthogonalx5cn________persistence_in_the_Eumel_and_L3_operating_systemsx2ex5cn________Persistence_extends_to_running_processesx2c_including_their_stacksx2cx5cn________program_counters_and_registersx2e_Systemx2dwide_consistent_checkpointsx2cx5cn________called_fixpointsx2c_allow_transparent_recovery_after_power_failurex2cx5cn________without_applicationx2dspecific_persistence_codex2ex22x29]{\AutobibLink{Liedtke}} \hyperref[t:x28autobib_x22Jochen_LiedtkeA_Persistent_System_in_Real_Usex3a_Experiences_of_the_First_13_YearsIn_Procx2e_Third_International_Workshop_on_Object_Orientation_in_Operating_Systemsx2c_ppx2e_2x2dx2d11x2e_IEEE1993doix3a10x2e1109x2fIWOOOSx2e1993x2e324932Reports_thirteen_years_of_practical_experience_with_orthogonalx5cn________persistence_in_the_Eumel_and_L3_operating_systemsx2ex5cn________Persistence_extends_to_running_processesx2c_including_their_stacksx2cx5cn________program_counters_and_registersx2e_Systemx2dwide_consistent_checkpointsx2cx5cn________called_fixpointsx2c_allow_transparent_recovery_after_power_failurex2cx5cn________without_applicationx2dspecific_persistence_codex2ex22x29]{\AutobibLink{1993}}; \hyperref[t:x28autobib_x22Franxe7oisx2dRenxe9_RideauOrthogonal_Persistencex2c_the_Model2024httpsx3ax2fx2fgitx2econsx2eiox2fmightyx2dgerbilsx2fgerbilx2dpersistx2fsrcx2fbranchx2fmasterx2fpersistx2emdx5cn____I_propose_to_replace_the_upsidex2ddown_and_unmodular_transaction_model_of_persistencex5cn____with_generalizations_of_two_familiar_modular_conceptsx2c_atomic_sections_and_memory_barriersx2ex5cn____This_removes_an_important_mismatch_between_the_usual_programming_model_and_orthogonal_persistencex2cx5cn____which_might_explain_why_orthogonal_persistence_failed_to_gain_ground_in_the_pastx2ex5cn____Unpublished_manuscriptx2c_revised_2026x2ex22x29]{\AutobibLink{Rideau}} \hyperref[t:x28autobib_x22Franxe7oisx2dRenxe9_RideauOrthogonal_Persistencex2c_the_Model2024httpsx3ax2fx2fgitx2econsx2eiox2fmightyx2dgerbilsx2fgerbilx2dpersistx2fsrcx2fbranchx2fmasterx2fpersistx2emdx5cn____I_propose_to_replace_the_upsidex2ddown_and_unmodular_transaction_model_of_persistencex5cn____with_generalizations_of_two_familiar_modular_conceptsx2c_atomic_sections_and_memory_barriersx2ex5cn____This_removes_an_important_mismatch_between_the_usual_programming_model_and_orthogonal_persistencex2cx5cn____which_might_explain_why_orthogonal_persistence_failed_to_gain_ground_in_the_pastx2ex5cn____Unpublished_manuscriptx2c_revised_2026x2ex22x29]{\AutobibLink{2024}})}.]

When you return a few months later, you move the running simulation to
your new AArch64 laptop without having to restart it.
[That{'}s process migration \Autobibref{~(\hyperref[t:x28autobib_x22Robert_Fx2e_LyerlyPopcorn_Linuxx3a_A_Compiler_and_Runtime_for_Execution_Migration_Between_Heterogeneousx2dISA_ArchitecturesPhD_dissertationx2c_Virginia_Polytechnic_Institute_and_State_University2019httpsx3ax2fx2fvtechworksx2elibx2evtx2eedux2fbitstreamx2fhandlex2f10919x2f100599x2fLyerlyx5fRFx5fDx5f2019x2epdfx5cn____The_Popcorn_Linux_compiler_inserts_migration_points_and_records_where_to_find_live_valuesx2ex5cn____The_runtime_uses_this_information_to_reconstruct_a_threadx2019s_execution_statex5cn____for_a_processor_with_a_different_instruction_setx2ex22x29]{\AutobibLink{Lyerly}} \hyperref[t:x28autobib_x22Robert_Fx2e_LyerlyPopcorn_Linuxx3a_A_Compiler_and_Runtime_for_Execution_Migration_Between_Heterogeneousx2dISA_ArchitecturesPhD_dissertationx2c_Virginia_Polytechnic_Institute_and_State_University2019httpsx3ax2fx2fvtechworksx2elibx2evtx2eedux2fbitstreamx2fhandlex2f10919x2f100599x2fLyerlyx5fRFx5fDx5f2019x2epdfx5cn____The_Popcorn_Linux_compiler_inserts_migration_points_and_records_where_to_find_live_valuesx2ex5cn____The_runtime_uses_this_information_to_reconstruct_a_threadx2019s_execution_statex5cn____for_a_processor_with_a_different_instruction_setx2ex22x29]{\AutobibLink{2019}})}.]
On the laptop, the simulation takes advantage of the latest compiler optimizations.
Perhaps the compiler can now run part of the simulation on the GPU or NPU,
something it couldn{'}t do when you started the experiment.
[That{'}s transparent reoptimization \Autobibref{~(\hyperref[t:x28autobib_x22Urs_Hxf6lzleAdaptive_Optimization_for_SELFx3a_Reconciling_High_Performance_with_Exploratory_ProgrammingPhD_dissertationx2c_Stanford_University1994httpsx3ax2fx2fbibliographyx2eselflanguagex2eorgx2fx5fstaticx2fursx2dthesisx2epdfx5cn____The_Self_system_compiles_quickly_at_firstx2c_then_uses_observations_of_running_codex5cn____to_decide_what_to_recompile_and_how_to_specialize_itx2ex5cn____This_lets_users_start_work_before_paying_the_cost_of_optimizationx2ex22x29]{\AutobibLink{H\"{o}lzle}} \hyperref[t:x28autobib_x22Urs_Hxf6lzleAdaptive_Optimization_for_SELFx3a_Reconciling_High_Performance_with_Exploratory_ProgrammingPhD_dissertationx2c_Stanford_University1994httpsx3ax2fx2fbibliographyx2eselflanguagex2eorgx2fx5fstaticx2fursx2dthesisx2epdfx5cn____The_Self_system_compiles_quickly_at_firstx2c_then_uses_observations_of_running_codex5cn____to_decide_what_to_recompile_and_how_to_specialize_itx2ex5cn____This_lets_users_start_work_before_paying_the_cost_of_optimizationx2ex22x29]{\AutobibLink{1994}})}.]

Meanwhile, the simulation stays connected to the services it was using.
The system keeps track of which machine is running the simulation and
ensures that only one instance runs at a time.
Your authorized collaborators can keep following the simulation
without changing their configuration (well, when your laptop is online):
The system preserves the simulation{'}s identity across the move.
[That{'}s distributed process management.
Compare Sprite{'}s stable process identifiers \Autobibref{~(\hyperref[t:x28autobib_x22Fred_Douglis_and_John_OusterhoutTransparent_Process_Migrationx3a_Design_Alternatives_and_the_Sprite_ImplementationSoftwarex3a_Practice_and_Experience_21x288x29x2c_ppx2e_757x2dx2d7851991httpsx3ax2fx2fwebx2estanfordx2eedux2fx7eousterx2fcgix2dbinx2fpapersx2fmigrationx2dspex2epdfA_Sprite_process_can_move_to_another_machine_and_keep_its_process_identifierx2ex5cn____Its_home_machine_continues_to_provide_some_servicesx2c_making_the_move_transparentx5cn____at_the_cost_of_a_residual_dependencyx2ex22x29]{\AutobibLink{Douglis and Ousterhout}} \hyperref[t:x28autobib_x22Fred_Douglis_and_John_OusterhoutTransparent_Process_Migrationx3a_Design_Alternatives_and_the_Sprite_ImplementationSoftwarex3a_Practice_and_Experience_21x288x29x2c_ppx2e_757x2dx2d7851991httpsx3ax2fx2fwebx2estanfordx2eedux2fx7eousterx2fcgix2dbinx2fpapersx2fmigrationx2dspex2epdfA_Sprite_process_can_move_to_another_machine_and_keep_its_process_identifierx2ex5cn____Its_home_machine_continues_to_provide_some_servicesx2c_making_the_move_transparentx5cn____at_the_cost_of_a_residual_dependencyx2ex22x29]{\AutobibLink{1991}})}.]
The cryptographic protocols, graphical user interface and storage backends
have all been upgraded without the running application noticing.
[That{'}s dynamic software upgrade \Autobibref{~(\hyperref[t:x28autobib_x22Christopher_Mx2e_Haydenx2c_Edward_Kx2e_Smithx2c_Michail_Denchevx2c_Michael_Hicksx2c_and_Jeffrey_Sx2e_FosterKitsunex3a_Efficientx2c_Generalx2dpurpose_Dynamic_Software_Updating_for_CIn_Procx2e_Proceedings_of_the_ACM_International_Conference_on_Object_Oriented_Programming_Systems_Languages_and_Applicationsx2e_ACM2012doix3a10x2e1145x2f2384616x2e2384635x5cn____In_Kitsunex2c_programmers_mark_points_at_which_a_running_C_program_can_be_updatedx2ex5cn____They_can_also_specify_how_to_transform_its_statex2cx5cn____leaving_the_system_to_generate_the_code_that_traverses_itx2ex22x29]{\AutobibLink{Hayden et al\Sendabbrev{.}}} \hyperref[t:x28autobib_x22Christopher_Mx2e_Haydenx2c_Edward_Kx2e_Smithx2c_Michail_Denchevx2c_Michael_Hicksx2c_and_Jeffrey_Sx2e_FosterKitsunex3a_Efficientx2c_Generalx2dpurpose_Dynamic_Software_Updating_for_CIn_Procx2e_Proceedings_of_the_ACM_International_Conference_on_Object_Oriented_Programming_Systems_Languages_and_Applicationsx2e_ACM2012doix3a10x2e1145x2f2384616x2e2384635x5cn____In_Kitsunex2c_programmers_mark_points_at_which_a_running_C_program_can_be_updatedx2ex5cn____They_can_also_specify_how_to_transform_its_statex2cx5cn____leaving_the_system_to_generate_the_code_that_traverses_itx2ex22x29]{\AutobibLink{2012}})}.]

At some point, you want the simulation to produce a report of its results so far.
The process has no ambient authority to access the filesystem;
it instead asks the system for an appropriate output file.
[That{'}s security through object capabilities
\Autobibref{~(\hyperref[t:x28autobib_x22Mark_Sx2e_Millerx2c_Kax2dPing_Yeex2c_and_Jonathan_ShapiroCapability_Myths_DemolishedJohns_Hopkins_University2003httpsx3ax2fx2fsrlx2ecsx2ejhux2eedux2fpubsx2fSRL2003x2d02x2epdfx5cn____Examines_three_misconceptions_about_capabilitiesx5cn____concerning_their_equivalence_to_access_control_listsx2c_confinement_and_revocationx2ex5cn____Distinguishes_authority_obtained_through_an_explicit_reference_from_ambient_authorityx2ex22x29]{\AutobibLink{Miller et al\Sendabbrev{.}}} \hyperref[t:x28autobib_x22Mark_Sx2e_Millerx2c_Kax2dPing_Yeex2c_and_Jonathan_ShapiroCapability_Myths_DemolishedJohns_Hopkins_University2003httpsx3ax2fx2fsrlx2ecsx2ejhux2eedux2fpubsx2fSRL2003x2d02x2epdfx5cn____Examines_three_misconceptions_about_capabilitiesx5cn____concerning_their_equivalence_to_access_control_listsx2c_confinement_and_revocationx2ex5cn____Distinguishes_authority_obtained_through_an_explicit_reference_from_ambient_authorityx2ex22x29]{\AutobibLink{2003}}; \hyperref[t:x28autobib_x22Jonathan_Ax2e_ReesA_Security_Kernel_Based_on_the_Lambdax2dCalculusMIT_Artificial_Intelligence_Laboratoryx2c_AI_Memo_15641996httpsx3ax2fx2fmumblex2enetx2fx7ejarx2fpubsx2fsecureosx2fsecureosx2ehtmlx5cn____In_Scheme_48x2c_an_agentx2019s_evaluation_environment_determines_which_objects_it_can_reachx2ex5cn____Lexical_scope_and_controlled_access_to_referencesx5cn____let_mutually_suspicious_agents_share_a_language_runtimex2ex22x29]{\AutobibLink{Rees}} \hyperref[t:x28autobib_x22Jonathan_Ax2e_ReesA_Security_Kernel_Based_on_the_Lambdax2dCalculusMIT_Artificial_Intelligence_Laboratoryx2c_AI_Memo_15641996httpsx3ax2fx2fmumblex2enetx2fx7ejarx2fpubsx2fsecureosx2fsecureosx2ehtmlx5cn____In_Scheme_48x2c_an_agentx2019s_evaluation_environment_determines_which_objects_it_can_reachx2ex5cn____Lexical_scope_and_controlled_access_to_referencesx5cn____let_mutually_suspicious_agents_share_a_language_runtimex2ex22x29]{\AutobibLink{1996}})}.]
You{'}re running the simulation interactively, so the system opens a file selector.
The window explains what you{'}re choosing and what authority you{'}re granting.
With the file selector, you browse your filesystems,
including mirrored network storage,
starting from sensible defaults based on your previous choices.
[That{'}s a dynamic security control plane with user interactivity.
Compare user{-}driven access control \Autobibref{~(\hyperref[t:x28autobib_x22Franziska_Roesnerx2c_Tadayoshi_Kohnox2c_Alex_Moshchukx2c_Bryan_Parnox2c_Helen_Jx2e_Wangx2c_and_Crispin_CowanUserx2dDriven_Access_Controlx3a_Rethinking_Permission_Granting_in_Modern_Operating_SystemsIn_Procx2e_2012_IEEE_Symposium_on_Security_and_Privacyx2e_IEEE2012doix3a10x2e1109x2fSPx2e2012x2e24x5cn____A_userx2019s_ordinary_interactions_with_trusted_interface_elementsx5cn____can_authorize_access_to_particular_resourcesx2ex5cn____Selecting_a_file_can_designate_the_file_and_grant_access_in_a_single_gesturex2ex22x29]{\AutobibLink{Roesner et al\Sendabbrev{.}}} \hyperref[t:x28autobib_x22Franziska_Roesnerx2c_Tadayoshi_Kohnox2c_Alex_Moshchukx2c_Bryan_Parnox2c_Helen_Jx2e_Wangx2c_and_Crispin_CowanUserx2dDriven_Access_Controlx3a_Rethinking_Permission_Granting_in_Modern_Operating_SystemsIn_Procx2e_2012_IEEE_Symposium_on_Security_and_Privacyx2e_IEEE2012doix3a10x2e1109x2fSPx2e2012x2e24x5cn____A_userx2019s_ordinary_interactions_with_trusted_interface_elementsx5cn____can_authorize_access_to_particular_resourcesx2ex5cn____Selecting_a_file_can_designate_the_file_and_grant_access_in_a_single_gesturex2ex22x29]{\AutobibLink{2012}})}.]
The computation receives an opaque handle that lets it write the report
and pass the file{'}s identity to the UI without passing along the authority to write.
[That{'}s capability attenuation \Autobibref{~(\hyperref[t:x28autobib_x22Mark_Sx2e_MillerRobust_Compositionx3a_Towards_a_Unified_Approach_to_Access_Control_and_Concurrency_ControlPhD_dissertationx2c_Johns_Hopkins_University2006httpsx3ax2fx2fjscholarshipx2elibraryx2ejhux2eedux2fbitstreamx2fhandlex2f1774x2e2x2f873x2fmarkmx2dthesisx2epdfx5cn____Develops_the_objectx2dcapability_approach_to_composing_mutually_suspicious_programsx2ex5cn____Millerx2019s_Solitaire_game_needs_authority_to_save_a_score_in_a_file_the_user_selectsx2ex5cn____That_need_gives_it_no_claim_on_the_rest_of_the_filesystemx2ex22x29]{\AutobibLink{Miller}} \hyperref[t:x28autobib_x22Mark_Sx2e_MillerRobust_Compositionx3a_Towards_a_Unified_Approach_to_Access_Control_and_Concurrency_ControlPhD_dissertationx2c_Johns_Hopkins_University2006httpsx3ax2fx2fjscholarshipx2elibraryx2ejhux2eedux2fbitstreamx2fhandlex2f1774x2e2x2f873x2fmarkmx2dthesisx2epdfx5cn____Develops_the_objectx2dcapability_approach_to_composing_mutually_suspicious_programsx2ex5cn____Millerx2019s_Solitaire_game_needs_authority_to_save_a_score_in_a_file_the_user_selectsx2ex5cn____That_need_gives_it_no_claim_on_the_rest_of_the_filesystemx2ex22x29]{\AutobibLink{2006}})}.]
The UI can use its own authority to show you the filename.
The computation itself has no way to even learn the filename,
much less access other files.
It can only supply a blob, once, to become the contents of the file.
[That{'}s the principle of least authority \Autobibref{~(\hyperref[t:x28autobib_x22Mark_Sx2e_MillerRobust_Compositionx3a_Towards_a_Unified_Approach_to_Access_Control_and_Concurrency_ControlPhD_dissertationx2c_Johns_Hopkins_University2006httpsx3ax2fx2fjscholarshipx2elibraryx2ejhux2eedux2fbitstreamx2fhandlex2f1774x2e2x2f873x2fmarkmx2dthesisx2epdfx5cn____Develops_the_objectx2dcapability_approach_to_composing_mutually_suspicious_programsx2ex5cn____Millerx2019s_Solitaire_game_needs_authority_to_save_a_score_in_a_file_the_user_selectsx2ex5cn____That_need_gives_it_no_claim_on_the_rest_of_the_filesystemx2ex22x29]{\AutobibLink{Miller}} \hyperref[t:x28autobib_x22Mark_Sx2e_MillerRobust_Compositionx3a_Towards_a_Unified_Approach_to_Access_Control_and_Concurrency_ControlPhD_dissertationx2c_Johns_Hopkins_University2006httpsx3ax2fx2fjscholarshipx2elibraryx2ejhux2eedux2fbitstreamx2fhandlex2f1774x2e2x2f873x2fmarkmx2dthesisx2epdfx5cn____Develops_the_objectx2dcapability_approach_to_composing_mutually_suspicious_programsx2ex5cn____Millerx2019s_Solitaire_game_needs_authority_to_save_a_score_in_a_file_the_user_selectsx2ex5cn____That_need_gives_it_no_claim_on_the_rest_of_the_filesystemx2ex22x29]{\AutobibLink{2006}}; \hyperref[t:x28autobib_x22Jerome_Hx2e_SaltzerThe_x201cPrinciple_of_Least_Privilegex201d_and_MulticsMassachusetts_Institute_of_Technologyx2c_Project_MACx2c_CSRx2dRFC_351973httpsx3ax2fx2fwebx2emitx2eedux2fSaltzerx2fwwwx2fpublicationsx2frfcx2fcsrx2drfcx2d035x2epdfx5cn____An_early_explicit_statement_of_the_principle_of_least_privilegex2cx5cn____in_the_context_of_the_Multics_protection_systemx2c_which_Saltzer_credits_to_David_Jx2e_Edwardsx2ex5cn____It_predates_Saltzer_and_Schroederx2019s_influential_1975_presentation_of_least_privilegex5cn____as_one_of_the_fundamental_design_principles_for_protection_systemsx2ex5cn____The_principle_was_later_generalized_as_the_Principle_of_Least_Authorityx5cn____x28POLAx29_in_capabilityx2dsecurity_literaturex2ex5cn__x22x29]{\AutobibLink{Saltzer}} \hyperref[t:x28autobib_x22Jerome_Hx2e_SaltzerThe_x201cPrinciple_of_Least_Privilegex201d_and_MulticsMassachusetts_Institute_of_Technologyx2c_Project_MACx2c_CSRx2dRFC_351973httpsx3ax2fx2fwebx2emitx2eedux2fSaltzerx2fwwwx2fpublicationsx2frfcx2fcsrx2drfcx2d035x2epdfx5cn____An_early_explicit_statement_of_the_principle_of_least_privilegex2cx5cn____in_the_context_of_the_Multics_protection_systemx2c_which_Saltzer_credits_to_David_Jx2e_Edwardsx2ex5cn____It_predates_Saltzer_and_Schroederx2019s_influential_1975_presentation_of_least_privilegex5cn____as_one_of_the_fundamental_design_principles_for_protection_systemsx2ex5cn____The_principle_was_later_generalized_as_the_Principle_of_Least_Authorityx5cn____x28POLAx29_in_capabilityx2dsecurity_literaturex2ex5cn__x22x29]{\AutobibLink{1973}})}.]

Network access similarly goes through proxies, so
the computation sees neither network addresses nor cryptographic keys.
Separate programs handle the network traffic on the simulation{'}s behalf.
Even if, God forbid, malicious actors found a way to inject code
into your process, they could exercise only the authority the simulation already has.
They could corrupt or crash the simulation, poison the results you and your collaborators see
and write a false report that passes the external checks on its format.
But they couldn{'}t browse your files or extract your private keys,
since the simulation itself has no authority to do either.
Of course, if important decisions hinge on the simulation results,
this could be damning enough. So avoid writing your simulation in a language
that promotes vulnerability to code injection.

\emph{The common theme is what the application programmers do not write}{---}because
the system handles it implicitly.
Programmers can introduce no error, no security vulnerability,
no fragility, no treacherous interface and no technical debt, and
waste no human time, no AI tokens and no scarce resources
on parts of a program they never have to write.

\SNextTitlePlain{The Power of Reflection}\sectionNewpage

\Ssection{The Power of Reflection}{The Power of Reflection}\label{t:x28part_x22PoRx22x29}

This kind of story seems fantastic given the operating systems of 1956 to 2026.
Each feat described has been achieved before, through heroic engineering.
But how many can you afford to combine in a single application?
And how many can you add years later without the programmers having anticipated them?
Yet I claim that all these feats, and more,
can easily be achieved and combined for all programs written for my system
without application programmers having to write anything about them. How is that possible?

The secret is \emph{runtime reflection}:
the ability for a system to meaningfully manipulate the semantics of computations{---}at runtime.
By dynamically intercepting and instrumenting the behavior of software \emph{while it is running},
a system can automatically and efficiently persist live computations,
migrate them, decompile and recompile them, manage their execution,
change at runtime what user interface or cryptographic protocols they use,
intercept high{-}level I/O requests, or enforce their security,
all without the programs themselves having to do anything about any of it.\NoteBox{\NoteContent{Some people will scoff:
{``}But aren{'}t reflection and semantics antithetical?
Reflection means changing the behavior of computations at runtime,
while semantics is supposed to tell us in advance how those computations will behave.{''}
But the two actually go great together once you realize that behavior can be divided between
\emph{what} users care about and \emph{how} it is done,
and that you can achieve this \emph{what} better
by adapting that \emph{how} to changing circumstances.}}

The rise of AI capable of generating massive amounts of code
makes pervasive reflection both technically feasible and economically necessary.
I{'}ll start with economic necessity:

\begin{itemize}\atItemizeStart

\item Reflection enables radically simpler code:
simpler to generate, to understand, to maintain, to prove correct, to explain, to trust{---}all
growing concerns in an age of code abundance.

\item Reflection makes each piece of code more valuable by letting it
survive more changes and serve in more contexts.
It also makes it cheaper for programmers to change their minds, even after deployment,
and explore, adapt, upgrade and evolve their software.

\item AIs can thus do more, faster, cheaper and safer, with fewer tokens{---}and
produce artifacts beyond what is possible without reflection, pushing the frontier.
Economic competition will then make reflection unavoidable.

\item Therefore, in an age of code abundance, radical simplicity and auditable security
cease to be mere virtues and become requirements.
And so does reflection, as the means to achieve them.\end{itemize}

Conversely, I expect advances in AI to help overcome the obstacles I faced in the 1990s:

\begin{itemize}\atItemizeStart

\item Even techniques that simplify the resulting software
can take considerable expertise to implement.
Many programmers struggle with recursion, let alone metaprogramming.

\item Some techniques involve tight semantic coupling.
Each optimization may require corresponding changes to the machinery
for observing a computation and to the proofs that both remain correct.
Keeping them in sync was hard to do by hand, costly to automate in the 1990s,
and prohibitively expensive to retrofit to existing code.

\item Funding was not available for techniques that jeopardize the software architecture
and economic model of incumbents
(reflection breaks the way software is currently distributed, operated and priced).\end{itemize}

I{'}m betting that cheap AI and formal methods together change the economics.
AI can take on work for which I couldn{'}t afford to hire specialists.
Formal methods can check the tricky bits.
And the economic models are being disrupted right now.
2027 is a great opportunity to adopt runtime reflection as software is getting reinvented.

\SNextTitlePlain{Three Axes of Reflection}\sectionNewpage

\Ssection{Three Axes of Reflection}{Three Axes of Reflection}\label{t:x28part_x22Threex5fAxesx5fofx5fReflectionx22x29}

Reflection is widely considered a dirty, unsafe escape hatch.
Once a system can inspect and modify {``}itself{''}, which guarantees still hold?
Few dare ask. Fewer can answer \Autobibref{~(\hyperref[t:x28autobib_x22Nada_Amin_and_Tiark_RompfCollapsing_Towers_of_InterpretersProceedings_of_the_ACM_on_Programming_Languages_2x28POPLx292018doix3a10x2e1145x2f3158140Uses_staging_and_stage_polymorphism_to_collapsex5cn________arbitrarily_many_levels_of_interpretation_into_a_single_compilation_passx2cx5cn________eliminating_interpretive_overheadx2ex5cn________Extends_the_technique_to_a_conceptually_infinite_reflective_towerx5cn________with_dynamically_modifiable_semanticsx2ex5cn________Illustrates_how_evaluation_stages_can_eliminate_the_runtime_costx5cn________of_implementation_layersx2c_raising_the_complementary_questionx5cn________of_how_to_recover_the_states_of_those_layers_at_runtimex2ex22x29]{\AutobibLink{Amin and Rompf}} \hyperref[t:x28autobib_x22Nada_Amin_and_Tiark_RompfCollapsing_Towers_of_InterpretersProceedings_of_the_ACM_on_Programming_Languages_2x28POPLx292018doix3a10x2e1145x2f3158140Uses_staging_and_stage_polymorphism_to_collapsex5cn________arbitrarily_many_levels_of_interpretation_into_a_single_compilation_passx2cx5cn________eliminating_interpretive_overheadx2ex5cn________Extends_the_technique_to_a_conceptually_infinite_reflective_towerx5cn________with_dynamically_modifiable_semanticsx2ex5cn________Illustrates_how_evaluation_stages_can_eliminate_the_runtime_costx5cn________of_implementation_layersx2c_raising_the_complementary_questionx5cn________of_how_to_recover_the_states_of_those_layers_at_runtimex2ex22x29]{\AutobibLink{2018}}; \hyperref[t:x28autobib_x22Brian_Cantwell_SmithReflection_and_Semantics_in_LispIn_Procx2e_Proceedings_of_the_11th_ACM_SIGACTx2dSIGPLAN_Symposium_on_Principles_of_Programming_Languagesx2c_ppx2e_23x2dx2d35x2e_ACM1984doix3a10x2e1145x2f800017x2e800513x5cn____In_3x2dLispx2c_a_reflective_procedure_can_examine_the_expression_being_evaluatedx2c_its_environmentx5cn____and_its_continuationx2e_The_evaluator_itself_is_written_in_the_language_whose_semantics_it_definesx2ex5cn__x22x29]{\AutobibLink{Smith}} \hyperref[t:x28autobib_x22Brian_Cantwell_SmithReflection_and_Semantics_in_LispIn_Procx2e_Proceedings_of_the_11th_ACM_SIGACTx2dSIGPLAN_Symposium_on_Principles_of_Programming_Languagesx2c_ppx2e_23x2dx2d35x2e_ACM1984doix3a10x2e1145x2f800017x2e800513x5cn____In_3x2dLispx2c_a_reflective_procedure_can_examine_the_expression_being_evaluatedx2c_its_environmentx5cn____and_its_continuationx2e_The_evaluator_itself_is_written_in_the_language_whose_semantics_it_definesx2ex5cn__x22x29]{\AutobibLink{1984}}; \hyperref[t:x28autobib_x22Mitchell_Wand_and_Daniel_Px2e_FriedmanThe_Mystery_of_the_Tower_Revealedx3a_A_Nonreflective_Description_of_the_Reflective_TowerLisp_and_Symbolic_Computation_1x281x29x2c_ppx2e_11x2dx2d371988doix3a10x2e1007x2fBF01806174x5cn____Gives_a_nonreflective_semantics_for_a_conceptually_infinite_tower_of_interpretersx2ex5cn____The_trick_is_to_only_represent_as_much_of_the_tower_as_the_computation_demandsx2ex22x29]{\AutobibLink{Wand and Friedman}} \hyperref[t:x28autobib_x22Mitchell_Wand_and_Daniel_Px2e_FriedmanThe_Mystery_of_the_Tower_Revealedx3a_A_Nonreflective_Description_of_the_Reflective_TowerLisp_and_Symbolic_Computation_1x281x29x2c_ppx2e_11x2dx2d371988doix3a10x2e1007x2fBF01806174x5cn____Gives_a_nonreflective_semantics_for_a_conceptually_infinite_tower_of_interpretersx2ex5cn____The_trick_is_to_only_represent_as_much_of_the_tower_as_the_computation_demandsx2ex22x29]{\AutobibLink{1988}})}.
Most legacy systems treat reflection as a way to bypass the system{'}s own semantic constraints,
offered and used out of necessity, yet covered with shame and left unformalized.

The reflection I propose takes a principled form, in which
the entity doing the manipulating is (almost) always distinct from the entity being manipulated.
The relationship between them comes with well{-}defined semantic constraints
that the reflective architecture enforces.

The literature often uses the same prefix {``}meta{''} for several
very different phenomena related to reflection.
I will distinguish three axes of reflection, and use a different pair of prefixes for each.

These prefixes apply to various entities:

\begin{itemize}\atItemizeStart

\item A \emph{program} is a static specification in code
that you write, compile, ship and audit.

\item A \emph{computation} is a dynamic execution of code
that you interrupt, observe, checkpoint, migrate and resume.

\item An \emph{object} is an entity at rest within a computation,
with state and identity (if only at some hypo{-}level).
Examples include numbers, functions, records, file handles, widgets, etc.

\item A \emph{state} is the value currently held by a computation or by an object within it.

\item An \emph{effect} is a change visible to observers
as a computation transitions from one state to another.\end{itemize}

\SNextTitlePlain{Evaluation Stages}\Ssubsection{Evaluation Stages}{Evaluation Stages}\label{t:x28part_x22Evaluationx5fStagesx22x29}

The first axis of reflection concerns \emph{evaluation stages}.
In the familiar case, a {``}metaprogram{''} generates a {``}base program{''}.
I call the former an \emph{ante{-}program} and the latter a \emph{post{-}program}.
More generally, an \emph{ante{-}computation} constructs the program, the state, or both,
from which a \emph{post{-}computation} proceeds.
That state may be the initial state of a brand{-}new computation
or the state at which an old computation resumes under a new implementation.
In diagrams, I would put the ante{-}computation on the left and the post{-}computation on the right.

In the simulation story above, the laptop{'}s compiler is an ante{-}program for the
AArch64 binary that will implement the simulation on the laptop.
However, the simulation as a whole started long before,
with an x86{-}64 compiler as an earlier ante{-}program.
Macros, code generators, and compilers are familiar examples of ante{-}programs.
So is the program that takes the state of the simulation recovered on the desktop
and constructs the state from which the laptop will resume it.
Notice how evaluation stages interleave.
An ante{-}computation need only precede the particular post{-}computation it prepares,
which can be a small part of a larger computation.
The simulation can run for months at stage 0
before the controller invokes a compiler at stage {-}1
to prepare its next stretch of execution at stage 0.
Ahead{-}of{-}time compilation, where applicable, imposes a convenient global order on these stages.
But just{-}in{-}time compilation illustrates the more general case.

Though {``}ante{''} etymologically means {``}before{''},
staging is not about temporal but semantic precedence between computations:
The ante{-}computation generates a representation of the program and/or execution state
from which the post{-}computation will start or resume evaluation.
Thus, if a computation produces a list of bytes that another computation sums,
that is ordinary dataflow;
but if the latter computation instead interprets those bytes
as virtual machine instructions or source code, that is staging.
G\"{o}del and McCarthy may have dispelled the illusion of
an ontological distinction between code and data \Autobibref{~(\hyperref[t:x28autobib_x22Kurt_Gxf6delxdcber_formal_unentscheidbare_Sxe4tze_der_Principia_Mathematicax5cn_________und_verwandter_Systeme_IMonatshefte_fxfcr_Mathematik_und_Physik_38x281x29x2c_ppx2e_173x2dx2d1981931doix3a10x2e1007x2fBF01700692x5cn_____Gxf6del_famously_proves_the_incompleteness_of_sufficiently_expressive_formal_systemsx5cn_____by_applying_Cantorx2019s_diagonal_argument_to_an_arithmetic_encoding_of_logic_within_itselfx2ex5cn_____This_paper_is_thus_the_foundational_work_on_effective_reflectionx2ex22x29]{\AutobibLink{G\"{o}del}} \hyperref[t:x28autobib_x22Kurt_Gxf6delxdcber_formal_unentscheidbare_Sxe4tze_der_Principia_Mathematicax5cn_________und_verwandter_Systeme_IMonatshefte_fxfcr_Mathematik_und_Physik_38x281x29x2c_ppx2e_173x2dx2d1981931doix3a10x2e1007x2fBF01700692x5cn_____Gxf6del_famously_proves_the_incompleteness_of_sufficiently_expressive_formal_systemsx5cn_____by_applying_Cantorx2019s_diagonal_argument_to_an_arithmetic_encoding_of_logic_within_itselfx2ex5cn_____This_paper_is_thus_the_foundational_work_on_effective_reflectionx2ex22x29]{\AutobibLink{1931}}; \hyperref[t:x28autobib_x22John_McCarthyRecursive_Functions_of_Symbolic_Expressionsx5cn_________and_Their_Computation_by_Machinex2c_Part_ICommunications_of_the_ACM_3x284x29x2c_ppx2e_184x2dx2d1951960doix3a10x2e1145x2f367177x2e367199x5cn____McCarthy_introduces_LISPx2c_a_minimal_language_for_manipulating_symbolic_expressionsx2cx5cn____and_shows_how_naturally_it_lends_itself_to_the_reflection_techniquex5cn____that_Gxf6del_had_introduced_for_logical_systemsx2ex5cn____Where_Gxf6del_had_to_encode_formulas_as_numbersx2cx5cn____Lisp_programs_are_already_symbolic_expressionsx2ex22x29]{\AutobibLink{McCarthy}} \hyperref[t:x28autobib_x22John_McCarthyRecursive_Functions_of_Symbolic_Expressionsx5cn_________and_Their_Computation_by_Machinex2c_Part_ICommunications_of_the_ACM_3x284x29x2c_ppx2e_184x2dx2d1951960doix3a10x2e1145x2f367177x2e367199x5cn____McCarthy_introduces_LISPx2c_a_minimal_language_for_manipulating_symbolic_expressionsx2cx5cn____and_shows_how_naturally_it_lends_itself_to_the_reflection_techniquex5cn____that_Gxf6del_had_introduced_for_logical_systemsx2ex5cn____Where_Gxf6del_had_to_encode_formulas_as_numbersx2cx5cn____Lisp_programs_are_already_symbolic_expressionsx2ex22x29]{\AutobibLink{1960}})},
but security hygiene demands at least that known cheap conversions between the two
be mediated by suitable capabilities.

This axis of reflection, known as \emph{generative metaprogramming},
is well understood in theory and practice.
Racket, Scheme and other Lisps have long supported it \Autobibref{~(\hyperref[t:x28autobib_x22Matthew_FlattComposable_and_Compilable_Macrosx3a_You_Want_It_Whenx3fIn_Procx2e_International_Conference_on_Functional_Programming2002doix3a10x2e1145x2f581478x2e581486x5cn____Shows_how_to_compile_modules_separately_even_when_one_module_supplies_macros_to_anotherx2ex5cn____Code_needed_to_expand_a_program_may_itself_depend_on_code_at_yet_earlier_stagesx2ex22x29]{\AutobibLink{Flatt}} \hyperref[t:x28autobib_x22Matthew_FlattComposable_and_Compilable_Macrosx3a_You_Want_It_Whenx3fIn_Procx2e_International_Conference_on_Functional_Programming2002doix3a10x2e1145x2f581478x2e581486x5cn____Shows_how_to_compile_modules_separately_even_when_one_module_supplies_macros_to_anotherx2ex5cn____Code_needed_to_expand_a_program_may_itself_depend_on_code_at_yet_earlier_stagesx2ex22x29]{\AutobibLink{2002}})},
and lately many mainstream languages have adopted underpowered variants of it.
I think mainstream programmers still vastly underuse it.

\emph{Ante{-}computations answer the question {``}What prepares this computation to run?{''}}

\SNextTitlePlain{Implementation Layers}\Ssubsection{Implementation Layers}{Implementation Layers}\label{t:x28part_x22Implementationx5fLayersx22x29}

The second axis of reflection concerns \emph{implementation layers}, in which
{``}meta{-}computations{''} (or their {``}meta{-}objects{''}) are the concrete representations
of some more abstract {``}base computations{''} (and their {``}base objects{''}).
When one computation implements another, I call
the one doing the implementing the \emph{hypo{-}computation}, and
the one being implemented the \emph{hyper{-}computation}.
In diagrams \Autobibref{~(\hyperref[t:x28autobib_x22Franxe7oisx2dRenxe9_RideauClimbing_Up_the_Semantic_Tower_x2014_at_RuntimeIn_Procx2e_Off_the_Beaten_Track_x28OBT_2018x29x2c_cox2dlocated_with_POPL_20182018httpsx3ax2fx2farxivx2eorgx2fpdfx2f2606x2e04034x5cn____Short_summary_on_firstx2dclass_implementationsx2ex5cn____An_implementation_is_a_partial_functor_from_a_concrete_computation_to_an_abstract_computationx2ex5cn____Soundness_is_functorialityx2ex5cn____Other_desirable_properties_include_completenessx2c_liveness_and_observability_x28of_safe_pointsx29x2ex5cn____A_runtime_reflection_protocol_can_be_extracted_from_proofs_about_firstx2dclass_implementationsx2ex22x29]{\AutobibLink{Rideau}} \hyperref[t:x28autobib_x22Franxe7oisx2dRenxe9_RideauClimbing_Up_the_Semantic_Tower_x2014_at_RuntimeIn_Procx2e_Off_the_Beaten_Track_x28OBT_2018x29x2c_cox2dlocated_with_POPL_20182018httpsx3ax2fx2farxivx2eorgx2fpdfx2f2606x2e04034x5cn____Short_summary_on_firstx2dclass_implementationsx2ex5cn____An_implementation_is_a_partial_functor_from_a_concrete_computation_to_an_abstract_computationx2ex5cn____Soundness_is_functorialityx2ex5cn____Other_desirable_properties_include_completenessx2c_liveness_and_observability_x28of_safe_pointsx29x2ex5cn____A_runtime_reflection_protocol_can_be_extracted_from_proofs_about_firstx2dclass_implementationsx2ex22x29]{\AutobibLink{2018\AutobibLink{a}}})},
I put the more abstract hyper{-}states above and the hypo{-}states below.

In the story above, the x86{-}64 computation on your desktop and
the AArch64 computation on your laptop are two different hypo{-}computations.
They implement consecutive portions of a single hyper{-}computation, the simulation,
which may later continue under yet another implementation.
Some languages use {``}meta{-}objects{''} to specify how to implement
objects, classes, or methods efficiently.
In CLOS, the Common Lisp Object System \Autobibref{~(\hyperref[t:x28autobib_x22Gregor_Kiczalesx2c_Jim_des_Rivixe8resx2c_and_Daniel_Gx2e_BobrowThe_Art_of_the_Metaobject_ProtocolMIT_Press1991httpsx3ax2fx2fmitpressx2emitx2eedux2f9780262610742x2fthex2dartx2dofx2dthex2dmetaobjectx2dprotocolx2fx5cn____This_classic_bookx2c_often_known_as_AMOPx2cx5cn____describes_how_the_implementation_of_an_OO_system_can_itself_use_OOx2cx5cn____making_it_extensible_using_itselfx3ax5cn____for_instancex2c_a_metaclass_can_specialize_how_slots_of_a_class_are_accessedx2ex5cn____Such_reflective_definitions_can_be_used_both_for_richer_semantics_and_higher_performancex2ex5cn____The_feat_requires_a_few_manually_tied_loops_to_bootstrap_the_systemx2ex5cn____Beautifulx2ex5cn____Many_Common_Lisp_implementations_have_adopted_some_variant_of_this_designx2cx5cn____though_the_full_metaobject_protocol_was_never_incorporated_into_the_Common_Lisp_standardx2ex5cn__x22x29]{\AutobibLink{Kiczales et al\Sendabbrev{.}}} \hyperref[t:x28autobib_x22Gregor_Kiczalesx2c_Jim_des_Rivixe8resx2c_and_Daniel_Gx2e_BobrowThe_Art_of_the_Metaobject_ProtocolMIT_Press1991httpsx3ax2fx2fmitpressx2emitx2eedux2f9780262610742x2fthex2dartx2dofx2dthex2dmetaobjectx2dprotocolx2fx5cn____This_classic_bookx2c_often_known_as_AMOPx2cx5cn____describes_how_the_implementation_of_an_OO_system_can_itself_use_OOx2cx5cn____making_it_extensible_using_itselfx3ax5cn____for_instancex2c_a_metaclass_can_specialize_how_slots_of_a_class_are_accessedx2ex5cn____Such_reflective_definitions_can_be_used_both_for_richer_semantics_and_higher_performancex2ex5cn____The_feat_requires_a_few_manually_tied_loops_to_bootstrap_the_systemx2ex5cn____Beautifulx2ex5cn____Many_Common_Lisp_implementations_have_adopted_some_variant_of_this_designx2cx5cn____though_the_full_metaobject_protocol_was_never_incorporated_into_the_Common_Lisp_standardx2ex5cn__x22x29]{\AutobibLink{1991}})},
a meta{-}object can play the role of a hypo{-}object, a back{-}object (as described below), or both.

Note that {``}hypo{''} and {``}hyper{''} are relative to one pair of computations
related by an implementation; each {``}hypo{-}computation{''} is in turn the
hyper{-}computation of another, down to the hardware that actually runs the computation.
Towers of hyper{-} and hypo{-}computations enable reasoning at multiple levels
of abstraction, the right one for each problem,
instead of drowning in the combinatorial explosion of a computation with
all the features together fully expanded at all times \Autobibref{~(\hyperref[t:x28autobib_x22Nada_Amin_and_Tiark_RompfCollapsing_Towers_of_InterpretersProceedings_of_the_ACM_on_Programming_Languages_2x28POPLx292018doix3a10x2e1145x2f3158140Uses_staging_and_stage_polymorphism_to_collapsex5cn________arbitrarily_many_levels_of_interpretation_into_a_single_compilation_passx2cx5cn________eliminating_interpretive_overheadx2ex5cn________Extends_the_technique_to_a_conceptually_infinite_reflective_towerx5cn________with_dynamically_modifiable_semanticsx2ex5cn________Illustrates_how_evaluation_stages_can_eliminate_the_runtime_costx5cn________of_implementation_layersx2c_raising_the_complementary_questionx5cn________of_how_to_recover_the_states_of_those_layers_at_runtimex2ex22x29]{\AutobibLink{Amin and Rompf}} \hyperref[t:x28autobib_x22Nada_Amin_and_Tiark_RompfCollapsing_Towers_of_InterpretersProceedings_of_the_ACM_on_Programming_Languages_2x28POPLx292018doix3a10x2e1145x2f3158140Uses_staging_and_stage_polymorphism_to_collapsex5cn________arbitrarily_many_levels_of_interpretation_into_a_single_compilation_passx2cx5cn________eliminating_interpretive_overheadx2ex5cn________Extends_the_technique_to_a_conceptually_infinite_reflective_towerx5cn________with_dynamically_modifiable_semanticsx2ex5cn________Illustrates_how_evaluation_stages_can_eliminate_the_runtime_costx5cn________of_implementation_layersx2c_raising_the_complementary_questionx5cn________of_how_to_recover_the_states_of_those_layers_at_runtimex2ex22x29]{\AutobibLink{2018}})}.

There is no widespread general theory of implementations
(my thesis \Autobibref{~(\hyperref[t:x28autobib_x22Franxe7oisx2dRenxe9_RideauReconciling_Semantics_and_Reflectionx3a_Formalismsx2c_Protocolsx2c_Applications_and_Architecture2018httpsx3ax2fx2ffarex2etunesx2eorgx2ftmpx2fphdx2fthesisx2epdfx5cn____Unfinished_PhD_thesisx2c_first_written_in_1999x2c_extensively_rewritten_in_2016_and_2017x2ex5cn____Develops_the_theory_of_implementations_summarized_in_the_x201cClimbingx201d_paperx2cx5cn____distinguishes_three_axes_of_reflection_andx5cn____discusses_migration_and_the_architecture_of_backx2dcomputationsx2ex5cnx5cn____While_observability_was_explained_in_x201cClimbingx201dx2cx5cn____the_rest_of_the_thesis_is_unpublishedx2c_and_thereforex5cn____the_present_paper_is_the_first_formal_publication_to_introducex5cn____the_three_axes_of_reflectionx2c_generalized_migrationx2cx5cn____and_the_reflective_architecture_around_backx2dcomputationsx2ex5cnx5cn____The_thesis_introduction_explains_my_careful_choice_for_the_prefixes_replacing_meta_and_basex2cx5cn____and_discusses_alternatives_consideredx2c_some_less_suitable_for_polite_company_than_othersx2ex5cnx22x29]{\AutobibLink{Rideau}} \hyperref[t:x28autobib_x22Franxe7oisx2dRenxe9_RideauReconciling_Semantics_and_Reflectionx3a_Formalismsx2c_Protocolsx2c_Applications_and_Architecture2018httpsx3ax2fx2ffarex2etunesx2eorgx2ftmpx2fphdx2fthesisx2epdfx5cn____Unfinished_PhD_thesisx2c_first_written_in_1999x2c_extensively_rewritten_in_2016_and_2017x2ex5cn____Develops_the_theory_of_implementations_summarized_in_the_x201cClimbingx201d_paperx2cx5cn____distinguishes_three_axes_of_reflection_andx5cn____discusses_migration_and_the_architecture_of_backx2dcomputationsx2ex5cnx5cn____While_observability_was_explained_in_x201cClimbingx201dx2cx5cn____the_rest_of_the_thesis_is_unpublishedx2c_and_thereforex5cn____the_present_paper_is_the_first_formal_publication_to_introducex5cn____the_three_axes_of_reflectionx2c_generalized_migrationx2cx5cn____and_the_reflective_architecture_around_backx2dcomputationsx2ex5cnx5cn____The_thesis_introduction_explains_my_careful_choice_for_the_prefixes_replacing_meta_and_basex2cx5cn____and_discusses_alternatives_consideredx2c_some_less_suitable_for_polite_company_than_othersx2ex5cnx22x29]{\AutobibLink{2018\AutobibLink{b}}})} has one, but it{'}s not widespread);
yet the intuition for implementation as such seems widespread enough
among the few who care (language implementers and semanticists),
and plenty of people have theories of it that are sufficient for their immediate needs.
The property I call \emph{observability} \Autobibref{~(\hyperref[t:x28autobib_x22Franxe7oisx2dRenxe9_RideauClimbing_Up_the_Semantic_Tower_x2014_at_RuntimeIn_Procx2e_Off_the_Beaten_Track_x28OBT_2018x29x2c_cox2dlocated_with_POPL_20182018httpsx3ax2fx2farxivx2eorgx2fpdfx2f2606x2e04034x5cn____Short_summary_on_firstx2dclass_implementationsx2ex5cn____An_implementation_is_a_partial_functor_from_a_concrete_computation_to_an_abstract_computationx2ex5cn____Soundness_is_functorialityx2ex5cn____Other_desirable_properties_include_completenessx2c_liveness_and_observability_x28of_safe_pointsx29x2ex5cn____A_runtime_reflection_protocol_can_be_extracted_from_proofs_about_firstx2dclass_implementationsx2ex22x29]{\AutobibLink{Rideau}} \hyperref[t:x28autobib_x22Franxe7oisx2dRenxe9_RideauClimbing_Up_the_Semantic_Tower_x2014_at_RuntimeIn_Procx2e_Off_the_Beaten_Track_x28OBT_2018x29x2c_cox2dlocated_with_POPL_20182018httpsx3ax2fx2farxivx2eorgx2fpdfx2f2606x2e04034x5cn____Short_summary_on_firstx2dclass_implementationsx2ex5cn____An_implementation_is_a_partial_functor_from_a_concrete_computation_to_an_abstract_computationx2ex5cn____Soundness_is_functorialityx2ex5cn____Other_desirable_properties_include_completenessx2c_liveness_and_observability_x28of_safe_pointsx29x2ex5cn____A_runtime_reflection_protocol_can_be_extracted_from_proofs_about_firstx2dclass_implementationsx2ex22x29]{\AutobibLink{2018\AutobibLink{a},\AutobibLink{b}}})},
which generalizes PCLSRing \Autobibref{~(\hyperref[t:x28autobib_x22Alan_BawdenPCLSRingx3a_Keeping_Process_State_Modular1989httpsx3ax2fx2ffarex2etunesx2eorgx2ftmpx2femergentx2fpclsrx2ehtmx5cn____In_ITSx2c_one_process_never_catches_another_x201cwith_its_pants_downx201d_in_the_middle_of_a_system_callx2ex5cn____If_a_transfer_is_interruptedx2c_the_system_can_adjust_its_argumentsx5cn____so_that_restarting_the_call_completes_just_the_remaining_workx2ex5cn____An_ad_hoc_precursor_of_observabilityx2ex22x29]{\AutobibLink{Bawden}} \hyperref[t:x28autobib_x22Alan_BawdenPCLSRingx3a_Keeping_Process_State_Modular1989httpsx3ax2fx2ffarex2etunesx2eorgx2ftmpx2femergentx2fpclsrx2ehtmx5cn____In_ITSx2c_one_process_never_catches_another_x201cwith_its_pants_downx201d_in_the_middle_of_a_system_callx2ex5cn____If_a_transfer_is_interruptedx2c_the_system_can_adjust_its_argumentsx5cn____so_that_restarting_the_call_completes_just_the_remaining_workx2ex5cn____An_ad_hoc_precursor_of_observabilityx2ex22x29]{\AutobibLink{1989}})},
is essential throughout this project:
it allows a controller to interrupt a running hypo{-}computation
and, at bounded cost,
roll back or roll forward its hypo{-}state to a stable hypo{-}state from which a hyper{-}state
(state of the hyper{-}computation) can be observed.
Observability enables automatic checkpointing and migration to different hardware.
Recovery after power loss further requires a durable record of those checkpoints.

\emph{Hypo{-}computations answer the question {``}What implements this computation?{''}}

\SNextTitlePlain{Control Planes}\Ssubsection{Control Planes}{Control Planes}\label{t:x28part_x22Controlx5fPlanesx22x29}

The third and least understood axis of reflection concerns \emph{control planes}
(my generalization of a common term), wherein other kinds of {``}meta{-}computations{''}
control the behavior of other {``}base computations{''},
intercept or enact their side effects, etc.
I instead call \emph{back{-}computations} the entities doing the controlling and interception,
and \emph{front{-}computations} those being controlled.
In 3D diagrams, I would put the controlled front{-}computations in the foreground,
the controlling back{-}computations in the background.

Back{-}computations are the oft{-}neglected kind of {``}meta{''} that, when done properly,
can unlock all the features I have been discussing.
They provide their front{-}computations with effects and features
that the front{-}program does not implement.
Their interface resembles that of a condition handler in Lisp,
or an effect handler in some functional languages \Autobibref{~(\hyperref[t:x28autobib_x22Gordon_Plotkin_and_Matija_PretnarHandlers_of_Algebraic_EffectsIn_Procx2e_European_Symposium_on_Programming2009doix3a10x2e1007x2f978x2d3x2d642x2d00590x2d9x5f7x5cn____Gives_a_semantics_to_handlers_of_algebraic_effectsx2ex5cn____A_computation_can_request_an_operation_while_a_surrounding_handler_supplies_its_meaningx2ex5cn____In_my_terminology_this_illustrates_one_of_the_jobs_of_a_backx2dcomputationx2ex22x29]{\AutobibLink{Plotkin and Pretnar}} \hyperref[t:x28autobib_x22Gordon_Plotkin_and_Matija_PretnarHandlers_of_Algebraic_EffectsIn_Procx2e_European_Symposium_on_Programming2009doix3a10x2e1007x2f978x2d3x2d642x2d00590x2d9x5f7x5cn____Gives_a_semantics_to_handlers_of_algebraic_effectsx2ex5cn____A_computation_can_request_an_operation_while_a_surrounding_handler_supplies_its_meaningx2ex5cn____In_my_terminology_this_illustrates_one_of_the_jobs_of_a_backx2dcomputationx2ex22x29]{\AutobibLink{2009}})}:
they intercept events to and from the front{-}computation.
The actions they take, however, are not arbitrary:
they must uphold the declared semantics that the front{-}computation relies on.
The crucial difference is separation:
a back{-}computation has its own state, its own storage, its own capabilities,
and its own lifecycle, often disjoint from those of its front{-}computations.

Consider a file selector implemented as a library
that browses directories using the application{'}s own authority.
To let you browse all your files, the application needs access to all of them.
Malicious code injected into the application can exercise that same authority.
If instead a separate back{-}computation does the browsing,
the front{-}computation can ask you to select a file without acquiring that authority.
A trivial library imports the file{-}selector protocol
and transmits requests to the back{-}computation.

Across its lifetime, the same computation may be controlled by several distinct back{-}computations
that are upgraded, customized, switched to better fit the situation, etc.
A back{-}computation may also at any time control an evolving set of one or more front{-}computations.
The overall back{-}computation at all times has the authority to move the simulation,
modify its underlying implementation and redirect its interactions.
In practice, a back{-}computation forfeits the authority it doesn{'}t need
and divides the rest among sub{-}computations, while ultimate authority recedes further back,
as discussed below.

\emph{Back{-}computations answer the question {``}Who controls the running computation?{''}}\NoteBox{\NoteContent{A rough analogy for front{-} and back{-}computations is that of a puppet stage.
The front{-}program specifies the {``}script{''}, the story that the user sees,
executed as a front{-}computation.
The back{-}computation then dynamically specifies how the script is achieved.
A good puppeteer may achieve the same effects in different ways
depending on circumstances and on what resources are available
(the {``}strings{''} with which to pull the puppets).
Then the puppeteer also has to manage effects the audience must never see.
So you realize the puppeteer is himself a puppet in the hands of another puppeteer, and so on,
all in the service of telling the same story to the audience.

A hierarchy of back{-}computations, each granting the evaluation and I/O wishes
of its front{-}computations while having its own wishes granted by further back{-}computations,
reminds me of the Genies in {``}Little Harmonic Labyrinth{''} \Autobibref{~(\hyperref[t:x28autobib_x22Douglas_Rx2e_HofstadterGxf6delx2c_Escherx2c_Bachx3a_An_Eternal_Golden_BraidBasic_Books1979x5cn____The_paragon_of_literary_reflectionx3ax5cn____levels_of_descriptionx2c_selfx2dreferencex2c_infinite_regressionsx2cx5cn____and_the_x201cstrange_loopsx201d_of_tangled_hierarchiesx2ex5cn____More_poetic_and_inspiring_than_illuminatingx2c_but_a_great_enjoymentx2ex22x29]{\AutobibLink{Hofstadter}} \hyperref[t:x28autobib_x22Douglas_Rx2e_HofstadterGxf6delx2c_Escherx2c_Bachx3a_An_Eternal_Golden_BraidBasic_Books1979x5cn____The_paragon_of_literary_reflectionx3ax5cn____levels_of_descriptionx2c_selfx2dreferencex2c_infinite_regressionsx2cx5cn____and_the_x201cstrange_loopsx201d_of_tangled_hierarchiesx2ex5cn____More_poetic_and_inspiring_than_illuminatingx2c_but_a_great_enjoymentx2ex22x29]{\AutobibLink{1979}})}.}}

\SNextTitlePlain{Reflective Architecture}\sectionNewpage

\Ssection{Reflective Architecture}{Reflective Architecture}\label{t:x28part_x22Reflectivex5fArchitecturex22x29}

\SNextTitlePlain{Weaving in 3D}\Ssubsection{Weaving in 3D}{Weaving in 3D}\label{t:x28part_x22Weavingx5finx5f3Dx22x29}

The proposed architecture for TUNES and its first prototype, Bagatelle,
allows programmers to specify behavior in terms of entities
that have some extent along each of the three axes:

\begin{enumerate}\atItemizeStart

\item The computation may include one or more stages of evaluation,
from antemost to postmost.
At deployment the system may introduce further stages,
for instance an ante{-}computation that preprocesses the source
or prepares the state from which execution will resume.
Thus, for the sake of bitwise reproducibility, the simulation might come bundled
with an exact compiler version, set of options and target architecture.
The specification may also have to fix the order of operations,
approximations, rounding modes, and any other choices that can affect the resulting
bit patterns.\NoteBox{\NoteContent{Specifying too many low{-}level details may negatively affect performance
when migrating a computation to a different architecture, even a slightly different one.
At that point, a user with sufficient authority may use a back{-}computation
to relax those requirements, and only observe the computation
at a higher level of abstraction.
If bitwise reproducibility is still required (e.g.~for independent verification),
the user may then specify an equally detailed behavior that better fits his new hardware.
The user can keep the state produced by the previous strategy.
To let auditors reproduce the actual run bit for bit,
he would record both strategies and the exact state at the switch,
or enough information to recompute it.
Continuing with the original strategy might have produced different results.}}

\item The computation may include one or more layers of implementation,
from a most abstract hyper{-}computation to a most concrete hypo{-}computation.
When deployed, the system may include further implementation layers below
to reach the hardware in one of various paths.
For the sake of reproducibility,
the simulation might specify behavior down to individual x86{-}64 instructions.
Migrating to AArch64 could then involve emulating those instructions,
at some cost in performance.\NoteBox{\NoteContent{The interplay between the hypo{-} and hyper{-}computations is not just one{-}way.
The system can use abstract interpretation, type inference or control{-}flow analysis
to compute an abstraction common to all executions of the computation{'}s program,
and thus also a hyper{-}computation of the computation.
The system can then use this abstraction to implement the computation
with corresponding optimizations or error handlers.
For the opposite detour, the fastest way to compute a higher{-}level abstraction
is sometimes to run a lower{-}level implementation of it,
as in normalization{-}by{-}evaluation.}}

\item The computation may include one or more planes of control,
from a most user{-}visible front{-}computation
to a most behind{-}the{-}scenes puppeteering back{-}computation;
when deployed, the system may include further planes in the front
(if it{'}s itself a back{-}computation) or in the back (always).
Thus, a simulation that itself has no direct console or disk access
may be transported with various back{-}computations that bundle with it
a graphical console, files to which it writes reports, etc.\NoteBox{\NoteContent{What exactly do you want to migrate?
When you migrate the simulation from your desktop to your laptop as you travel,
you might want its console to follow and appear on your laptop screen.
When you further migrate the simulation to a beefy server for performance,
you might want its console to stay on your laptop screen.
The user interface should make it easy to specify which parts move and which stay put.}}\end{enumerate}

\SNextTitlePlain{General{-}Purpose Migration as a Basic Feature}\Ssubsection{General{-}Purpose Migration as a Basic Feature}{General{-}Purpose Migration as a Basic Feature}\label{t:x28part_x22Generalx2dPurposex5fMigrationx5fasx5fax5fBasicx5fFeaturex22x29}

While migration is often seen as {``}just{''}
moving a computation between machines \Autobibref{~(\hyperref[t:x28autobib_x22Fred_Douglis_and_John_OusterhoutTransparent_Process_Migrationx3a_Design_Alternatives_and_the_Sprite_ImplementationSoftwarex3a_Practice_and_Experience_21x288x29x2c_ppx2e_757x2dx2d7851991httpsx3ax2fx2fwebx2estanfordx2eedux2fx7eousterx2fcgix2dbinx2fpapersx2fmigrationx2dspex2epdfA_Sprite_process_can_move_to_another_machine_and_keep_its_process_identifierx2ex5cn____Its_home_machine_continues_to_provide_some_servicesx2c_making_the_move_transparentx5cn____at_the_cost_of_a_residual_dependencyx2ex22x29]{\AutobibLink{Douglis and Ousterhout}} \hyperref[t:x28autobib_x22Fred_Douglis_and_John_OusterhoutTransparent_Process_Migrationx3a_Design_Alternatives_and_the_Sprite_ImplementationSoftwarex3a_Practice_and_Experience_21x288x29x2c_ppx2e_757x2dx2d7851991httpsx3ax2fx2fwebx2estanfordx2eedux2fx7eousterx2fcgix2dbinx2fpapersx2fmigrationx2dspex2epdfA_Sprite_process_can_move_to_another_machine_and_keep_its_process_identifierx2ex5cn____Its_home_machine_continues_to_provide_some_servicesx2c_making_the_move_transparentx5cn____at_the_cost_of_a_residual_dependencyx2ex22x29]{\AutobibLink{1991}}; \hyperref[t:x28autobib_x22Robert_Fx2e_LyerlyPopcorn_Linuxx3a_A_Compiler_and_Runtime_for_Execution_Migration_Between_Heterogeneousx2dISA_ArchitecturesPhD_dissertationx2c_Virginia_Polytechnic_Institute_and_State_University2019httpsx3ax2fx2fvtechworksx2elibx2evtx2eedux2fbitstreamx2fhandlex2f10919x2f100599x2fLyerlyx5fRFx5fDx5f2019x2epdfx5cn____The_Popcorn_Linux_compiler_inserts_migration_points_and_records_where_to_find_live_valuesx2ex5cn____The_runtime_uses_this_information_to_reconstruct_a_threadx2019s_execution_statex5cn____for_a_processor_with_a_different_instruction_setx2ex22x29]{\AutobibLink{Lyerly}} \hyperref[t:x28autobib_x22Robert_Fx2e_LyerlyPopcorn_Linuxx3a_A_Compiler_and_Runtime_for_Execution_Migration_Between_Heterogeneousx2dISA_ArchitecturesPhD_dissertationx2c_Virginia_Polytechnic_Institute_and_State_University2019httpsx3ax2fx2fvtechworksx2elibx2evtx2eedux2fbitstreamx2fhandlex2f10919x2f100599x2fLyerlyx5fRFx5fDx5f2019x2epdfx5cn____The_Popcorn_Linux_compiler_inserts_migration_points_and_records_where_to_find_live_valuesx2ex5cn____The_runtime_uses_this_information_to_reconstruct_a_threadx2019s_execution_statex5cn____for_a_processor_with_a_different_instruction_setx2ex22x29]{\AutobibLink{2019}})},
it can more broadly mean changing the evaluation context of a computation \Autobibref{~(\hyperref[t:x28autobib_x22Yasuhiko_YokoteThe_Apertos_Reflective_Operating_Systemx3a_The_Concept_and_Its_ImplementationIn_Procx2e_Proceedings_of_the_Seventh_Annual_Conference_on_Objectx2dOriented_Programming_Systemsx2c_Languagesx2c_and_Applicationsx2c_ppx2e_414x2dx2d434x2e_ACM1992doix3a10x2e1145x2f141937x2e141970Section_2x2e3_defines_object_migration_as_a_change_of_metaspacex2ex5cn____An_object_can_thus_change_the_services_governing_its_executionx2ex5cn____Section_3x2e2x2e2_distinguishes_a_change_of_metaspacex5cn____from_the_physical_transfer_of_the_objectx2019s_contentsx2ex22x29]{\AutobibLink{Yokote}} \hyperref[t:x28autobib_x22Yasuhiko_YokoteThe_Apertos_Reflective_Operating_Systemx3a_The_Concept_and_Its_ImplementationIn_Procx2e_Proceedings_of_the_Seventh_Annual_Conference_on_Objectx2dOriented_Programming_Systemsx2c_Languagesx2c_and_Applicationsx2c_ppx2e_414x2dx2d434x2e_ACM1992doix3a10x2e1145x2f141937x2e141970Section_2x2e3_defines_object_migration_as_a_change_of_metaspacex2ex5cn____An_object_can_thus_change_the_services_governing_its_executionx2ex5cn____Section_3x2e2x2e2_distinguishes_a_change_of_metaspacex5cn____from_the_physical_transfer_of_the_objectx2019s_contentsx2ex22x29]{\AutobibLink{1992}})}.
In my terminology, a back{-}computation migrates its front{-}computation
by changing the hypo{-}computation that implements it while preserving
a specified hyper{-}computation and all its observable behavior.
On a legacy operating system, moving a running computation between processor architectures
is an extraordinary special{-}purpose feat like
\href{https://www.youtube.com/watch?v=cIpBpGQ0XTI}{changing tires while driving};
for TUNES, \href{https://www.youtube.com/watch?v=sjZ5I8l32CI}{it is Tuesday}.

Until you formalize the hyper/hypo axis of implementation layers
and the observability property, general{-}purpose migration sounds like an impossible dream.
Once you have formalized them, it sounds trivial.
Then you realize you also need the other two axes.
What prepares the new hypo{-}computation to take over where the old one left off?
That{'}s where the ante/post axis comes in.
And who decides when to migrate a computation to which new implementation?
That{'}s where the back/front axis comes in.

Suppose you already have interpreters for both machines.
You still have to construct the state from which
the second interpreter will continue the computation begun by the first.
That construction is itself an ante{-}computation.
And in the general case, who says you{'}ve written the second interpreter already?
You may have to generate it on the spot, specialized to
the program, its current state and the machine you just decided to run it on.\NoteBox{\NoteContent{A conventional ahead{-}of{-}time compiler can get away with only dealing
with a program at the beginning of its execution.
But the decision to migrate can happen at any point during execution!
Observability lets the controller reach a stable hypo{-}state
from which to recover a corresponding hyper{-}state.
The ante{-}computation must then construct
a destination hypo{-}state for a new implementation,
from which to resume, all in the middle of the execution.
Suppose the simulation has just written its report:
after resuming, it mustn{'}t have a fresh opportunity to use its one{-}shot file write handle.
Each layer involved in the migration imposes its own semantic constraints.
Enforcing them requires expensive expertise.
Leaving them unenforced can lead to crashes, data corruption and security vulnerabilities,
all of them also expensive.
The difficulty of doing all that, correctly, may explain why no one bothered with the general case
before the advent of AI{-}assisted programming.
Nevertheless, some impressive special cases have been implemented \Autobibref{~(\hyperref[t:x28autobib_x22Aurxe8le_Barrixe8rex2c_Sandrine_Blazyx2c_Olivier_Flxfcckigerx2c_David_Pichardiex2c_and_Jan_VitekFormally_Verified_Speculation_and_Deoptimization_in_a_JIT_CompilerProceedings_of_the_ACM_on_Programming_Languages_5x28POPLx292021doix3a10x2e1145x2f3434327x5cn____Mechanically_verifies_a_model_justx2dinx2dtime_compiler_in_Coqx2ex5cn____A_speculative_optimization_records_how_to_resume_less_specialized_code_if_its_assumptions_failx2ex5cn____The_correctness_proof_covers_this_change_of_implementationx2ex22x29]{\AutobibLink{Barri\`{e}re et al\Sendabbrev{.}}} \hyperref[t:x28autobib_x22Aurxe8le_Barrixe8rex2c_Sandrine_Blazyx2c_Olivier_Flxfcckigerx2c_David_Pichardiex2c_and_Jan_VitekFormally_Verified_Speculation_and_Deoptimization_in_a_JIT_CompilerProceedings_of_the_ACM_on_Programming_Languages_5x28POPLx292021doix3a10x2e1145x2f3434327x5cn____Mechanically_verifies_a_model_justx2dinx2dtime_compiler_in_Coqx2ex5cn____A_speculative_optimization_records_how_to_resume_less_specialized_code_if_its_assumptions_failx2ex5cn____The_correctness_proof_covers_this_change_of_implementationx2ex22x29]{\AutobibLink{2021}}; \hyperref[t:x28autobib_x22Daniele_Cono_Dx27Elia_and_Camil_DemetrescuOnx2dStack_Replacementx2c_DistilledIn_Procx2e_Proceedings_of_the_39th_ACM_SIGPLAN_Conference_on_Programming_Language_Design_and_Implementationx2c_ppx2e_166x2dx2d180x2e_ACM2018doix3a10x2e1145x2f3192366x2e3192396x5cn____Models_onx2dstack_replacement_by_mapping_program_points_between_versionsx5cn____and_supplying_compensation_code_to_reconstruct_live_valuesx2ex5cn____Such_mappings_can_be_composed_as_successive_optimizations_transform_the_programx2ex22x29]{\AutobibLink{D{\textquotesingle}Elia and Demetrescu}} \hyperref[t:x28autobib_x22Daniele_Cono_Dx27Elia_and_Camil_DemetrescuOnx2dStack_Replacementx2c_DistilledIn_Procx2e_Proceedings_of_the_39th_ACM_SIGPLAN_Conference_on_Programming_Language_Design_and_Implementationx2c_ppx2e_166x2dx2d180x2e_ACM2018doix3a10x2e1145x2f3192366x2e3192396x5cn____Models_onx2dstack_replacement_by_mapping_program_points_between_versionsx5cn____and_supplying_compensation_code_to_reconstruct_live_valuesx2ex5cn____Such_mappings_can_be_composed_as_successive_optimizations_transform_the_programx2ex22x29]{\AutobibLink{2018}})}.
I want to see how well AI can satisfy these constraints and provide
mechanically checkable proofs that it does.}}

Migration is the most basic service in a reflective system.
Once you look at computations in terms of implementation layers,
you realize that migration covers
persistence (checkpointing data to disk) and
mobility (moving computations to other machines),
but also moving garbage collection
(updating concrete memory locations for objects in an abstract graph),
JIT compilation (switching the implementation strategy of code blocks),
console virtualization (attaching and detaching a computation from a screen, keyboard, etc.),
dynamic instrumentation (e.g.~for access control, resource accounting, or omniscient debugging),
and much more, as a single general{-}purpose abstraction.

\SNextTitlePlain{Explicit Control Planes}\Ssubsection{Explicit Control Planes}{Explicit Control Planes}\label{t:x28part_x22Explicitx5fControlx5fPlanesx22x29}

In a reflective architecture, each computation is
the front{-}computation to a back{-}computation separate from it
that manages the front{-}computation{'}s implementation and its interactions with the outside world.
Each capability to act outside the computation is a handle to a back{-}object managed
by its back{-}computation.

Legacy operating systems have no exact equivalent of a back{-}computation,
each aspect of it being (often badly or coarsely) managed by different low{-}level tools:
a monitor, shell, container, hypervisor, administrative console, task manager, debugger,
display manager, I/O router, service daemon, pty wrapper, process group leader, etc.

In a reflective system, back{-}computations can be added, changed or removed at runtime
by a back{-}back{-}computation with suitable authority.
The user can always access his {``}backmost{''} computation with his full authority,
and typically does all his work in virtual environments with restricted authority
(\`{a} la Qubes OS \Autobibref{~(\hyperref[t:x28autobib_x22Joanna_Rutkowska_and_Rafal_WojtczukQubes_OS_ArchitectureInvisible_Things_Labx2c_Version_0x2e32010httpsx3ax2fx2fwwwx2equbesx2dosx2eorgx2fattachmentx2fdocx2farchx2dspecx2d0x2e3x2epdfx5cn____Describes_a_securityx2doriented_operating_system_using_hardwarex5cn____virtualization_to_isolate_mutually_distrustful_applicationsx5cn____into_separate_security_domainsx2c_with_a_privileged_administrativex5cn____domain_controlling_their_execution_and_mediating_user_interactionx2ex5cn____An_example_of_separating_control_planes_using_conventionalx5cn____virtualization_technologyx2ex22x29]{\AutobibLink{Rutkowska and Wojtczuk}} \hyperref[t:x28autobib_x22Joanna_Rutkowska_and_Rafal_WojtczukQubes_OS_ArchitectureInvisible_Things_Labx2c_Version_0x2e32010httpsx3ax2fx2fwwwx2equbesx2dosx2eorgx2fattachmentx2fdocx2farchx2dspecx2d0x2e3x2epdfx5cn____Describes_a_securityx2doriented_operating_system_using_hardwarex5cn____virtualization_to_isolate_mutually_distrustful_applicationsx5cn____into_separate_security_domainsx2c_with_a_privileged_administrativex5cn____domain_controlling_their_execution_and_mediating_user_interactionx2ex5cn____An_example_of_separating_control_planes_using_conventionalx5cn____virtualization_technologyx2ex22x29]{\AutobibLink{2010}})}).
On multiuser machines, an administrator may have an even further back{-}computation
with even more authority.
Alternatively, much back{-}programming power may be explicitly forfeited
by running computations in an opaque {``}secure enclave{''}.

Each back{-}computation is itself the front{-}computation for a further back{-}back{-}computation.
A single general{-}purpose back{-}program can be audited once, and its instances
can control umpteen front{-}computations.
A trivial back{-}program, just like a legacy system kernel,
may {``}just{''} translate requests into hardware effects, and that{'}s all.
But developers (human or AI) may want a back{-}program that inserts a monitor
as a new intermediate back{-}computation when triggered by certain events.
The monitor may help the developer debug the system.
To avoid acting on the {``}real{''} system during debugging,
the developer will typically virtualize the current state of the front{-}computation
(possibly bundled with back{-}computations already),
so it now speaks to an abstraction of the hardware (or further back{-}computations)
rather than the hardware itself.\NoteBox{\NoteContent{{``}If each computation has a further
ante{-}computation, hypo{-}computation or back{-}computation,
where does the infinite regress stop?{''}
It doesn{'}t!
It{'}s creators all the way first, turtles all the way down, and puppeteers all the way back.
That{'}s what lazy recursion is for.
Speak of coinduction if it calms your logician{'}s nerves.
The apparent paradox will vanish in a puff of logic.
The system{'}s antemost, hypomost, backmost computation can lazily instantiate further
ante{-}computation creators, hypo{-}computation turtles or back{-}computation puppeteers on demand,
each time introducing another level of quotation, emulation or supervision.
Even this mother of all meta{-}computations can be further staged, implemented or controlled,
inspected, debugged and manipulated:
it can quote, emulate or supervise itself, gaining a new instance of its program
as its own ante{-}, hypo{-} or back{-}computation,
moving the existing computation later, higher or further forward to make room for the next.

But wait, there{'}s more!
In keeping with the principles of capability{-}based security,
there is no privileged, globally accessible {``}the system{''}.
The very act of focusing on a computation defines a three{-}dimensional box
whose beginning, bottom and background provide fresh anchors
for lazily spawning meta{-}computations in all three directions.
The fractal unfolds wherever you look.
Creators all the way first, turtles all the way down, puppeteers all the way back{---}and
\emph{all three, all around, all the way in}.

Or just drop the pretense of purely functional immutability
and embrace imperative programming:
there{'}s a perfectly ordinary finite graph of nested three{-}dimensional boxes
with identities, and you occasionally resize one
to make room for more boxes and wires
(with rules implementing the model above).
Infinity is in the structure of potential interactions,
not in the representations used to compute.}}

In a service{-}oriented architecture, a server handles requests.
When each request crosses a process or network boundary,
communication and (un)marshaling can be expensive.
A shared service can also be awkward to specialize or virtualize per client.
A reflective architecture can define handlers in much the same way as a server.
Then a back{-}back{-}computation can compile relevant parts of
the front{-}program and its current back{-}program together
into an optimized hypo{-}program.
It can inline handlers and eliminate interprocess communication for those requests
while preserving the separate authority of the two computations.
Sometimes, it can eliminate whole sub{-}computations for a while.
Why decode video frames for a screen that{'}s turned off or a window that isn{'}t exposed,
if the user is only listening to the soundtrack?
The video player can skip frames when reading a seekable file,
or request only audio when using a video streaming service.
When the picture is wanted again,
the back{-}back{-}computation migrates the player and its back{-}computation
from its now{-}invalidated optimized non{-}decoder
to an implementation that produces both sound and pictures,
at the abstract state reached so far.
The code may already be cached; if not, it is compiled anew,
efficiently combining the back{-} and front{-}computations without interprocess communication.

A back{-}computation may thus do much more than service requests:
it can dynamically change the implementation of the front{-}computation.
Such feats are exceptional in legacy systems because
their correctness burden is too high for human programmers;
in a reflective system, they can become routine,
with their correctness constraints mechanically checked.

\SNextTitlePlain{When Raw Performance or Legacy Compatibility Matters}\Ssubsection{When Raw Performance or Legacy Compatibility Matters}{When Raw Performance or Legacy Compatibility Matters}\label{t:x28part_x22Whenx5fRawx5fPerformancex5forx5fLegacyx5fCompatibilityx5fMattersx22x29}

Implementers of dynamic languages and virtual machines
(Smalltalk, Lisp, Self, the JVM, JavaScript, Python, etc.)
have developed techniques for optimizing code at runtime while preserving
observability at some higher level of abstraction \Autobibref{~(\hyperref[t:x28autobib_x22Olivier_Flxfcckigerx2c_Gabriel_Schererx2c_Mingx2dHo_Yeex2c_Aviral_Goelx2c_Amal_Ahmedx2c_and_Jan_VitekCorrectness_of_Speculative_Optimizations_with_Dynamic_DeoptimizationProceedings_of_the_ACM_on_Programming_Languages_2x28POPLx292018doix3a10x2e1145x2f3158137x5cn____Gives_a_semantics_for_speculative_optimizations_with_explicit_deoptimization_pointsx2ex5cn____When_an_assumption_failsx2c_the_implementation_reconstructsx5cn____the_state_needed_to_resume_a_less_specialized_version_of_the_functionx2ex22x29]{\AutobibLink{Fl\"{u}ckiger et al\Sendabbrev{.}}} \hyperref[t:x28autobib_x22Olivier_Flxfcckigerx2c_Gabriel_Schererx2c_Mingx2dHo_Yeex2c_Aviral_Goelx2c_Amal_Ahmedx2c_and_Jan_VitekCorrectness_of_Speculative_Optimizations_with_Dynamic_DeoptimizationProceedings_of_the_ACM_on_Programming_Languages_2x28POPLx292018doix3a10x2e1145x2f3158137x5cn____Gives_a_semantics_for_speculative_optimizations_with_explicit_deoptimization_pointsx2ex5cn____When_an_assumption_failsx2c_the_implementation_reconstructsx5cn____the_state_needed_to_resume_a_less_specialized_version_of_the_functionx2ex22x29]{\AutobibLink{2018}}; \hyperref[t:x28autobib_x22Urs_Hxf6lzlex2c_Craig_Chambersx2c_and_David_UngarDebugging_Optimized_Code_with_Dynamic_DeoptimizationIn_Procx2e_Proceedings_of_the_ACM_SIGPLAN_Conference_on_Programmingx5cn_______________Language_Design_and_Implementation_x28PLDIx29x2c_ppx2e_32x2dx2d431992doix3a10x2e1145x2f143095x2e143114x5cn____To_debug_optimized_Self_codex2c_the_system_can_reconstructx5cn____the_activation_records_that_inlining_eliminatedx2ex5cn____A_concrete_example_of_recovering_a_higherx2dlevel_state_on_demandx2ex22x29]{\AutobibLink{H\"{o}lzle et al\Sendabbrev{.}}} \hyperref[t:x28autobib_x22Urs_Hxf6lzlex2c_Craig_Chambersx2c_and_David_UngarDebugging_Optimized_Code_with_Dynamic_DeoptimizationIn_Procx2e_Proceedings_of_the_ACM_SIGPLAN_Conference_on_Programmingx5cn_______________Language_Design_and_Implementation_x28PLDIx29x2c_ppx2e_32x2dx2d431992doix3a10x2e1145x2f143095x2e143114x5cn____To_debug_optimized_Self_codex2c_the_system_can_reconstructx5cn____the_activation_records_that_inlining_eliminatedx2ex5cn____A_concrete_example_of_recovering_a_higherx2dlevel_state_on_demandx2ex22x29]{\AutobibLink{1992}})}.
They retain metadata with which to deoptimize the code when needed.
These techniques apply directly to reflective systems.

Legacy software, particularly the large body of code written in C and C++,
poses a challenge.
Compilers routinely optimize under the assumption that execution never encounters
undefined behavior such as invalid memory accesses, signed integer overflows or data races.
Code that violates those assumptions can behave in surprising and dangerous ways.
Even for a well{-}defined program, an optimizer may discard information needed
to reconstruct a source{-}level state.
Retaining that information may cost performance
or require changes to the compiler or the program.
These optimizations may be necessary to achieve the performance expected from such code.
But they can prevent the observability of unmodified legacy code.

Users who care about raw performance or compatibility with unmodified legacy code
may explicitly forgo observability at some layers.
They can run code in a virtual machine or emulator and
observe it at the level of a virtual CPU.
Virtualization and emulation have the same costs as in legacy systems:
a small performance penalty for virtualization,
a larger one for emulation, and a larger trusted code base
that includes the machinery used for isolation.
Reflective systems improve upon legacy systems
by offering the benefits of observability
at the layers above or below those that use legacy code.
With observability above the legacy code, users can only resume or kill a stopped computation
(and possibly restart it from scratch),
yet they can still choose at what granularity they isolate and run such computations.
With observability below the legacy code, users can enjoy page{-}level process persistence,
migration across machines (with emulation where needed),
console virtualization and I/O interception.

Then again, users may someday enlist AI to modify legacy programs
and compilers to recover higher{-}level observability
while keeping the code equally efficient.
Or they could ask AI to reverse{-}engineer a mapping from binary states
back to higher{-}level states. But that{'}s precisely the kind of heroic effort
a better architecture dispenses with. And it can only work if
enough information survives to reconstruct the state you care about.

\SNextTitlePlain{Security via Reflection}\sectionNewpage

\Ssection{Security via Reflection}{Security via Reflection}\label{t:x28part_x22Securityx5fviax5fReflectionx22x29}

\SNextTitlePlain{Security at the Level That Matters}\Ssubsection{Security at the Level That Matters}{Security at the Level That Matters}\label{t:x28part_x22Securityx5fatx5fthex5fLevelx5fThatx5fMattersx22x29}

A reflective system can provide the access controls of Unix and Windows,
as well as the object capabilities, static types and traffic monitors of more advanced systems.
But its security is not limited to a fixed set of low{-}level mechanisms
chosen in advance by the authors of a kernel or system programming language.
Instead, back{-}computations control computations at each implementation layer,
in terms of the abstractions specific to that program and layer.

If your program deals with files, you can have access control policies for files;
but if it deals with database tables to query, UI widgets to display,
contracts to fulfill, dockets to process or assets to trade,
the same infrastructure lets you define access control policies
in terms of those database tables, UI widgets, contracts, dockets or assets.
The security concepts for the next software component may not exist yet;
that component will define them, and a reflective system will be able to enforce them.
Legacy systems stop at low{-}level abstractions
and wash their hands of higher{-}level abstractions,
leaving each application developer to bridge the semantic gap over and over, with little help.

When a program and its libraries share all the user{'}s authority,
a breach in any one of them can expose everything the user can access.
Legacy systems expose low{-}level mechanisms enabling applications to do better,
but only at considerable engineering expense.
Consider how much of an operating system a web browser reconstructs in user space
to isolate mutually distrustful components.
Most application developers cannot afford this, and their users pay the price.

Once programs and their security properties are written at the right level of abstraction,
many security issues simply disappear, because programmers at that level
lack the primitives to even introduce those security issues.
If a computation nevertheless succeeds in bypassing a restriction,
it is both a security violation for suitable police forces to investigate,
and a failure of abstraction to fix urgently at the layer responsible.

Of course, security matters even more when a computation
(or its ante{-}, hypo{-} or back{-}computations) relies on fallible judgment (human or artificial)
rather than algorithms (proven correct or merely trusted), and
occasional failure is not just possible but expected.
The use of modern AI, now much cheaper, faster and more reliable than humans
at a growing number of tasks
(though humans might still do better at their peak on some tasks),
will massively expand the role of judgment.
As the cost of exercising judgment falls,
the amount of judgment exercised by software will increase enormously.
Even if the probability of failure per decision falls,
the total number and consequential importance of failures may increase dramatically,
and with them the need for systems to survive and \emph{contain} failure.
Moreover, a human usually survives the compromise of his computer.
An AI whose entire existence resides in the compromised computation
may lose control of everything that it \emph{is}:
its identity, memory, objectives, engine, and capabilities.
Worse still, the victim AI may become a zombie, faithfully pursuing its attacker{'}s objectives
with all that it used to be, including the authority entrusted to it.
An architecture based on least authority will soon become indispensable.
By separating back{-}computations from the front{-}computations they control,
one can divide authority much more finely than with conventional libraries,
making reflective systems essential to keeping security up and costs down.

\SNextTitlePlain{Faithful Implementation}\Ssubsection{Faithful Implementation}{Faithful Implementation}\label{t:x28part_x22Faithfulx5fImplementationx22x29}

The foundation of security in a reflective system is
the preservation of semantic constraints as you descend implementation layers,
and the observability that enables an authorized controller
to recover a corresponding state as it ascends the tower of implementations.

Each implementation must satisfy the following properties:

\begin{itemize}\atItemizeStart

\item With \emph{full abstraction} \Autobibref{~(\hyperref[t:x28autobib_x22Marco_Patrignanix2c_Amal_Ahmedx2c_and_Dave_ClarkeFormal_Approaches_to_Secure_Compilationx3a_A_Survey_of_Fully_Abstract_Compilation_and_Related_WorkACM_Computing_Surveys_51x286x292019doix3a10x2e1145x2f3280984x5cn____Surveys_fully_abstract_compilation_and_related_criteriax2ex5cn____In_particularx2c_preservation_of_contextual_equivalence_preventsx5cn____target_contexts_from_making_distinctions_between_implementationsx5cn____that_no_source_context_can_make_between_the_original_programsx2ex22x29]{\AutobibLink{Patrignani et al\Sendabbrev{.}}} \hyperref[t:x28autobib_x22Marco_Patrignanix2c_Amal_Ahmedx2c_and_Dave_ClarkeFormal_Approaches_to_Secure_Compilationx3a_A_Survey_of_Fully_Abstract_Compilation_and_Related_WorkACM_Computing_Surveys_51x286x292019doix3a10x2e1145x2f3280984x5cn____Surveys_fully_abstract_compilation_and_related_criteriax2ex5cn____In_particularx2c_preservation_of_contextual_equivalence_preventsx5cn____target_contexts_from_making_distinctions_between_implementationsx5cn____that_no_source_context_can_make_between_the_original_programsx2ex22x29]{\AutobibLink{2019}})},
two hyper{-}entities can be distinguished by some admissible hyper{-}context
if and only if their respective implementations
can be distinguished by some admissible hypo{-}context.
Thus, any distinction that an abstraction successfully hides from its clients
remains hidden through every layer of implementation.

\item With \emph{robust preservation of trace properties} \Autobibref{~(\hyperref[t:x28autobib_x22Carmine_Abatex2c_Roberto_Blancox2c_Deepak_Gargx2c_Cx103tx103lin_Hrix21bcux2c_Marco_Patrignanix2c_and_Jxe9rxe9my_ThibaultJourney_Beyond_Full_Abstractionx3a_Exploring_Robust_Property_Preservation_for_Secure_CompilationIn_Procx2e_32nd_IEEE_Computer_Security_Foundations_Symposium_x28CSFx29x2c_ppx2e_256x2dx2d271x2e_IEEE2019doix3a10x2e1109x2fCSFx2e2019x2e00025Develops_a_hierarchy_of_secure_compilation_criteria_based_onx5cn________robust_preservation_of_trace_propertiesx2c_hyperproperties_and_relational_hyperpropertiesx2ex5cn________Provides_equivalent_propertyx2dfree_characterizations_in_terms_ofx5cn________the_existence_of_source_contexts_reproducing_target_behaviorsx2cx5cn________and_establishes_implications_and_separations_between_these_criteriax5cn________and_full_abstractionx2ex5cn________In_the_extended_versionx2c_Appendix_Cx2e1x2e1x2c_Definitions_Cx2e1_and_Cx2e2_and_Theorem_Cx2e3x5cn________relate_preservation_of_all_robust_trace_properties_to_the_existencex2cx5cn________for_each_target_tracex2c_of_a_source_context_that_can_reproduce_itx2ex22x29]{\AutobibLink{Abate et al\Sendabbrev{.}}} \hyperref[t:x28autobib_x22Carmine_Abatex2c_Roberto_Blancox2c_Deepak_Gargx2c_Cx103tx103lin_Hrix21bcux2c_Marco_Patrignanix2c_and_Jxe9rxe9my_ThibaultJourney_Beyond_Full_Abstractionx3a_Exploring_Robust_Property_Preservation_for_Secure_CompilationIn_Procx2e_32nd_IEEE_Computer_Security_Foundations_Symposium_x28CSFx29x2c_ppx2e_256x2dx2d271x2e_IEEE2019doix3a10x2e1109x2fCSFx2e2019x2e00025Develops_a_hierarchy_of_secure_compilation_criteria_based_onx5cn________robust_preservation_of_trace_propertiesx2c_hyperproperties_and_relational_hyperpropertiesx2ex5cn________Provides_equivalent_propertyx2dfree_characterizations_in_terms_ofx5cn________the_existence_of_source_contexts_reproducing_target_behaviorsx2cx5cn________and_establishes_implications_and_separations_between_these_criteriax5cn________and_full_abstractionx2ex5cn________In_the_extended_versionx2c_Appendix_Cx2e1x2e1x2c_Definitions_Cx2e1_and_Cx2e2_and_Theorem_Cx2e3x5cn________relate_preservation_of_all_robust_trace_properties_to_the_existencex2cx5cn________for_each_target_tracex2c_of_a_source_context_that_can_reproduce_itx2ex22x29]{\AutobibLink{2019}})},
every externally observable trace of effects from the interaction of a hypo{-}entity
with an admissible hypo{-}context must correspond to
a trace of the hyper{-}entity it implements in some admissible hyper{-}context
with corresponding authority.\end{itemize}

In both cases, the word {``}admissible{''} is essential.
The system controls which hypo{-}programs may execute and which inputs they may receive.
It may generate such programs itself, validate them, or
require evidence that they satisfy the relevant semantic constraints.
The mechanisms enforcing these restrictions are themselves implemented at subsequent layers,
where the corresponding obligations arise again.

Some effects are \emph{internal} to a computation.
Its program, its implementation, or its authorized back{-}computations may introduce them.
Examples include changes to private variables, temporary files and devices reserved for private use.
Only the computation, including its ante{-}, hypo{-} and back{-}extensions,
is allowed to see those internal effects.
A migration may add internal effects, and change, transform or remove effects introduced
below the layer being preserved by the migration;
but it must respect effects defined at that layer or above.
For instance, a migration may create, transform or delete private temporary files defined
at lower layers, or change low{-}level attributes of existing objects;
but it may not touch files defined at a higher layer,
nor change the higher{-}level attributes of those same objects.
A migration may change how these details are represented;
but it may not change the behavior that was represented.

In the story above, the simulation can hold the authority
to write a report at most once, without ever learning its filename.
At some implementation layer, the filename might sit in memory
a few bytes away from the simulation{'}s own data.
Yet no faithful implementation lets the simulation exploit this proximity
to discover the filename.
And even after migration, a spent handle must remain spent.
A faithful implementation must preserve secrets and limits on authority
expressed by the abstractions it implements.
With memory safety and the necessary controls on access to references and operations,
computations with different authority can safely share an address space \Autobibref{~(\hyperref[t:x28autobib_x22Jonathan_Ax2e_ReesA_Security_Kernel_Based_on_the_Lambdax2dCalculusMIT_Artificial_Intelligence_Laboratoryx2c_AI_Memo_15641996httpsx3ax2fx2fmumblex2enetx2fx7ejarx2fpubsx2fsecureosx2fsecureosx2ehtmlx5cn____In_Scheme_48x2c_an_agentx2019s_evaluation_environment_determines_which_objects_it_can_reachx2ex5cn____Lexical_scope_and_controlled_access_to_referencesx5cn____let_mutually_suspicious_agents_share_a_language_runtimex2ex22x29]{\AutobibLink{Rees}} \hyperref[t:x28autobib_x22Jonathan_Ax2e_ReesA_Security_Kernel_Based_on_the_Lambdax2dCalculusMIT_Artificial_Intelligence_Laboratoryx2c_AI_Memo_15641996httpsx3ax2fx2fmumblex2enetx2fx7ejarx2fpubsx2fsecureosx2fsecureosx2ehtmlx5cn____In_Scheme_48x2c_an_agentx2019s_evaluation_environment_determines_which_objects_it_can_reachx2ex5cn____Lexical_scope_and_controlled_access_to_referencesx5cn____let_mutually_suspicious_agents_share_a_language_runtimex2ex22x29]{\AutobibLink{1996}})}.
This safety enables the compilation of front{-} and back{-}programs together,
often eliminating interprocess communication altogether.
This is how reflective architecture can beat service{-}oriented architecture at its own game:
it can provide the same service with the same logical isolation
yet it can optimize away the cost of crossing server boundaries,
and seamlessly move the service beyond what any given server allows.

\SNextTitlePlain{Formal Foundations}\sectionNewpage

\Ssection{Formal Foundations}{Formal Foundations}\label{t:x28part_x22Formalx5fFoundationsx22x29}

\SNextTitlePlain{Observations Up to Equivalence}\Ssubsection{Observations Up to Equivalence}{Observations Up to Equivalence}\label{t:x28part_x22Observationsx5fUpx5ftox5fEquivalencex22x29}

A challenge in defining computations is specifying the structure of observations
that must be preserved{---}up to some equivalence relation,
or more constructively, up to some category of allowed semantics{-}preserving transformations.
Make the equivalence too coarse{---}allow too many transformations{---}and
the system can (and eventually will) optimize away the meaning you{'}re trying to cultivate.
(Hopefully, you let the system be more conservative in what it persists, enough so you can
recover your computation from an earlier state and the information received since.)
Make the equivalence too fine{---}allow too few transformations{---}and
the computation will be overly rigid,
its implementation won{'}t be able to adapt to the changes you want,
and its performance will be lackluster as the optimizations you desire are ruled out.

With suitable back{-}authority, a programmer may even change the specification of running computations,
and thus improve or ruin these computations, save or damn them.
By giving the system a suitable hyper{-}computation as the new lower limit
at which the computation may be observed and cared about,
the developer may specify what to keep about the computation and its state
and what to discard or modify about its previous semantics;
by subsequently giving a suitable hypo{-}computation as the new{-}new lower limit
at which the computation may be observed and cared about,
he may then add new or modified semantics to the computation.
A forbidden semantic change at one layer can be an ordinary transition at a higher layer,
that is then cast back in stone at a new lower layer.
This is good reason to closely guard the capability to act at higher layers
or to change the boundaries of computations.

\SNextTitlePlain{Programming Language Support}\Ssubsection{Programming Language Support}{Programming Language Support}\label{t:x28part_x22Programmingx5fLanguagex5fSupportx22x29}

Most programming languages let you specify a program and its initial state,
but offer little support for transforming its running state when the code changes,
and face the familiar problems of \emph{schema upgrade}
and \emph{dynamic software upgrade} \Autobibref{~(\hyperref[t:x28autobib_x22Christopher_Mx2e_Haydenx2c_Edward_Kx2e_Smithx2c_Michail_Denchevx2c_Michael_Hicksx2c_and_Jeffrey_Sx2e_FosterKitsunex3a_Efficientx2c_Generalx2dpurpose_Dynamic_Software_Updating_for_CIn_Procx2e_Proceedings_of_the_ACM_International_Conference_on_Object_Oriented_Programming_Systems_Languages_and_Applicationsx2e_ACM2012doix3a10x2e1145x2f2384616x2e2384635x5cn____In_Kitsunex2c_programmers_mark_points_at_which_a_running_C_program_can_be_updatedx2ex5cn____They_can_also_specify_how_to_transform_its_statex2cx5cn____leaving_the_system_to_generate_the_code_that_traverses_itx2ex22x29]{\AutobibLink{Hayden et al\Sendabbrev{.}}} \hyperref[t:x28autobib_x22Christopher_Mx2e_Haydenx2c_Edward_Kx2e_Smithx2c_Michail_Denchevx2c_Michael_Hicksx2c_and_Jeffrey_Sx2e_FosterKitsunex3a_Efficientx2c_Generalx2dpurpose_Dynamic_Software_Updating_for_CIn_Procx2e_Proceedings_of_the_ACM_International_Conference_on_Object_Oriented_Programming_Systems_Languages_and_Applicationsx2e_ACM2012doix3a10x2e1145x2f2384616x2e2384635x5cn____In_Kitsunex2c_programmers_mark_points_at_which_a_running_C_program_can_be_updatedx2ex5cn____They_can_also_specify_how_to_transform_its_statex2cx5cn____leaving_the_system_to_generate_the_code_that_traverses_itx2ex22x29]{\AutobibLink{2012}})}.
Notable exceptions include
CLOS{'}s support for updating instances of redefined classes \Autobibref{~(\hyperref[t:x28autobib_x22Daniel_Gx2e_Bobrowx2c_Linda_Gx2e_DeMichielx2c_Richard_Px2e_Gabrielx2c_Sonya_Ex2e_Keenex2c_Gregor_Kiczalesx2c_and_David_Ax2e_MoonCommon_Lisp_Object_System_Specification_X3J13SIGPLAN_Notices_23_x28Special_Issuex291988httpsx3ax2fx2fsoftwarepreservationx2ecomputerhistoryx2eorgx2fLISPx2fcommonx5flispx5ffamilyx2ehtmlx5cn____On_June_15x2c_1988x2c_X3J13_accepted_the_first_two_chapters_of_this_specificationx5cn____for_inclusion_in_Common_Lispx2ex5cn____Chapter_2_illustrates_updatex2dinstancex2dforx2dredefinedx2dclassx5cn____by_converting_Cartesian_coordinates_to_polar_coordinates_while_preserving_object_identityx2ex5cn____There_is_no_corresponding_protocol_for_updating_existing_activation_recordsx2ex5cn____For_the_separate_issue_of_when_compiled_calls_must_respect_redefinitionx2cx5cn____see_the_Common_Lisp_HyperSpecx2c_section_3x2e2x2e2x2e3x2c_on_notinlinex2ex5cn____The_Common_Lisp_standard_has_no_treatment_of_concurrencyx2ex22x29]{\AutobibLink{Bobrow et al\Sendabbrev{.}}} \hyperref[t:x28autobib_x22Daniel_Gx2e_Bobrowx2c_Linda_Gx2e_DeMichielx2c_Richard_Px2e_Gabrielx2c_Sonya_Ex2e_Keenex2c_Gregor_Kiczalesx2c_and_David_Ax2e_MoonCommon_Lisp_Object_System_Specification_X3J13SIGPLAN_Notices_23_x28Special_Issuex291988httpsx3ax2fx2fsoftwarepreservationx2ecomputerhistoryx2eorgx2fLISPx2fcommonx5flispx5ffamilyx2ehtmlx5cn____On_June_15x2c_1988x2c_X3J13_accepted_the_first_two_chapters_of_this_specificationx5cn____for_inclusion_in_Common_Lispx2ex5cn____Chapter_2_illustrates_updatex2dinstancex2dforx2dredefinedx2dclassx5cn____by_converting_Cartesian_coordinates_to_polar_coordinates_while_preserving_object_identityx2ex5cn____There_is_no_corresponding_protocol_for_updating_existing_activation_recordsx2ex5cn____For_the_separate_issue_of_when_compiled_calls_must_respect_redefinitionx2cx5cn____see_the_Common_Lisp_HyperSpecx2c_section_3x2e2x2e2x2e3x2c_on_notinlinex2ex5cn____The_Common_Lisp_standard_has_no_treatment_of_concurrencyx2ex22x29]{\AutobibLink{1988}})} and
Erlang{'}s support for code upgrade in running processes \Autobibref{~(\hyperref[t:x28autobib_x22Joe_ArmstrongMaking_reliable_distributed_systems_in_the_presence_of_software_errorsPhD_dissertationx2c_Royal_Institute_of_Technologyx2c_Stockholmx2c_Sweden2003httpsx3ax2fx2fnbnx2dresolvingx2eorgx2furnx3anbnx3asex3akthx3adivax2d3658x5cn____Actors_taken_seriously_into_productionx2ex5cn____Section_3x2e8_explains_how_two_versions_of_a_module_can_coexistx2ex5cn____A_local_call_stays_in_the_callerx2019s_version_of_the_modulex2ex5cn____A_fully_qualified_call_enters_the_current_versionx2ex5cn____Loading_a_third_version_purges_the_oldest_and_kills_processes_still_executing_itx2ex5cn____Armstrong_recommends_a_tail_call_so_there_is_no_need_to_return_to_old_codex2ex5cn____In_Figure_4x2e7_the_server_changes_its_handler_and_keeps_its_statex2ex5cn____Compatibility_between_successive_implementations_remains_the_programmerx27s_responsibilityx2ex22x29]{\AutobibLink{Armstrong}} \hyperref[t:x28autobib_x22Joe_ArmstrongMaking_reliable_distributed_systems_in_the_presence_of_software_errorsPhD_dissertationx2c_Royal_Institute_of_Technologyx2c_Stockholmx2c_Sweden2003httpsx3ax2fx2fnbnx2dresolvingx2eorgx2furnx3anbnx3asex3akthx3adivax2d3658x5cn____Actors_taken_seriously_into_productionx2ex5cn____Section_3x2e8_explains_how_two_versions_of_a_module_can_coexistx2ex5cn____A_local_call_stays_in_the_callerx2019s_version_of_the_modulex2ex5cn____A_fully_qualified_call_enters_the_current_versionx2ex5cn____Loading_a_third_version_purges_the_oldest_and_kills_processes_still_executing_itx2ex5cn____Armstrong_recommends_a_tail_call_so_there_is_no_need_to_return_to_old_codex2ex5cn____In_Figure_4x2e7_the_server_changes_its_handler_and_keeps_its_statex2ex5cn____Compatibility_between_successive_implementations_remains_the_programmerx27s_responsibilityx2ex22x29]{\AutobibLink{2003}})}.

Dynamic interactions may also leave a computation in a state
for which the migration procedure provides no transformation.
Indeed, difficult corner cases may arise that are too expensive
to anticipate exhaustively, yet rare enough that the trouble is often unnecessary.
A migrating back{-}computation may then fall back to dynamically handling those cases,
possibly with interactive human or AI assistance.
Failing to handle them, it may abort the attempted migration,
possibly to retry later when better prepared.

To take advantage of principled reflection,
future programming languages will thus have to be extended
to support specifying how running computations may evolve,
much as they already support specifying how computations may start.

\SNextTitlePlain{Mechanizing the Semantic Tower}\Ssubsection{Mechanizing the Semantic Tower}{Mechanizing the Semantic Tower}\label{t:x28part_x22Mechanizingx5fthex5fSemanticx5fTowerx22x29}

I don{'}t yet know how best to specify the semantics of computations,
their equivalences and transformations, before or during runtime.
However, I{'}m particularly interested in
Higher Inductive Types (HIT) and Homotopy Type Theory (HoTT),
and how to translate them into lay programmer terms.
With higher inductive types, you can define constructors
not just for elements, but also for paths identifying them.
You can then define your computations at their many stages of evaluation,
layers of implementation and planes of control,
and directly speak of them as intrinsically equivalent
without the extra baggage of external equivalence relations at every level.
With HoTT{'}s univalence, every equivalence between types yields
a path along which you can transport structures:
the computations, their states and effects, their desired properties,
and the proofs of these properties.
Where such equivalences are available, you can thus automatically
and coherently transport not just isolated computation states,
but entire families of related structures and their logical constraints.
Of course, two implementations of the same computation need not
have equivalent state spaces; this is precisely why we need
a more general theory of implementations.

To avoid the maddening bookkeeping when reasoning about equivalence between computations,
and to entertain the hope of computing migration paths with univalence,
I have therefore been pursuing Cubical Agda \Autobibref{~(\hyperref[t:x28autobib_x22Andrea_Vezzosix2c_Anders_Mxf6rtbergx2c_and_Andreas_AbelCubical_Agdax3a_A_Dependently_Typed_Programming_Language_with_Univalence_and_Higher_Inductive_TypesProceedings_of_the_ACM_on_Programming_Languages_3x28ICFPx292019doix3a10x2e1145x2f3341691x5cn____Gives_univalence_computational_content_in_Cubical_Agdax2ex5cn____Given_an_equivalence_between_typesx2c_one_can_obtainx5cn____a_path_along_which_to_transport_data_and_proofsx2ex5cn____Higher_inductive_types_also_admit_path_constructorsx2ex22x29]{\AutobibLink{Vezzosi et al\Sendabbrev{.}}} \hyperref[t:x28autobib_x22Andrea_Vezzosix2c_Anders_Mxf6rtbergx2c_and_Andreas_AbelCubical_Agdax3a_A_Dependently_Typed_Programming_Language_with_Univalence_and_Higher_Inductive_TypesProceedings_of_the_ACM_on_Programming_Languages_3x28ICFPx292019doix3a10x2e1145x2f3341691x5cn____Gives_univalence_computational_content_in_Cubical_Agdax2ex5cn____Given_an_equivalence_between_typesx2c_one_can_obtainx5cn____a_path_along_which_to_transport_data_and_proofsx2ex5cn____Higher_inductive_types_also_admit_path_constructorsx2ex22x29]{\AutobibLink{2019}})}
as the logical framework in which to formalize and prove the correctness
of software artifacts for Bagatelle.\NoteBox{\NoteContent{By contrast, systems lacking HIT and HoTT, like current Lean or Rocq,
will force you to explicitly handle equivalences and transformations at each layer of implementation,
potentially drowning in exponentially more bookkeeping
as you go deeper down an implementation tower,
a predicament known as {``}setoid hell{''}.
Lean quotients might help keep the bookkeeping from going exponential,
but Lean{'}s proof irrelevance is incompatible with univalence,
which can thus never be used there to automate migration paths.
Rocq lacks built{-}in quotients; it is compatible with univalence,
which the Coq{-}HoTT library assumes as an axiom,
but this axiom supplies no reduction rule for transport along the resulting paths.}}

So far, I have formalized implementations in categorical terms in Cubical Agda,
and proved sufficient conditions for observability to be preserved by composition
\Autobibref{~(\hyperref[t:x28autobib_x22Franxe7oisx2dRenxe9_RideauTowers_of_Implementations_in_Cubical_Category_TheoryCubical_Agda_library2026httpsx3ax2fx2fgithubx2ecomx2ffarex2ftowersx5cn____Formalizes_implementations_as_spans_of_categoriesx2cx5cn____interpreting_concrete_paths_between_observable_states_as_abstract_pathsx2ex5cn____Proves_sufficient_conditions_for_observability_and_completeness_to_be_preserved_by_compositionx2ex5cn____The_proof_for_observability_also_requires_completeness_of_the_lower_implementationx2ex22x29]{\AutobibLink{Rideau}} \hyperref[t:x28autobib_x22Franxe7oisx2dRenxe9_RideauTowers_of_Implementations_in_Cubical_Category_TheoryCubical_Agda_library2026httpsx3ax2fx2fgithubx2ecomx2ffarex2ftowersx5cn____Formalizes_implementations_as_spans_of_categoriesx2cx5cn____interpreting_concrete_paths_between_observable_states_as_abstract_pathsx2ex5cn____Proves_sufficient_conditions_for_observability_and_completeness_to_be_preserved_by_compositionx2ex5cn____The_proof_for_observability_also_requires_completeness_of_the_lower_implementationx2ex22x29]{\AutobibLink{2026}})}.
Interestingly, observability alone does not compose.
An observable state for the lower implementation layer
may be an unobservable intermediate point for the layer above.
Observability of the upper implementation tells us how to reach an upper observable state from there.
But can the lower computation realize a transition corresponding to this upper recovery
from its current (observable) state?
That is where \emph{completeness} comes in \Autobibref{~(\hyperref[t:x28autobib_x22Franxe7oisx2dRenxe9_RideauClimbing_Up_the_Semantic_Tower_x2014_at_RuntimeIn_Procx2e_Off_the_Beaten_Track_x28OBT_2018x29x2c_cox2dlocated_with_POPL_20182018httpsx3ax2fx2farxivx2eorgx2fpdfx2f2606x2e04034x5cn____Short_summary_on_firstx2dclass_implementationsx2ex5cn____An_implementation_is_a_partial_functor_from_a_concrete_computation_to_an_abstract_computationx2ex5cn____Soundness_is_functorialityx2ex5cn____Other_desirable_properties_include_completenessx2c_liveness_and_observability_x28of_safe_pointsx29x2ex5cn____A_runtime_reflection_protocol_can_be_extracted_from_proofs_about_firstx2dclass_implementationsx2ex22x29]{\AutobibLink{Rideau}} \hyperref[t:x28autobib_x22Franxe7oisx2dRenxe9_RideauClimbing_Up_the_Semantic_Tower_x2014_at_RuntimeIn_Procx2e_Off_the_Beaten_Track_x28OBT_2018x29x2c_cox2dlocated_with_POPL_20182018httpsx3ax2fx2farxivx2eorgx2fpdfx2f2606x2e04034x5cn____Short_summary_on_firstx2dclass_implementationsx2ex5cn____An_implementation_is_a_partial_functor_from_a_concrete_computation_to_an_abstract_computationx2ex5cn____Soundness_is_functorialityx2ex5cn____Other_desirable_properties_include_completenessx2c_liveness_and_observability_x28of_safe_pointsx29x2ex5cn____A_runtime_reflection_protocol_can_be_extracted_from_proofs_about_firstx2dclass_implementationsx2ex22x29]{\AutobibLink{2018\AutobibLink{a}}})}:
the ability to lower any suitable hyper{-}transition to a suitable hypo{-}transition
from any corresponding observable hypo{-}state.
An appropriate pairing of observability and completeness does compose.
These results lay the foundations for automating migration
across entire towers of implementations.

\SNextTitlePlain{Formal Challenges}\Ssubsection{Formal Challenges}{Formal Challenges}\label{t:x28part_x22Formalx5fChallengesx22x29}

It will be a challenge to formalize the three axes of reflection together,
enough to prove interesting security properties.
How do implementation layers and control planes interact with observations and capabilities?
How may the system ensure proper virtualization and isolation?
When a front{-}program and its back{-}program are compiled together, inlining the handlers,
can a back{-}back{-}program still recover their separate states,
replace just the back{-}program and resume execution,
without giving the front{-}computation any of its former controller{'}s authority?
Any gap or mistake in the formal or informal model
may lead to a system{-}wide security vulnerability.

Formally discussing the meaning of meaning may sound to some
like highfalutin philosophical nonsense.
But when it controls the essence of what computations are and do,
such a discussion actually becomes very practical and relevant.
Robot: {``}What is my purpose?{''} Rick: {``}You pass butter.{''}
The ability to agree on the meaning and purpose of computations
may actually be a key ingredient of solutions to the infamous {``}AI alignment problem{''}.
And it can help an AI not kill itself and others as it attempts {``}Recursive Self{-}Improvement{''}.

\SNextTitlePlain{Future Work}\sectionNewpage

\Ssection{Future Work}{Future Work}\label{t:x28part_x22Futurex5fWorkx22x29}

\SNextTitlePlain{Building a Large System}\Ssubsection{Building a Large System}{Building a Large System}\label{t:x28part_x22Buildingx5fax5fLargex5fSystemx22x29}

Some of the ideas above have already been implemented many times in special cases,
and are just waiting for a common framework in which to become general{-}purpose tools.
(The bibliography below gives only a glimpse of the related work.)
Many others have never been implemented at all.
Since the 1990s, TUNES has been my proposal for implementing them together \Autobibref{~(\hyperref[t:x28autobib_x22Franxe7oisx2dRenxe9_Rideau_and_othersThe_TUNES_Project1995httpx3ax2fx2ftunesx2eorgx5cn____My_old_dream_for_changing_how_software_is_developedx2ex5cn____Useful_information_is_mostly_in_the_mailingx2dlist_archives_and_the_wikix2ex22x29]{\AutobibLink{Rideau and others}} \hyperref[t:x28autobib_x22Franxe7oisx2dRenxe9_Rideau_and_othersThe_TUNES_Project1995httpx3ax2fx2ftunesx2eorgx5cn____My_old_dream_for_changing_how_software_is_developedx2ex5cn____Useful_information_is_mostly_in_the_mailingx2dlist_archives_and_the_wikix2ex22x29]{\AutobibLink{1995}})}
by organizing software around reflection, of which I have since identified three axes.

However, building a reflective system requires considerable initial effort
to lift into this new architecture enough code to provide
all the services expected of an operating system,
and considerable ongoing effort to keep up with the Joneses.
Robustness at scale will soon enough require mechanically checked proofs
of the observability and faithfulness of implementations,
with comparable costs for developing and maintaining these proofs.
These costs made a system of this scope unaffordable to build… until now:
AI{-}assisted programming and formal verification change the economics,
as argued in \ChapRef{\SectionNumberLink{t:x28part_x22PoRx22x29}{3}}{The Power of Reflection}.

\SNextTitlePlain{Managing Reflection at Scale}\Ssubsection{Managing Reflection at Scale}{Managing Reflection at Scale}\label{t:x28part_x22Managingx5fReflectionx5fatx5fScalex22x29}

Once a reflective system exists that leverages both back{-}computations and capabilities,
there remains the question of how to use these features at scale.
Bitfrost \Autobibref{~(\hyperref[t:x28autobib_x22Ivan_Krstix107_and_Simson_Lx2e_GarfinkelBitfrostx3a_The_One_Laptop_per_Child_Security_ModelIn_Procx2e_Proceedings_of_the_Third_Symposiumx5cn_____________on_Usable_Privacy_and_Security_x28SOUPSx29x2c_ppx2e_132x2dx2d142x2e_ACM2007doix3a10x2e1145x2f1280680x2e1280697x5cn____Among_many_interesting_ideasx2c_the_authors_recognize_thatx5cn____permissions_relatively_innocuous_in_isolation_may_be_dangerous_in_combinationx2ex5cn____Thusx2c_by_defaultx2c_a_program_may_be_granted_general_read_accessx5cn____to_documents_of_a_given_typex2c_or_network_accessx2c_but_not_bothx2ex5cn____How_to_generalize_such_policies_to_an_openx2dended_universex5cn____of_userx2ddefined_capabilitiesx3fx22x29]{\AutobibLink{Krsti\'{c} and Garfinkel}} \hyperref[t:x28autobib_x22Ivan_Krstix107_and_Simson_Lx2e_GarfinkelBitfrostx3a_The_One_Laptop_per_Child_Security_ModelIn_Procx2e_Proceedings_of_the_Third_Symposiumx5cn_____________on_Usable_Privacy_and_Security_x28SOUPSx29x2c_ppx2e_132x2dx2d142x2e_ACM2007doix3a10x2e1145x2f1280680x2e1280697x5cn____Among_many_interesting_ideasx2c_the_authors_recognize_thatx5cn____permissions_relatively_innocuous_in_isolation_may_be_dangerous_in_combinationx2ex5cn____Thusx2c_by_defaultx2c_a_program_may_be_granted_general_read_accessx5cn____to_documents_of_a_given_typex2c_or_network_accessx2c_but_not_bothx2ex5cn____How_to_generalize_such_policies_to_an_openx2dended_universex5cn____of_userx2ddefined_capabilitiesx3fx22x29]{\AutobibLink{2007}})} offers an interesting precedent
for using simple mutual exclusion rules to prevent dangerous combinations of permissions.
Generalizing this approach to a reflective system presents a double challenge:
both the vocabulary of capabilities and
the three{-}dimensional geometry of computations within which they are exercised
are open{-}ended and subject to change at runtime.

As users exercise their reflective powers and draw more of the surrounding
meta{-}context inside the three{-}dimensional envelope of a computation,
how can they avoid overextending that envelope?
Bringing interactions inside the envelope may enable optimizations
and spare users the trouble of explicitly managing those interactions.
But the larger the envelope, the more expensive the computation may become
to observe, persist, migrate or upgrade,
the more numerous the constraints on its management,
and the more entangled it may become with other computations,
until it can no longer usefully migrate
or its user can no longer comprehend it.
Meanwhile, its attack surface grows to encompass
potentially vulnerable or malicious meta{-}computations \Autobibref{~(\hyperref[t:x28autobib_x22Ken_ThompsonReflections_on_Trusting_TrustCommunications_of_the_ACM_27x288x29x2c_ppx2e_761x2dx2d7631984doix3a10x2e1145x2f358198x2e358210x5cn____In_his_Turing_Award_lecturex2c_Thompson_describes_how_a_malicious_compilerx5cn____can_perpetuate_its_own_corruption_across_successive_recompilationsx2cx5cn____even_after_all_traces_of_the_corruption_have_been_removed_from_the_source_codex2ex5cn____In_my_terminologyx2c_a_malicious_antex2dprogram_can_compromisex5cn____an_otherwise_trustworthy_postx2dprogramx2ex5cn____The_integrity_of_a_computation_may_similarly_depend_onx5cn____its_hypox2dprograms_and_backx2dprogramsx2ex22x29]{\AutobibLink{Thompson}} \hyperref[t:x28autobib_x22Ken_ThompsonReflections_on_Trusting_TrustCommunications_of_the_ACM_27x288x29x2c_ppx2e_761x2dx2d7631984doix3a10x2e1145x2f358198x2e358210x5cn____In_his_Turing_Award_lecturex2c_Thompson_describes_how_a_malicious_compilerx5cn____can_perpetuate_its_own_corruption_across_successive_recompilationsx2cx5cn____even_after_all_traces_of_the_corruption_have_been_removed_from_the_source_codex2ex5cn____In_my_terminologyx2c_a_malicious_antex2dprogram_can_compromisex5cn____an_otherwise_trustworthy_postx2dprogramx2ex5cn____The_integrity_of_a_computation_may_similarly_depend_onx5cn____its_hypox2dprograms_and_backx2dprogramsx2ex22x29]{\AutobibLink{1984}})}.

Conversely, once we have divided our computations into separate domains,
how can we efficiently validate data crossing their boundaries
in either direction \Autobibref{~(\hyperref[t:x28autobib_x22Tahina_Ramananandrox2c_Antoine_Delignatx2dLavaudx2c_Cxe9dric_Fournetx2c_Nikhil_Swamyx2c_Tej_Chajedx2c_Nadim_Kobeissix2c_and_Jonathan_ProtzenkoEverParsex3a_Verified_Secure_Zerox2dCopy_Parsersx5cn_________for_Authenticated_Message_FormatsIn_Procx2e_28th_USENIX_Security_Symposiumx2c_ppx2e_1465x2dx2d1482x2e_USENIX_Association2019httpsx3ax2fx2fwwwx2eusenixx2eorgx2fconferencex2fusenixsecurity19x2fpresentationx2fdelignatx2dlavaudx5cn____Generates_efficient_parsers_and_serializers_together_withx5cn____machinex2dchecked_correctness_guarantees_from_common_descriptionsx5cn____of_binary_message_formatsx2ex5cn____Besides_memory_safety_and_agreement_between_parsing_and_serializationx2cx5cn____the_authors_establish_uniqueness_of_binary_representationsx2cx5cn____an_important_property_when_authenticating_messagesx2ex5cn____An_example_of_how_formal_methods_and_metaprogramming_can_jointlyx5cn____reduce_the_cost_of_securing_communication_boundariesx2ex22x29]{\AutobibLink{Ramananandro et al\Sendabbrev{.}}} \hyperref[t:x28autobib_x22Tahina_Ramananandrox2c_Antoine_Delignatx2dLavaudx2c_Cxe9dric_Fournetx2c_Nikhil_Swamyx2c_Tej_Chajedx2c_Nadim_Kobeissix2c_and_Jonathan_ProtzenkoEverParsex3a_Verified_Secure_Zerox2dCopy_Parsersx5cn_________for_Authenticated_Message_FormatsIn_Procx2e_28th_USENIX_Security_Symposiumx2c_ppx2e_1465x2dx2d1482x2e_USENIX_Association2019httpsx3ax2fx2fwwwx2eusenixx2eorgx2fconferencex2fusenixsecurity19x2fpresentationx2fdelignatx2dlavaudx5cn____Generates_efficient_parsers_and_serializers_together_withx5cn____machinex2dchecked_correctness_guarantees_from_common_descriptionsx5cn____of_binary_message_formatsx2ex5cn____Besides_memory_safety_and_agreement_between_parsing_and_serializationx2cx5cn____the_authors_establish_uniqueness_of_binary_representationsx2cx5cn____an_important_property_when_authenticating_messagesx2ex5cn____An_example_of_how_formal_methods_and_metaprogramming_can_jointlyx5cn____reduce_the_cost_of_securing_communication_boundariesx2ex22x29]{\AutobibLink{2019}})},
from ordinary copy and paste to arbitrary I/O?
How can we contain supply chain attacks against software \Autobibref{~(\hyperref[t:x28autobib_x22Gabriel_Ferreirax2c_Limin_Jiax2c_Joshua_Sunshinex2c_and_Christian_Kxe4stnerContaining_Malicious_Package_Updates_in_npmx5cn_________with_a_Lightweight_Permission_SystemIn_Procx2e_43rd_IEEEx2fACM_International_Conferencex5cn_____________on_Software_Engineering_x28ICSEx29x2c_ppx2e_1334x2dx2d1346x2e_IEEE2021doix3a10x2e1109x2fICSE43902x2e2021x2e00121x5cn____Investigates_restricting_the_authority_of_individual_software_dependenciesx5cn____to_contain_the_damage_caused_by_malicious_package_updatesx2ex5cn____The_proposed_permission_system_is_deliberately_coarsex2dgrainedx2cx5cn____with_special_treatment_for_metaprogramming_facilities_that_mightx5cn____otherwise_circumvent_restrictions_on_access_to_resourcesx2ex5cn____Illustrates_both_the_benefits_of_least_authority_within_a_programx5cn____and_the_difficulty_of_retrofitting_it_to_an_existing_language_ecosystemx2ex22x29]{\AutobibLink{Ferreira et al\Sendabbrev{.}}} \hyperref[t:x28autobib_x22Gabriel_Ferreirax2c_Limin_Jiax2c_Joshua_Sunshinex2c_and_Christian_Kxe4stnerContaining_Malicious_Package_Updates_in_npmx5cn_________with_a_Lightweight_Permission_SystemIn_Procx2e_43rd_IEEEx2fACM_International_Conferencex5cn_____________on_Software_Engineering_x28ICSEx29x2c_ppx2e_1334x2dx2d1346x2e_IEEE2021doix3a10x2e1109x2fICSE43902x2e2021x2e00121x5cn____Investigates_restricting_the_authority_of_individual_software_dependenciesx5cn____to_contain_the_damage_caused_by_malicious_package_updatesx2ex5cn____The_proposed_permission_system_is_deliberately_coarsex2dgrainedx2cx5cn____with_special_treatment_for_metaprogramming_facilities_that_mightx5cn____otherwise_circumvent_restrictions_on_access_to_resourcesx2ex5cn____Illustrates_both_the_benefits_of_least_authority_within_a_programx5cn____and_the_difficulty_of_retrofitting_it_to_an_existing_language_ecosystemx2ex22x29]{\AutobibLink{2021}})}
and memeware \Autobibref{~(\hyperref[t:x28autobib_x22Edoardo_Debenedettix2c_Ilia_Shumailovx2c_Tianqi_Fanx2c_Jamie_Hayesx2c_Nicholas_Carlinix2c_Daniel_Fabianx2c_Christoph_Kernx2c_Chongyang_Shix2c_Andreas_Terzisx2c_and_Florian_Tramxe8rDefeating_Prompt_Injections_by_DesignIn_Procx2e_2026_IEEE_Conference_on_Securex5cn_____________and_Trustworthy_Machine_Learning_x28SaTMLx29x2c_ppx2e_587x2dx2d618x2e_IEEE2026doix3a10x2e1109x2fSaTML68715x2e2026x2e00040x5cn____In_my_terminologyx2c_indirect_prompt_injection_exploits_a_failure_of_evaluation_stagingx3ax5cn____untrusted_data_intended_for_a_postx2dcomputation_is_unwittinglyx5cn____interpreted_as_instructions_to_its_antex2dcomputationx2ex5cn____CaMeL_restores_staging_discipline_by_generating_a_programx5cn____from_the_trusted_user_query_before_processing_untrusted_datax2cx5cn____then_uses_information_flow_tracking_to_enforce_security_policiesx5cn____on_tool_invocationsx2ex5cn____A_nice_illustration_of_the_interaction_between_evaluation_stagesx5cn____and_control_planesx2ex22x29]{\AutobibLink{Debenedetti et al\Sendabbrev{.}}} \hyperref[t:x28autobib_x22Edoardo_Debenedettix2c_Ilia_Shumailovx2c_Tianqi_Fanx2c_Jamie_Hayesx2c_Nicholas_Carlinix2c_Daniel_Fabianx2c_Christoph_Kernx2c_Chongyang_Shix2c_Andreas_Terzisx2c_and_Florian_Tramxe8rDefeating_Prompt_Injections_by_DesignIn_Procx2e_2026_IEEE_Conference_on_Securex5cn_____________and_Trustworthy_Machine_Learning_x28SaTMLx29x2c_ppx2e_587x2dx2d618x2e_IEEE2026doix3a10x2e1109x2fSaTML68715x2e2026x2e00040x5cn____In_my_terminologyx2c_indirect_prompt_injection_exploits_a_failure_of_evaluation_stagingx3ax5cn____untrusted_data_intended_for_a_postx2dcomputation_is_unwittinglyx5cn____interpreted_as_instructions_to_its_antex2dcomputationx2ex5cn____CaMeL_restores_staging_discipline_by_generating_a_programx5cn____from_the_trusted_user_query_before_processing_untrusted_datax2cx5cn____then_uses_information_flow_tracking_to_enforce_security_policiesx5cn____on_tool_invocationsx2ex5cn____A_nice_illustration_of_the_interaction_between_evaluation_stagesx5cn____and_control_planesx2ex22x29]{\AutobibLink{2026}})} alike?\NoteBox{\NoteContent{I hereby coin {``}memeware{''} for the notional substance, made of tokens, that programs stochastic AIs,
intermediate between the software of digital computers
and the wetware of squishy humans.}}

AI{-}assisted long{-}term sensemaking brings these concerns together.
A user might want trusted agents to monitor, index and learn from
the (suitably scrubbed) logs of all his many computations,
so he may understand and control his activities as a whole
and train further agents to specialize in his particular needs.
How can he ensure that these agents will disclose neither the logs
nor information derived from them to unauthorized parties
\Autobibref{~(\hyperref[t:x28autobib_x22Butler_Wx2e_LampsonA_Note_on_the_Confinement_ProblemCommunications_of_the_ACM_16x2810x29x2c_ppx2e_613x2dx2d6151973doix3a10x2e1145x2f362375x2e362389x5cn____How_can_a_user_employ_a_possibly_malicious_servicex5cn____without_allowing_it_to_communicate_his_private_information_to_othersx3fx5cn____Identifies_several_ways_in_which_information_may_be_leakedx2cx5cn____including_through_the_use_of_shared_resources_and_covert_channelsx2ex5cn____A_computation_may_legitimately_need_sweeping_powers_of_observationx5cn____while_requiring_very_little_authority_to_communicate_what_it_observesx2ex22x29]{\AutobibLink{Lampson}} \hyperref[t:x28autobib_x22Butler_Wx2e_LampsonA_Note_on_the_Confinement_ProblemCommunications_of_the_ACM_16x2810x29x2c_ppx2e_613x2dx2d6151973doix3a10x2e1145x2f362375x2e362389x5cn____How_can_a_user_employ_a_possibly_malicious_servicex5cn____without_allowing_it_to_communicate_his_private_information_to_othersx3fx5cn____Identifies_several_ways_in_which_information_may_be_leakedx2cx5cn____including_through_the_use_of_shared_resources_and_covert_channelsx2ex5cn____A_computation_may_legitimately_need_sweeping_powers_of_observationx5cn____while_requiring_very_little_authority_to_communicate_what_it_observesx2ex22x29]{\AutobibLink{1973}}; \hyperref[t:x28autobib_x22Andrew_Cx2e_Myers_and_Barbara_LiskovA_Decentralized_Model_for_Information_Flow_ControlIn_Procx2e_Proceedings_of_the_Sixteenth_ACM_Symposiumx5cn_____________on_Operating_Systems_Principles_x28SOSPx29x2c_ppx2e_129x2dx2d142x2e_ACM1997doix3a10x2e1145x2f268998x2e266669x5cn____A_decentralized_model_in_which_multiple_mutually_distrustful_principalsx5cn____can_independently_impose_restrictions_on_the_dissemination_of_informationx2ex5cn____Labels_on_derived_information_combine_the_restrictions_imposedx5cn____on_its_sourcesx2c_and_suitably_authorized_principals_can_relaxx5cn____their_own_restrictions_through_declassificationx2ex5cn____Particularly_relevant_when_a_service_aggregates_informationx5cn____from_computations_that_must_otherwise_remain_mutually_isolatedx2ex22x29]{\AutobibLink{Myers and Liskov}} \hyperref[t:x28autobib_x22Andrew_Cx2e_Myers_and_Barbara_LiskovA_Decentralized_Model_for_Information_Flow_ControlIn_Procx2e_Proceedings_of_the_Sixteenth_ACM_Symposiumx5cn_____________on_Operating_Systems_Principles_x28SOSPx29x2c_ppx2e_129x2dx2d142x2e_ACM1997doix3a10x2e1145x2f268998x2e266669x5cn____A_decentralized_model_in_which_multiple_mutually_distrustful_principalsx5cn____can_independently_impose_restrictions_on_the_dissemination_of_informationx2ex5cn____Labels_on_derived_information_combine_the_restrictions_imposedx5cn____on_its_sourcesx2c_and_suitably_authorized_principals_can_relaxx5cn____their_own_restrictions_through_declassificationx2ex5cn____Particularly_relevant_when_a_service_aggregates_informationx5cn____from_computations_that_must_otherwise_remain_mutually_isolatedx2ex22x29]{\AutobibLink{1997}})},
and that they will resist poisoning by malicious inputs?\NoteBox{\NoteContent{The very purpose of acquiring information is to let it influence
how one exercises one{'}s authority.
How can one ensure that it will inform rather than subvert
the exercise of that authority?
One can be manipulated through outright lies,
through carefully selected truths,
or even through utterances to which truth and falsity do not apply.
Unwittingly promoting data to code is but one particularly
conspicuous instance of this more general problem.}}

\SNextTitlePlain{Bagatelle: Starting with a Small System}\Ssubsection{Bagatelle: Starting with a Small System}{Bagatelle: Starting with a Small System}\label{t:x28part_x22Bagatellex5fx5fStartingx5fwithx5fax5fSmallx5fSystemx22x29}

But first things first!
Bagatelle, the experiment I am working on,
is a deliberately modest step towards implementing and demonstrating this vision.
I have barely started. We shall see in a few months how far my limited token credits will take me.

I{'}m starting with a minimal system (a unary $\lambda${-}calculus interpreter),
and will incrementally grow it into one that has all the features I want.
The first milestone will be to
interrupt a computation halfway through a function application and
resume it under a different implementation of the language.
Everything else will grow from there.

Given two independent implementations of a small language,
can an external controller interrupt a computation at an arbitrary point
under one implementation, recover its abstract state
and resume it under the other, with mechanically checked guarantees?
Can the migration procedure itself be automatically derived
from the implementations and their correctness proofs?
That will be the challenge for Bagatelle.

A bagatelle, then, a trifle of a tune. But TUNES has to start somewhere.
I hope you{'}ll join me in building it.

\hspace*{\fill}\\

\noindent\textbf{AI disclosure}:
I alternatively used Astra 6.3 and Opus 5.5 to proofread, assist with the bibliography,
convert between formats, suggest rewordings, and (re)draft short passages I then rewrote.
The text, its ideas and its jokes, good or bad, are mine{---}yet I have to admit
my assistants unearthed a couple of gems of phrasing,
proof that wit runs on more than one substrate.

\hspace*{\fill}\\

\begin{AutoBibliography}\begin{SingleColumn}\begin{Autobibentry}\Autobibtarget{\label{t:x28autobib_x22Carmine_Abatex2c_Roberto_Blancox2c_Deepak_Gargx2c_Cx103tx103lin_Hrix21bcux2c_Marco_Patrignanix2c_and_Jxe9rxe9my_ThibaultJourney_Beyond_Full_Abstractionx3a_Exploring_Robust_Property_Preservation_for_Secure_CompilationIn_Procx2e_32nd_IEEE_Computer_Security_Foundations_Symposium_x28CSFx29x2c_ppx2e_256x2dx2d271x2e_IEEE2019doix3a10x2e1109x2fCSFx2e2019x2e00025Develops_a_hierarchy_of_secure_compilation_criteria_based_onx5cn________robust_preservation_of_trace_propertiesx2c_hyperproperties_and_relational_hyperpropertiesx2ex5cn________Provides_equivalent_propertyx2dfree_characterizations_in_terms_ofx5cn________the_existence_of_source_contexts_reproducing_target_behaviorsx2cx5cn________and_establishes_implications_and_separations_between_these_criteriax5cn________and_full_abstractionx2ex5cn________In_the_extended_versionx2c_Appendix_Cx2e1x2e1x2c_Definitions_Cx2e1_and_Cx2e2_and_Theorem_Cx2e3x5cn________relate_preservation_of_all_robust_trace_properties_to_the_existencex2cx5cn________for_each_target_tracex2c_of_a_source_context_that_can_reproduce_itx2ex22x29}Carmine Abate, Roberto Blanco, Deepak Garg, C\u{a}t\u{a}lin Hrițcu, Marco Patrignani, and J\'{e}r\'{e}my Thibault. Journey Beyond Full Abstraction: Exploring Robust Property Preservation for Secure Compilation. In Proc. \textit{32nd IEEE Computer Security Foundations Symposium (CSF)}, pp. 256{--}271. IEEE, 2019. \pseudodoi{doi:\href{https://doi.org/10.1109/CSF.2019.00025}{\Snolinkurl{10.1109/CSF.2019.00025}}}. Develops a hierarchy of secure compilation criteria based on
        robust preservation of trace properties, hyperproperties and relational hyperproperties.
        Provides equivalent property{-}free characterizations in terms of
        the existence of source contexts reproducing target behaviors,
        and establishes implications and separations between these criteria
        and full abstraction.
        In the extended version, Appendix C.1.1, Definitions C.1 and C.2 and Theorem C.3
        relate preservation of all robust trace properties to the existence,
        for each target trace, of a source context that can reproduce it.}\end{Autobibentry}

\begin{Autobibentry}\Autobibtarget{\label{t:x28autobib_x22Nada_Amin_and_Tiark_RompfCollapsing_Towers_of_InterpretersProceedings_of_the_ACM_on_Programming_Languages_2x28POPLx292018doix3a10x2e1145x2f3158140Uses_staging_and_stage_polymorphism_to_collapsex5cn________arbitrarily_many_levels_of_interpretation_into_a_single_compilation_passx2cx5cn________eliminating_interpretive_overheadx2ex5cn________Extends_the_technique_to_a_conceptually_infinite_reflective_towerx5cn________with_dynamically_modifiable_semanticsx2ex5cn________Illustrates_how_evaluation_stages_can_eliminate_the_runtime_costx5cn________of_implementation_layersx2c_raising_the_complementary_questionx5cn________of_how_to_recover_the_states_of_those_layers_at_runtimex2ex22x29}Nada Amin and Tiark Rompf. Collapsing Towers of Interpreters. \textit{Proceedings of the ACM on Programming Languages} 2(POPL), 2018. \pseudodoi{doi:\href{https://doi.org/10.1145/3158140}{\Snolinkurl{10.1145/3158140}}}. Uses staging and stage polymorphism to collapse
        arbitrarily many levels of interpretation into a single compilation pass,
        eliminating interpretive overhead.
        Extends the technique to a conceptually infinite reflective tower
        with dynamically modifiable semantics.
        Illustrates how evaluation stages can eliminate the runtime cost
        of implementation layers, raising the complementary question
        of how to recover the states of those layers at runtime.}\end{Autobibentry}

\begin{Autobibentry}\Autobibtarget{\label{t:x28autobib_x22Joe_ArmstrongMaking_reliable_distributed_systems_in_the_presence_of_software_errorsPhD_dissertationx2c_Royal_Institute_of_Technologyx2c_Stockholmx2c_Sweden2003httpsx3ax2fx2fnbnx2dresolvingx2eorgx2furnx3anbnx3asex3akthx3adivax2d3658x5cn____Actors_taken_seriously_into_productionx2ex5cn____Section_3x2e8_explains_how_two_versions_of_a_module_can_coexistx2ex5cn____A_local_call_stays_in_the_callerx2019s_version_of_the_modulex2ex5cn____A_fully_qualified_call_enters_the_current_versionx2ex5cn____Loading_a_third_version_purges_the_oldest_and_kills_processes_still_executing_itx2ex5cn____Armstrong_recommends_a_tail_call_so_there_is_no_need_to_return_to_old_codex2ex5cn____In_Figure_4x2e7_the_server_changes_its_handler_and_keeps_its_statex2ex5cn____Compatibility_between_successive_implementations_remains_the_programmerx27s_responsibilityx2ex22x29}Joe Armstrong. Making reliable distributed systems in the presence of software errors. PhD dissertation, Royal Institute of Technology, Stockholm, Sweden, 2003. \href{https://nbn-resolving.org/urn:nbn:se:kth:diva-3658}{\Snolinkurl{https://nbn-resolving.org/urn:nbn:se:kth:diva-3658}}     Actors taken seriously into production.
    Section 3.8 explains how two versions of a module can coexist.
    A local call stays in the caller{'}s version of the module.
    A fully qualified call enters the current version.
    Loading a third version purges the oldest and kills processes still executing it.
    Armstrong recommends a tail call so there is no need to return to old code.
    In Figure 4.7 the server changes its handler and keeps its state.
    Compatibility between successive implementations remains the programmer{'}s responsibility.}\end{Autobibentry}

\begin{Autobibentry}\Autobibtarget{\label{t:x28autobib_x22Malcolm_Px2e_Atkinson_and_Ronald_MorrisonOrthogonally_Persistent_Object_SystemsThe_VLDB_Journal_4x283x29x2c_ppx2e_319x2dx2d4011995doix3a10x2e1007x2fBF01231642x5cn____Separates_how_long_an_object_lives_from_its_type_and_the_code_that_manipulates_itx2ex5cn____A_programmer_can_use_the_same_operations_on_transient_and_persistent_objectsx2ex5cn____Liedtkex2019s_experience_with_persistent_processes_complements_this_accountx2ex22x29}Malcolm P. Atkinson and Ronald Morrison. Orthogonally Persistent Object Systems. \textit{The VLDB Journal} 4(3), pp. 319{--}401, 1995. \pseudodoi{doi:\href{https://doi.org/10.1007/BF01231642}{\Snolinkurl{10.1007/BF01231642}}}.     Separates how long an object lives from its type and the code that manipulates it.
    A programmer can use the same operations on transient and persistent objects.
    Liedtke{'}s experience with persistent processes complements this account.}\end{Autobibentry}

\begin{Autobibentry}\Autobibtarget{\label{t:x28autobib_x22Aurxe8le_Barrixe8rex2c_Sandrine_Blazyx2c_Olivier_Flxfcckigerx2c_David_Pichardiex2c_and_Jan_VitekFormally_Verified_Speculation_and_Deoptimization_in_a_JIT_CompilerProceedings_of_the_ACM_on_Programming_Languages_5x28POPLx292021doix3a10x2e1145x2f3434327x5cn____Mechanically_verifies_a_model_justx2dinx2dtime_compiler_in_Coqx2ex5cn____A_speculative_optimization_records_how_to_resume_less_specialized_code_if_its_assumptions_failx2ex5cn____The_correctness_proof_covers_this_change_of_implementationx2ex22x29}Aur\`{e}le Barri\`{e}re, Sandrine Blazy, Olivier Fl\"{u}ckiger, David Pichardie, and Jan Vitek. Formally Verified Speculation and Deoptimization in a \BibtexGroup{JIT} Compiler. \textit{Proceedings of the ACM on Programming Languages} 5(POPL), 2021. \pseudodoi{doi:\href{https://doi.org/10.1145/3434327}{\Snolinkurl{10.1145/3434327}}}.     Mechanically verifies a model just{-}in{-}time compiler in \BibtexGroup{Coq}.
    A speculative optimization records how to resume less specialized code if its assumptions fail.
    The correctness proof covers this change of implementation.}\end{Autobibentry}

\begin{Autobibentry}\Autobibtarget{\label{t:x28autobib_x22Alan_BawdenPCLSRingx3a_Keeping_Process_State_Modular1989httpsx3ax2fx2ffarex2etunesx2eorgx2ftmpx2femergentx2fpclsrx2ehtmx5cn____In_ITSx2c_one_process_never_catches_another_x201cwith_its_pants_downx201d_in_the_middle_of_a_system_callx2ex5cn____If_a_transfer_is_interruptedx2c_the_system_can_adjust_its_argumentsx5cn____so_that_restarting_the_call_completes_just_the_remaining_workx2ex5cn____An_ad_hoc_precursor_of_observabilityx2ex22x29}Alan Bawden. PCLSRing: Keeping Process State Modular. 1989. \href{https://fare.tunes.org/tmp/emergent/pclsr.htm}{\Snolinkurl{https://fare.tunes.org/tmp/emergent/pclsr.htm}}     In \BibtexGroup{ITS}, one process never catches another {``}with its pants down{''} in the middle of a system call.
    If a transfer is interrupted, the system can adjust its arguments
    so that restarting the call completes just the remaining work.
    An ad hoc precursor of observability.}\end{Autobibentry}

\begin{Autobibentry}\Autobibtarget{\label{t:x28autobib_x22Daniel_Gx2e_Bobrowx2c_Linda_Gx2e_DeMichielx2c_Richard_Px2e_Gabrielx2c_Sonya_Ex2e_Keenex2c_Gregor_Kiczalesx2c_and_David_Ax2e_MoonCommon_Lisp_Object_System_Specification_X3J13SIGPLAN_Notices_23_x28Special_Issuex291988httpsx3ax2fx2fsoftwarepreservationx2ecomputerhistoryx2eorgx2fLISPx2fcommonx5flispx5ffamilyx2ehtmlx5cn____On_June_15x2c_1988x2c_X3J13_accepted_the_first_two_chapters_of_this_specificationx5cn____for_inclusion_in_Common_Lispx2ex5cn____Chapter_2_illustrates_updatex2dinstancex2dforx2dredefinedx2dclassx5cn____by_converting_Cartesian_coordinates_to_polar_coordinates_while_preserving_object_identityx2ex5cn____There_is_no_corresponding_protocol_for_updating_existing_activation_recordsx2ex5cn____For_the_separate_issue_of_when_compiled_calls_must_respect_redefinitionx2cx5cn____see_the_Common_Lisp_HyperSpecx2c_section_3x2e2x2e2x2e3x2c_on_notinlinex2ex5cn____The_Common_Lisp_standard_has_no_treatment_of_concurrencyx2ex22x29}Daniel G. Bobrow, Linda G. DeMichiel, Richard P. Gabriel, Sonya E. Keene, Gregor Kiczales, and David A. Moon. Common Lisp Object System Specification X3J13. \textit{SIGPLAN Notices 23 (Special Issue)}, 1988. \href{https://softwarepreservation.computerhistory.org/LISP/common_lisp_family.html}{\Snolinkurl{https://softwarepreservation.computerhistory.org/LISP/common_lisp_family.html}}     On June 15, 1988, X3J13 accepted the first two chapters of this specification
    for inclusion in Common Lisp.
    Chapter 2 illustrates \BibtexGroup{update{-}instance{-}for{-}redefined{-}class}
    by converting Cartesian coordinates to polar coordinates while preserving object identity.
    There is no corresponding protocol for updating existing activation records.
    For the separate issue of when compiled calls must respect redefinition,
    see the Common Lisp HyperSpec, section 3.2.2.3, on \BibtexGroup{notinline}.
    The Common Lisp standard has no treatment of concurrency.}\end{Autobibentry}

\begin{Autobibentry}\Autobibtarget{\label{t:x28autobib_x22Gilad_BrachaSubstratesx3a_Thru_the_Looking_GlassIn_Procx2e_Proceedings_of_the_1st_Workshop_on_Software_Substratesx2e_Praguex2c_Czechia2025httpsx3ax2fx2fsoftwarex2dsubstratesx2egithubx2eiox2fproceedingsx2f2025x2fx5cn____Vision_statementx2c_paper_1x2ex5cn____Argues_for_usersx2019_power_to_reprogram_their_digital_environments_livex2ex5cn____Distinguishes_saving_a_program_on_its_own_from_saving_the_whole_world_of_program_and_statex2cx5cn____and_discusses_object_capabilities_as_a_way_to_protect_usersx2ex22x29}Gilad Bracha. Substrates: Thru the Looking Glass. In Proc. \textit{Proceedings of the 1st Workshop on Software Substrates}. Prague, Czechia, 2025. \href{https://software-substrates.github.io/proceedings/2025/}{\Snolinkurl{https://software-substrates.github.io/proceedings/2025/}}     Vision statement, paper 1.
    Argues for users{'} power to reprogram their digital environments live.
    Distinguishes saving a program on its own from saving the whole world of program and state,
    and discusses object capabilities as a way to protect users.}\end{Autobibentry}

\begin{Autobibentry}\Autobibtarget{\label{t:x28autobib_x22Daniele_Cono_Dx27Elia_and_Camil_DemetrescuOnx2dStack_Replacementx2c_DistilledIn_Procx2e_Proceedings_of_the_39th_ACM_SIGPLAN_Conference_on_Programming_Language_Design_and_Implementationx2c_ppx2e_166x2dx2d180x2e_ACM2018doix3a10x2e1145x2f3192366x2e3192396x5cn____Models_onx2dstack_replacement_by_mapping_program_points_between_versionsx5cn____and_supplying_compensation_code_to_reconstruct_live_valuesx2ex5cn____Such_mappings_can_be_composed_as_successive_optimizations_transform_the_programx2ex22x29}Daniele Cono D{\textquotesingle}Elia and Camil Demetrescu. On{-}Stack Replacement, Distilled. In Proc. \textit{Proceedings of the 39th ACM SIGPLAN Conference on Programming Language Design and Implementation}, pp. 166{--}180. ACM, 2018. \pseudodoi{doi:\href{https://doi.org/10.1145/3192366.3192396}{\Snolinkurl{10.1145/3192366.3192396}}}.     Models on{-}stack replacement by mapping program points between versions
    and supplying compensation code to reconstruct live values.
    Such mappings can be composed as successive optimizations transform the program.}\end{Autobibentry}

\begin{Autobibentry}\Autobibtarget{\label{t:x28autobib_x22Edoardo_Debenedettix2c_Ilia_Shumailovx2c_Tianqi_Fanx2c_Jamie_Hayesx2c_Nicholas_Carlinix2c_Daniel_Fabianx2c_Christoph_Kernx2c_Chongyang_Shix2c_Andreas_Terzisx2c_and_Florian_Tramxe8rDefeating_Prompt_Injections_by_DesignIn_Procx2e_2026_IEEE_Conference_on_Securex5cn_____________and_Trustworthy_Machine_Learning_x28SaTMLx29x2c_ppx2e_587x2dx2d618x2e_IEEE2026doix3a10x2e1109x2fSaTML68715x2e2026x2e00040x5cn____In_my_terminologyx2c_indirect_prompt_injection_exploits_a_failure_of_evaluation_stagingx3ax5cn____untrusted_data_intended_for_a_postx2dcomputation_is_unwittinglyx5cn____interpreted_as_instructions_to_its_antex2dcomputationx2ex5cn____CaMeL_restores_staging_discipline_by_generating_a_programx5cn____from_the_trusted_user_query_before_processing_untrusted_datax2cx5cn____then_uses_information_flow_tracking_to_enforce_security_policiesx5cn____on_tool_invocationsx2ex5cn____A_nice_illustration_of_the_interaction_between_evaluation_stagesx5cn____and_control_planesx2ex22x29}Edoardo Debenedetti, Ilia Shumailov, Tianqi Fan, Jamie Hayes, Nicholas Carlini, Daniel Fabian, Christoph Kern, Chongyang Shi, Andreas Terzis, and Florian Tram\`{e}r. Defeating Prompt Injections by Design. In Proc. \textit{2026 IEEE Conference on Secure
             and Trustworthy Machine Learning (\BibtexGroup{SaTML})}, pp. 587{--}618. IEEE, 2026. \pseudodoi{doi:\href{https://doi.org/10.1109/SaTML68715.2026.00040}{\Snolinkurl{10.1109/SaTML68715.2026.00040}}}.     In my terminology, indirect prompt injection exploits a failure of evaluation staging:
    untrusted data intended for a post{-}computation is unwittingly
    interpreted as instructions to its ante{-}computation.
    \BibtexGroup{CaMeL} restores staging discipline by generating a program
    from the trusted user query before processing untrusted data,
    then uses information flow tracking to enforce security policies
    on tool invocations.
    A nice illustration of the interaction between evaluation stages
    and control planes.}\end{Autobibentry}

\begin{Autobibentry}\Autobibtarget{\label{t:x28autobib_x22Fred_Douglis_and_John_OusterhoutTransparent_Process_Migrationx3a_Design_Alternatives_and_the_Sprite_ImplementationSoftwarex3a_Practice_and_Experience_21x288x29x2c_ppx2e_757x2dx2d7851991httpsx3ax2fx2fwebx2estanfordx2eedux2fx7eousterx2fcgix2dbinx2fpapersx2fmigrationx2dspex2epdfA_Sprite_process_can_move_to_another_machine_and_keep_its_process_identifierx2ex5cn____Its_home_machine_continues_to_provide_some_servicesx2c_making_the_move_transparentx5cn____at_the_cost_of_a_residual_dependencyx2ex22x29}Fred Douglis and John Ousterhout. Transparent Process Migration: Design Alternatives and the \BibtexGroup{Sprite} Implementation. \textit{Software: Practice and Experience} 21(8), pp. 757{--}785, 1991. \href{https://web.stanford.edu/~ouster/cgi-bin/papers/migration-spe.pdf}{\Snolinkurl{https://web.stanford.edu/~ouster/cgi-bin/papers/migration-spe.pdf}} A \BibtexGroup{Sprite} process can move to another machine and keep its process identifier.
    Its home machine continues to provide some services, making the move transparent
    at the cost of a residual dependency.}\end{Autobibentry}

\begin{Autobibentry}\Autobibtarget{\label{t:x28autobib_x22Gabriel_Ferreirax2c_Limin_Jiax2c_Joshua_Sunshinex2c_and_Christian_Kxe4stnerContaining_Malicious_Package_Updates_in_npmx5cn_________with_a_Lightweight_Permission_SystemIn_Procx2e_43rd_IEEEx2fACM_International_Conferencex5cn_____________on_Software_Engineering_x28ICSEx29x2c_ppx2e_1334x2dx2d1346x2e_IEEE2021doix3a10x2e1109x2fICSE43902x2e2021x2e00121x5cn____Investigates_restricting_the_authority_of_individual_software_dependenciesx5cn____to_contain_the_damage_caused_by_malicious_package_updatesx2ex5cn____The_proposed_permission_system_is_deliberately_coarsex2dgrainedx2cx5cn____with_special_treatment_for_metaprogramming_facilities_that_mightx5cn____otherwise_circumvent_restrictions_on_access_to_resourcesx2ex5cn____Illustrates_both_the_benefits_of_least_authority_within_a_programx5cn____and_the_difficulty_of_retrofitting_it_to_an_existing_language_ecosystemx2ex22x29}Gabriel Ferreira, Limin Jia, Joshua Sunshine, and Christian K\"{a}stner. Containing Malicious Package Updates in \BibtexGroup{npm}
         with a Lightweight Permission System. In Proc. \textit{43rd IEEE/ACM International Conference
             on Software Engineering (\BibtexGroup{ICSE})}, pp. 1334{--}1346. IEEE, 2021. \pseudodoi{doi:\href{https://doi.org/10.1109/ICSE43902.2021.00121}{\Snolinkurl{10.1109/ICSE43902.2021.00121}}}.     Investigates restricting the authority of individual software dependencies
    to contain the damage caused by malicious package updates.
    The proposed permission system is deliberately coarse{-}grained,
    with special treatment for metaprogramming facilities that might
    otherwise circumvent restrictions on access to resources.
    Illustrates both the benefits of least authority within a program
    and the difficulty of retrofitting it to an existing language ecosystem.}\end{Autobibentry}

\begin{Autobibentry}\Autobibtarget{\label{t:x28autobib_x22Matthew_FlattComposable_and_Compilable_Macrosx3a_You_Want_It_Whenx3fIn_Procx2e_International_Conference_on_Functional_Programming2002doix3a10x2e1145x2f581478x2e581486x5cn____Shows_how_to_compile_modules_separately_even_when_one_module_supplies_macros_to_anotherx2ex5cn____Code_needed_to_expand_a_program_may_itself_depend_on_code_at_yet_earlier_stagesx2ex22x29}Matthew Flatt. Composable and Compilable Macros: You Want It When? In Proc. \textit{International Conference on Functional Programming}, 2002. \pseudodoi{doi:\href{https://doi.org/10.1145/581478.581486}{\Snolinkurl{10.1145/581478.581486}}}.     Shows how to compile modules separately even when one module supplies macros to another.
    Code needed to expand a program may itself depend on code at yet earlier stages.}\end{Autobibentry}

\begin{Autobibentry}\Autobibtarget{\label{t:x28autobib_x22Olivier_Flxfcckigerx2c_Gabriel_Schererx2c_Mingx2dHo_Yeex2c_Aviral_Goelx2c_Amal_Ahmedx2c_and_Jan_VitekCorrectness_of_Speculative_Optimizations_with_Dynamic_DeoptimizationProceedings_of_the_ACM_on_Programming_Languages_2x28POPLx292018doix3a10x2e1145x2f3158137x5cn____Gives_a_semantics_for_speculative_optimizations_with_explicit_deoptimization_pointsx2ex5cn____When_an_assumption_failsx2c_the_implementation_reconstructsx5cn____the_state_needed_to_resume_a_less_specialized_version_of_the_functionx2ex22x29}Olivier Fl\"{u}ckiger, Gabriel Scherer, Ming{-}Ho Yee, Aviral Goel, Amal Ahmed, and Jan Vitek. Correctness of Speculative Optimizations with Dynamic Deoptimization. \textit{Proceedings of the ACM on Programming Languages} 2(POPL), 2018. \pseudodoi{doi:\href{https://doi.org/10.1145/3158137}{\Snolinkurl{10.1145/3158137}}}.     Gives a semantics for speculative optimizations with explicit deoptimization points.
    When an assumption fails, the implementation reconstructs
    the state needed to resume a less specialized version of the function.}\end{Autobibentry}

\begin{Autobibentry}\Autobibtarget{\label{t:x28autobib_x22Kurt_Gxf6delxdcber_formal_unentscheidbare_Sxe4tze_der_Principia_Mathematicax5cn_________und_verwandter_Systeme_IMonatshefte_fxfcr_Mathematik_und_Physik_38x281x29x2c_ppx2e_173x2dx2d1981931doix3a10x2e1007x2fBF01700692x5cn_____Gxf6del_famously_proves_the_incompleteness_of_sufficiently_expressive_formal_systemsx5cn_____by_applying_Cantorx2019s_diagonal_argument_to_an_arithmetic_encoding_of_logic_within_itselfx2ex5cn_____This_paper_is_thus_the_foundational_work_on_effective_reflectionx2ex22x29}Kurt G\"{o}del. \"{U}ber formal unentscheidbare S\"{a}tze der \BibtexGroup{Principia Mathematica}
         und verwandter Systeme \BibtexGroup{I}. \textit{Monatshefte f\"{u}r Mathematik und Physik} 38(1), pp. 173{--}198, 1931. \pseudodoi{doi:\href{https://doi.org/10.1007/BF01700692}{\Snolinkurl{10.1007/BF01700692}}}.      G\"{o}del famously proves the incompleteness of sufficiently expressive formal systems
     by applying Cantor{'}s diagonal argument to an arithmetic encoding of logic within itself.
     This paper is thus the foundational work on effective reflection.}\end{Autobibentry}

\begin{Autobibentry}\Autobibtarget{\label{t:x28autobib_x22Christopher_Mx2e_Haydenx2c_Edward_Kx2e_Smithx2c_Michail_Denchevx2c_Michael_Hicksx2c_and_Jeffrey_Sx2e_FosterKitsunex3a_Efficientx2c_Generalx2dpurpose_Dynamic_Software_Updating_for_CIn_Procx2e_Proceedings_of_the_ACM_International_Conference_on_Object_Oriented_Programming_Systems_Languages_and_Applicationsx2e_ACM2012doix3a10x2e1145x2f2384616x2e2384635x5cn____In_Kitsunex2c_programmers_mark_points_at_which_a_running_C_program_can_be_updatedx2ex5cn____They_can_also_specify_how_to_transform_its_statex2cx5cn____leaving_the_system_to_generate_the_code_that_traverses_itx2ex22x29}Christopher M. Hayden, Edward K. Smith, Michail Denchev, Michael Hicks, and Jeffrey S. Foster. \BibtexGroup{Kitsune}: Efficient, General{-}purpose Dynamic Software Updating for \BibtexGroup{C}. In Proc. \textit{Proceedings of the ACM International Conference on Object Oriented Programming Systems Languages and Applications}. ACM, 2012. \pseudodoi{doi:\href{https://doi.org/10.1145/2384616.2384635}{\Snolinkurl{10.1145/2384616.2384635}}}.     In \BibtexGroup{Kitsune}, programmers mark points at which a running \BibtexGroup{C} program can be updated.
    They can also specify how to transform its state,
    leaving the system to generate the code that traverses it.}\end{Autobibentry}

\begin{Autobibentry}\Autobibtarget{\label{t:x28autobib_x22Douglas_Rx2e_HofstadterGxf6delx2c_Escherx2c_Bachx3a_An_Eternal_Golden_BraidBasic_Books1979x5cn____The_paragon_of_literary_reflectionx3ax5cn____levels_of_descriptionx2c_selfx2dreferencex2c_infinite_regressionsx2cx5cn____and_the_x201cstrange_loopsx201d_of_tangled_hierarchiesx2ex5cn____More_poetic_and_inspiring_than_illuminatingx2c_but_a_great_enjoymentx2ex22x29}Douglas R. Hofstadter. \textit{G\"{o}del, Escher, Bach: An Eternal Golden Braid}. Basic Books, 1979.     The paragon of literary reflection:
    levels of description, self{-}reference, infinite regressions,
    and the {``}strange loops{''} of tangled hierarchies.
    More poetic and inspiring than illuminating, but a great enjoyment.}\end{Autobibentry}

\begin{Autobibentry}\Autobibtarget{\label{t:x28autobib_x22Urs_Hxf6lzleAdaptive_Optimization_for_SELFx3a_Reconciling_High_Performance_with_Exploratory_ProgrammingPhD_dissertationx2c_Stanford_University1994httpsx3ax2fx2fbibliographyx2eselflanguagex2eorgx2fx5fstaticx2fursx2dthesisx2epdfx5cn____The_Self_system_compiles_quickly_at_firstx2c_then_uses_observations_of_running_codex5cn____to_decide_what_to_recompile_and_how_to_specialize_itx2ex5cn____This_lets_users_start_work_before_paying_the_cost_of_optimizationx2ex22x29}Urs H\"{o}lzle. Adaptive Optimization for \BibtexGroup{SELF}: Reconciling High Performance with Exploratory Programming. PhD dissertation, Stanford University, 1994. \href{https://bibliography.selflanguage.org/_static/urs-thesis.pdf}{\Snolinkurl{https://bibliography.selflanguage.org/_static/urs-thesis.pdf}}     The \BibtexGroup{Self} system compiles quickly at first, then uses observations of running code
    to decide what to recompile and how to specialize it.
    This lets users start work before paying the cost of optimization.}\end{Autobibentry}

\begin{Autobibentry}\Autobibtarget{\label{t:x28autobib_x22Urs_Hxf6lzlex2c_Craig_Chambersx2c_and_David_UngarDebugging_Optimized_Code_with_Dynamic_DeoptimizationIn_Procx2e_Proceedings_of_the_ACM_SIGPLAN_Conference_on_Programmingx5cn_______________Language_Design_and_Implementation_x28PLDIx29x2c_ppx2e_32x2dx2d431992doix3a10x2e1145x2f143095x2e143114x5cn____To_debug_optimized_Self_codex2c_the_system_can_reconstructx5cn____the_activation_records_that_inlining_eliminatedx2ex5cn____A_concrete_example_of_recovering_a_higherx2dlevel_state_on_demandx2ex22x29}Urs H\"{o}lzle, Craig Chambers, and David Ungar. Debugging Optimized Code with Dynamic Deoptimization. In Proc. \textit{Proceedings of the \BibtexGroup{ACM SIGPLAN} Conference on Programming
               Language Design and Implementation (\BibtexGroup{PLDI})}, pp. 32{--}43, 1992. \pseudodoi{doi:\href{https://doi.org/10.1145/143095.143114}{\Snolinkurl{10.1145/143095.143114}}}.     To debug optimized \BibtexGroup{Self} code, the system can reconstruct
    the activation records that inlining eliminated.
    A concrete example of recovering a higher{-}level state on demand.}\end{Autobibentry}

\begin{Autobibentry}\Autobibtarget{\label{t:x28autobib_x22Gregor_Kiczalesx2c_Jim_des_Rivixe8resx2c_and_Daniel_Gx2e_BobrowThe_Art_of_the_Metaobject_ProtocolMIT_Press1991httpsx3ax2fx2fmitpressx2emitx2eedux2f9780262610742x2fthex2dartx2dofx2dthex2dmetaobjectx2dprotocolx2fx5cn____This_classic_bookx2c_often_known_as_AMOPx2cx5cn____describes_how_the_implementation_of_an_OO_system_can_itself_use_OOx2cx5cn____making_it_extensible_using_itselfx3ax5cn____for_instancex2c_a_metaclass_can_specialize_how_slots_of_a_class_are_accessedx2ex5cn____Such_reflective_definitions_can_be_used_both_for_richer_semantics_and_higher_performancex2ex5cn____The_feat_requires_a_few_manually_tied_loops_to_bootstrap_the_systemx2ex5cn____Beautifulx2ex5cn____Many_Common_Lisp_implementations_have_adopted_some_variant_of_this_designx2cx5cn____though_the_full_metaobject_protocol_was_never_incorporated_into_the_Common_Lisp_standardx2ex5cn__x22x29}Gregor Kiczales, Jim des Rivi\`{e}res, and Daniel G. Bobrow. \textit{The Art of the Metaobject Protocol}. MIT Press, 1991. \href{https://mitpress.mit.edu/9780262610742/the-art-of-the-metaobject-protocol/}{\Snolinkurl{https://mitpress.mit.edu/9780262610742/the-art-of-the-metaobject-protocol/}}     This classic book, often known as AMOP,
    describes how the implementation of an OO system can itself use OO,
    making it extensible using itself:
    for instance, a metaclass can specialize how slots of a class are accessed.
    Such reflective definitions can be used both for richer semantics and higher performance.
    The feat requires a few manually tied loops to bootstrap the system.
    Beautiful.
    Many Common Lisp implementations have adopted some variant of this design,
    though the full metaobject protocol was never incorporated into the Common Lisp standard.}\end{Autobibentry}

\begin{Autobibentry}\Autobibtarget{\label{t:x28autobib_x22Ivan_Krstix107_and_Simson_Lx2e_GarfinkelBitfrostx3a_The_One_Laptop_per_Child_Security_ModelIn_Procx2e_Proceedings_of_the_Third_Symposiumx5cn_____________on_Usable_Privacy_and_Security_x28SOUPSx29x2c_ppx2e_132x2dx2d142x2e_ACM2007doix3a10x2e1145x2f1280680x2e1280697x5cn____Among_many_interesting_ideasx2c_the_authors_recognize_thatx5cn____permissions_relatively_innocuous_in_isolation_may_be_dangerous_in_combinationx2ex5cn____Thusx2c_by_defaultx2c_a_program_may_be_granted_general_read_accessx5cn____to_documents_of_a_given_typex2c_or_network_accessx2c_but_not_bothx2ex5cn____How_to_generalize_such_policies_to_an_openx2dended_universex5cn____of_userx2ddefined_capabilitiesx3fx22x29}Ivan Krsti\'{c} and Simson L. Garfinkel. \BibtexGroup{Bitfrost}: The \BibtexGroup{One Laptop per Child} Security Model. In Proc. \textit{Proceedings of the Third Symposium
             on Usable Privacy and Security (\BibtexGroup{SOUPS})}, pp. 132{--}142. ACM, 2007. \pseudodoi{doi:\href{https://doi.org/10.1145/1280680.1280697}{\Snolinkurl{10.1145/1280680.1280697}}}.     Among many interesting ideas, the authors recognize that
    permissions relatively innocuous in isolation may be dangerous in combination.
    Thus, by default, a program may be granted general read access
    to documents of a given type, or network access, but not both.
    How to generalize such policies to an open{-}ended universe
    of user{-}defined capabilities?}\end{Autobibentry}

\begin{Autobibentry}\Autobibtarget{\label{t:x28autobib_x22Butler_Wx2e_LampsonA_Note_on_the_Confinement_ProblemCommunications_of_the_ACM_16x2810x29x2c_ppx2e_613x2dx2d6151973doix3a10x2e1145x2f362375x2e362389x5cn____How_can_a_user_employ_a_possibly_malicious_servicex5cn____without_allowing_it_to_communicate_his_private_information_to_othersx3fx5cn____Identifies_several_ways_in_which_information_may_be_leakedx2cx5cn____including_through_the_use_of_shared_resources_and_covert_channelsx2ex5cn____A_computation_may_legitimately_need_sweeping_powers_of_observationx5cn____while_requiring_very_little_authority_to_communicate_what_it_observesx2ex22x29}Butler W. Lampson. A Note on the Confinement Problem. \textit{Communications of the ACM} 16(10), pp. 613{--}615, 1973. \pseudodoi{doi:\href{https://doi.org/10.1145/362375.362389}{\Snolinkurl{10.1145/362375.362389}}}.     How can a user employ a possibly malicious service
    without allowing it to communicate his private information to others?
    Identifies several ways in which information may be leaked,
    including through the use of shared resources and covert channels.
    A computation may legitimately need sweeping powers of observation
    while requiring very little authority to communicate what it observes.}\end{Autobibentry}

\begin{Autobibentry}\Autobibtarget{\label{t:x28autobib_x22Jochen_LiedtkeA_Persistent_System_in_Real_Usex3a_Experiences_of_the_First_13_YearsIn_Procx2e_Third_International_Workshop_on_Object_Orientation_in_Operating_Systemsx2c_ppx2e_2x2dx2d11x2e_IEEE1993doix3a10x2e1109x2fIWOOOSx2e1993x2e324932Reports_thirteen_years_of_practical_experience_with_orthogonalx5cn________persistence_in_the_Eumel_and_L3_operating_systemsx2ex5cn________Persistence_extends_to_running_processesx2c_including_their_stacksx2cx5cn________program_counters_and_registersx2e_Systemx2dwide_consistent_checkpointsx2cx5cn________called_fixpointsx2c_allow_transparent_recovery_after_power_failurex2cx5cn________without_applicationx2dspecific_persistence_codex2ex22x29}Jochen Liedtke. A Persistent System in Real Use: Experiences of the First 13 Years. In Proc. \textit{Third International Workshop on Object Orientation in Operating Systems}, pp. 2{--}11. IEEE, 1993. \pseudodoi{doi:\href{https://doi.org/10.1109/IWOOOS.1993.324932}{\Snolinkurl{10.1109/IWOOOS.1993.324932}}}. Reports thirteen years of practical experience with orthogonal
        persistence in the \BibtexGroup{Eumel} and \BibtexGroup{L3} operating systems.
        Persistence extends to running processes, including their stacks,
        program counters and registers. System{-}wide consistent checkpoints,
        called fixpoints, allow transparent recovery after power failure,
        without application{-}specific persistence code.}\end{Autobibentry}

\begin{Autobibentry}\Autobibtarget{\label{t:x28autobib_x22Robert_Fx2e_LyerlyPopcorn_Linuxx3a_A_Compiler_and_Runtime_for_Execution_Migration_Between_Heterogeneousx2dISA_ArchitecturesPhD_dissertationx2c_Virginia_Polytechnic_Institute_and_State_University2019httpsx3ax2fx2fvtechworksx2elibx2evtx2eedux2fbitstreamx2fhandlex2f10919x2f100599x2fLyerlyx5fRFx5fDx5f2019x2epdfx5cn____The_Popcorn_Linux_compiler_inserts_migration_points_and_records_where_to_find_live_valuesx2ex5cn____The_runtime_uses_this_information_to_reconstruct_a_threadx2019s_execution_statex5cn____for_a_processor_with_a_different_instruction_setx2ex22x29}Robert F. Lyerly. \BibtexGroup{Popcorn Linux}: A Compiler and Runtime for Execution Migration Between Heterogeneous{-}\BibtexGroup{ISA} Architectures. PhD dissertation, Virginia Polytechnic Institute and State University, 2019. \href{https://vtechworks.lib.vt.edu/bitstream/handle/10919/100599/Lyerly_RF_D_2019.pdf}{\Snolinkurl{https://vtechworks.lib.vt.edu/bitstream/handle/10919/100599/Lyerly_RF_D_2019.pdf}}     The \BibtexGroup{Popcorn Linux} compiler inserts migration points and records where to find live values.
    The runtime uses this information to reconstruct a thread{'}s execution state
    for a processor with a different instruction set.}\end{Autobibentry}

\begin{Autobibentry}\Autobibtarget{\label{t:x28autobib_x22John_McCarthyRecursive_Functions_of_Symbolic_Expressionsx5cn_________and_Their_Computation_by_Machinex2c_Part_ICommunications_of_the_ACM_3x284x29x2c_ppx2e_184x2dx2d1951960doix3a10x2e1145x2f367177x2e367199x5cn____McCarthy_introduces_LISPx2c_a_minimal_language_for_manipulating_symbolic_expressionsx2cx5cn____and_shows_how_naturally_it_lends_itself_to_the_reflection_techniquex5cn____that_Gxf6del_had_introduced_for_logical_systemsx2ex5cn____Where_Gxf6del_had_to_encode_formulas_as_numbersx2cx5cn____Lisp_programs_are_already_symbolic_expressionsx2ex22x29}John McCarthy. Recursive Functions of Symbolic Expressions
         and Their Computation by Machine, Part \BibtexGroup{I}. \textit{Communications of the ACM} 3(4), pp. 184{--}195, 1960. \pseudodoi{doi:\href{https://doi.org/10.1145/367177.367199}{\Snolinkurl{10.1145/367177.367199}}}.     McCarthy introduces \BibtexGroup{LISP}, a minimal language for manipulating symbolic expressions,
    and shows how naturally it lends itself to the reflection technique
    that G\"{o}del had introduced for logical systems.
    Where G\"{o}del had to encode formulas as numbers,
    Lisp programs are already symbolic expressions.}\end{Autobibentry}

\begin{Autobibentry}\Autobibtarget{\label{t:x28autobib_x22Mark_Sx2e_MillerRobust_Compositionx3a_Towards_a_Unified_Approach_to_Access_Control_and_Concurrency_ControlPhD_dissertationx2c_Johns_Hopkins_University2006httpsx3ax2fx2fjscholarshipx2elibraryx2ejhux2eedux2fbitstreamx2fhandlex2f1774x2e2x2f873x2fmarkmx2dthesisx2epdfx5cn____Develops_the_objectx2dcapability_approach_to_composing_mutually_suspicious_programsx2ex5cn____Millerx2019s_Solitaire_game_needs_authority_to_save_a_score_in_a_file_the_user_selectsx2ex5cn____That_need_gives_it_no_claim_on_the_rest_of_the_filesystemx2ex22x29}Mark S. Miller. Robust Composition: Towards a Unified Approach to Access Control and Concurrency Control. PhD dissertation, Johns Hopkins University, 2006. \href{https://jscholarship.library.jhu.edu/bitstream/handle/1774.2/873/markm-thesis.pdf}{\Snolinkurl{https://jscholarship.library.jhu.edu/bitstream/handle/1774.2/873/markm-thesis.pdf}}     Develops the object{-}capability approach to composing mutually suspicious programs.
    Miller{'}s Solitaire game needs authority to save a score in a file the user selects.
    That need gives it no claim on the rest of the filesystem.}\end{Autobibentry}

\begin{Autobibentry}\Autobibtarget{\label{t:x28autobib_x22Mark_Sx2e_Millerx2c_Kax2dPing_Yeex2c_and_Jonathan_ShapiroCapability_Myths_DemolishedJohns_Hopkins_University2003httpsx3ax2fx2fsrlx2ecsx2ejhux2eedux2fpubsx2fSRL2003x2d02x2epdfx5cn____Examines_three_misconceptions_about_capabilitiesx5cn____concerning_their_equivalence_to_access_control_listsx2c_confinement_and_revocationx2ex5cn____Distinguishes_authority_obtained_through_an_explicit_reference_from_ambient_authorityx2ex22x29}Mark S. Miller, Ka{-}Ping Yee, and Jonathan Shapiro. Capability Myths Demolished. Johns Hopkins University, 2003. \href{https://srl.cs.jhu.edu/pubs/SRL2003-02.pdf}{\Snolinkurl{https://srl.cs.jhu.edu/pubs/SRL2003-02.pdf}}     Examines three misconceptions about capabilities
    concerning their equivalence to access control lists, confinement and revocation.
    Distinguishes authority obtained through an explicit reference from ambient authority.}\end{Autobibentry}

\begin{Autobibentry}\Autobibtarget{\label{t:x28autobib_x22Andrew_Cx2e_Myers_and_Barbara_LiskovA_Decentralized_Model_for_Information_Flow_ControlIn_Procx2e_Proceedings_of_the_Sixteenth_ACM_Symposiumx5cn_____________on_Operating_Systems_Principles_x28SOSPx29x2c_ppx2e_129x2dx2d142x2e_ACM1997doix3a10x2e1145x2f268998x2e266669x5cn____A_decentralized_model_in_which_multiple_mutually_distrustful_principalsx5cn____can_independently_impose_restrictions_on_the_dissemination_of_informationx2ex5cn____Labels_on_derived_information_combine_the_restrictions_imposedx5cn____on_its_sourcesx2c_and_suitably_authorized_principals_can_relaxx5cn____their_own_restrictions_through_declassificationx2ex5cn____Particularly_relevant_when_a_service_aggregates_informationx5cn____from_computations_that_must_otherwise_remain_mutually_isolatedx2ex22x29}Andrew C. Myers and Barbara Liskov. A Decentralized Model for Information Flow Control. In Proc. \textit{Proceedings of the Sixteenth ACM Symposium
             on Operating Systems Principles (\BibtexGroup{SOSP})}, pp. 129{--}142. ACM, 1997. \pseudodoi{doi:\href{https://doi.org/10.1145/268998.266669}{\Snolinkurl{10.1145/268998.266669}}}.     A decentralized model in which multiple mutually distrustful principals
    can independently impose restrictions on the dissemination of information.
    Labels on derived information combine the restrictions imposed
    on its sources, and suitably authorized principals can relax
    their own restrictions through declassification.
    Particularly relevant when a service aggregates information
    from computations that must otherwise remain mutually isolated.}\end{Autobibentry}

\begin{Autobibentry}\Autobibtarget{\label{t:x28autobib_x22Marco_Patrignanix2c_Amal_Ahmedx2c_and_Dave_ClarkeFormal_Approaches_to_Secure_Compilationx3a_A_Survey_of_Fully_Abstract_Compilation_and_Related_WorkACM_Computing_Surveys_51x286x292019doix3a10x2e1145x2f3280984x5cn____Surveys_fully_abstract_compilation_and_related_criteriax2ex5cn____In_particularx2c_preservation_of_contextual_equivalence_preventsx5cn____target_contexts_from_making_distinctions_between_implementationsx5cn____that_no_source_context_can_make_between_the_original_programsx2ex22x29}Marco Patrignani, Amal Ahmed, and Dave Clarke. Formal Approaches to Secure Compilation: A Survey of Fully Abstract Compilation and Related Work. \textit{ACM Computing Surveys} 51(6), 2019. \pseudodoi{doi:\href{https://doi.org/10.1145/3280984}{\Snolinkurl{10.1145/3280984}}}.     Surveys fully abstract compilation and related criteria.
    In particular, preservation of contextual equivalence prevents
    target contexts from making distinctions between implementations
    that no source context can make between the original programs.}\end{Autobibentry}

\begin{Autobibentry}\Autobibtarget{\label{t:x28autobib_x22Gordon_Plotkin_and_Matija_PretnarHandlers_of_Algebraic_EffectsIn_Procx2e_European_Symposium_on_Programming2009doix3a10x2e1007x2f978x2d3x2d642x2d00590x2d9x5f7x5cn____Gives_a_semantics_to_handlers_of_algebraic_effectsx2ex5cn____A_computation_can_request_an_operation_while_a_surrounding_handler_supplies_its_meaningx2ex5cn____In_my_terminology_this_illustrates_one_of_the_jobs_of_a_backx2dcomputationx2ex22x29}Gordon Plotkin and Matija Pretnar. Handlers of Algebraic Effects. In Proc. \textit{European Symposium on Programming}, 2009. \pseudodoi{doi:\href{https://doi.org/10.1007/978-3-642-00590-9_7}{\Snolinkurl{10.1007/978-3-642-00590-9_7}}}.     Gives a semantics to handlers of algebraic effects.
    A computation can request an operation while a surrounding handler supplies its meaning.
    In my terminology this illustrates one of the jobs of a back{-}computation.}\end{Autobibentry}

\begin{Autobibentry}\Autobibtarget{\label{t:x28autobib_x22Tahina_Ramananandrox2c_Antoine_Delignatx2dLavaudx2c_Cxe9dric_Fournetx2c_Nikhil_Swamyx2c_Tej_Chajedx2c_Nadim_Kobeissix2c_and_Jonathan_ProtzenkoEverParsex3a_Verified_Secure_Zerox2dCopy_Parsersx5cn_________for_Authenticated_Message_FormatsIn_Procx2e_28th_USENIX_Security_Symposiumx2c_ppx2e_1465x2dx2d1482x2e_USENIX_Association2019httpsx3ax2fx2fwwwx2eusenixx2eorgx2fconferencex2fusenixsecurity19x2fpresentationx2fdelignatx2dlavaudx5cn____Generates_efficient_parsers_and_serializers_together_withx5cn____machinex2dchecked_correctness_guarantees_from_common_descriptionsx5cn____of_binary_message_formatsx2ex5cn____Besides_memory_safety_and_agreement_between_parsing_and_serializationx2cx5cn____the_authors_establish_uniqueness_of_binary_representationsx2cx5cn____an_important_property_when_authenticating_messagesx2ex5cn____An_example_of_how_formal_methods_and_metaprogramming_can_jointlyx5cn____reduce_the_cost_of_securing_communication_boundariesx2ex22x29}Tahina Ramananandro, Antoine Delignat{-}Lavaud, C\'{e}dric Fournet, Nikhil Swamy, Tej Chajed, Nadim Kobeissi, and Jonathan Protzenko. \BibtexGroup{EverParse}: Verified Secure \BibtexGroup{Zero{-}Copy} Parsers
         for Authenticated Message Formats. In Proc. \textit{28th USENIX Security Symposium}, pp. 1465{--}1482. USENIX Association, 2019. \href{https://www.usenix.org/conference/usenixsecurity19/presentation/delignat-lavaud}{\Snolinkurl{https://www.usenix.org/conference/usenixsecurity19/presentation/delignat-lavaud}}     Generates efficient parsers and serializers together with
    machine{-}checked correctness guarantees from common descriptions
    of binary message formats.
    Besides memory safety and agreement between parsing and serialization,
    the authors establish uniqueness of binary representations,
    an important property when authenticating messages.
    An example of how formal methods and metaprogramming can jointly
    reduce the cost of securing communication boundaries.}\end{Autobibentry}

\begin{Autobibentry}\Autobibtarget{\label{t:x28autobib_x22Jonathan_Ax2e_ReesA_Security_Kernel_Based_on_the_Lambdax2dCalculusMIT_Artificial_Intelligence_Laboratoryx2c_AI_Memo_15641996httpsx3ax2fx2fmumblex2enetx2fx7ejarx2fpubsx2fsecureosx2fsecureosx2ehtmlx5cn____In_Scheme_48x2c_an_agentx2019s_evaluation_environment_determines_which_objects_it_can_reachx2ex5cn____Lexical_scope_and_controlled_access_to_referencesx5cn____let_mutually_suspicious_agents_share_a_language_runtimex2ex22x29}Jonathan A. Rees. A Security Kernel Based on the Lambda{-}Calculus. MIT Artificial Intelligence Laboratory, AI Memo 1564, 1996. \href{https://mumble.net/~jar/pubs/secureos/secureos.html}{\Snolinkurl{https://mumble.net/~jar/pubs/secureos/secureos.html}}     In \BibtexGroup{Scheme 48}, an agent{'}s evaluation environment determines which objects it can reach.
    Lexical scope and controlled access to references
    let mutually suspicious agents share a language runtime.}\end{Autobibentry}

\begin{Autobibentry}\Autobibtarget{\label{t:x28autobib_x22Franxe7oisx2dRenxe9_RideauClimbing_Up_the_Semantic_Tower_x2014_at_RuntimeIn_Procx2e_Off_the_Beaten_Track_x28OBT_2018x29x2c_cox2dlocated_with_POPL_20182018httpsx3ax2fx2farxivx2eorgx2fpdfx2f2606x2e04034x5cn____Short_summary_on_firstx2dclass_implementationsx2ex5cn____An_implementation_is_a_partial_functor_from_a_concrete_computation_to_an_abstract_computationx2ex5cn____Soundness_is_functorialityx2ex5cn____Other_desirable_properties_include_completenessx2c_liveness_and_observability_x28of_safe_pointsx29x2ex5cn____A_runtime_reflection_protocol_can_be_extracted_from_proofs_about_firstx2dclass_implementationsx2ex22x29}Fran\c{c}ois{-}Ren\'{e} Rideau. Climbing Up the Semantic Tower {---} at Runtime. In Proc. \textit{Off the Beaten Track (OBT 2018), co{-}located with POPL 2018}, 2018a. \href{https://arxiv.org/pdf/2606.04034}{\Snolinkurl{https://arxiv.org/pdf/2606.04034}}     Short summary on first{-}class implementations.
    An implementation is a partial functor from a concrete computation to an abstract computation.
    Soundness is functoriality.
    Other desirable properties include completeness, liveness and observability (of safe points).
    A runtime reflection protocol can be extracted from proofs about first{-}class implementations.}\end{Autobibentry}

\begin{Autobibentry}\Autobibtarget{\label{t:x28autobib_x22Franxe7oisx2dRenxe9_RideauReconciling_Semantics_and_Reflectionx3a_Formalismsx2c_Protocolsx2c_Applications_and_Architecture2018httpsx3ax2fx2ffarex2etunesx2eorgx2ftmpx2fphdx2fthesisx2epdfx5cn____Unfinished_PhD_thesisx2c_first_written_in_1999x2c_extensively_rewritten_in_2016_and_2017x2ex5cn____Develops_the_theory_of_implementations_summarized_in_the_x201cClimbingx201d_paperx2cx5cn____distinguishes_three_axes_of_reflection_andx5cn____discusses_migration_and_the_architecture_of_backx2dcomputationsx2ex5cnx5cn____While_observability_was_explained_in_x201cClimbingx201dx2cx5cn____the_rest_of_the_thesis_is_unpublishedx2c_and_thereforex5cn____the_present_paper_is_the_first_formal_publication_to_introducex5cn____the_three_axes_of_reflectionx2c_generalized_migrationx2cx5cn____and_the_reflective_architecture_around_backx2dcomputationsx2ex5cnx5cn____The_thesis_introduction_explains_my_careful_choice_for_the_prefixes_replacing_meta_and_basex2cx5cn____and_discusses_alternatives_consideredx2c_some_less_suitable_for_polite_company_than_othersx2ex5cnx22x29}Fran\c{c}ois{-}Ren\'{e} Rideau. Reconciling Semantics and Reflection: Formalisms, Protocols, Applications and Architecture. 2018b. \href{https://fare.tunes.org/tmp/phd/thesis.pdf}{\Snolinkurl{https://fare.tunes.org/tmp/phd/thesis.pdf}}     Unfinished PhD thesis, first written in 1999, extensively rewritten in 2016 and 2017.
    Develops the theory of implementations summarized in the {``}Climbing{''} paper,
    distinguishes three axes of reflection and
    discusses migration and the architecture of back{-}computations.}

    While observability was explained in {``}Climbing{''},
    the rest of the thesis is unpublished, and therefore
    the present paper is the first formal publication to introduce
    the three axes of reflection, generalized migration,
    and the reflective architecture around back{-}computations.

    The thesis introduction explains my careful choice for the prefixes replacing meta and base,
    and discusses alternatives considered, some less suitable for polite company than others.\end{Autobibentry}

\begin{Autobibentry}\Autobibtarget{\label{t:x28autobib_x22Franxe7oisx2dRenxe9_RideauOrthogonal_Persistencex2c_the_Model2024httpsx3ax2fx2fgitx2econsx2eiox2fmightyx2dgerbilsx2fgerbilx2dpersistx2fsrcx2fbranchx2fmasterx2fpersistx2emdx5cn____I_propose_to_replace_the_upsidex2ddown_and_unmodular_transaction_model_of_persistencex5cn____with_generalizations_of_two_familiar_modular_conceptsx2c_atomic_sections_and_memory_barriersx2ex5cn____This_removes_an_important_mismatch_between_the_usual_programming_model_and_orthogonal_persistencex2cx5cn____which_might_explain_why_orthogonal_persistence_failed_to_gain_ground_in_the_pastx2ex5cn____Unpublished_manuscriptx2c_revised_2026x2ex22x29}Fran\c{c}ois{-}Ren\'{e} Rideau. Orthogonal Persistence, the Model. 2024. \href{https://git.cons.io/mighty-gerbils/gerbil-persist/src/branch/master/persist.md}{\Snolinkurl{https://git.cons.io/mighty-gerbils/gerbil-persist/src/branch/master/persist.md}}     I propose to replace the upside{-}down and unmodular transaction model of persistence
    with generalizations of two familiar modular concepts, atomic sections and memory barriers.
    This removes an important mismatch between the usual programming model and orthogonal persistence,
    which might explain why orthogonal persistence failed to gain ground in the past.
    Unpublished manuscript, revised 2026.}\end{Autobibentry}

\begin{Autobibentry}\Autobibtarget{\label{t:x28autobib_x22Franxe7oisx2dRenxe9_RideauTowers_of_Implementations_in_Cubical_Category_TheoryCubical_Agda_library2026httpsx3ax2fx2fgithubx2ecomx2ffarex2ftowersx5cn____Formalizes_implementations_as_spans_of_categoriesx2cx5cn____interpreting_concrete_paths_between_observable_states_as_abstract_pathsx2ex5cn____Proves_sufficient_conditions_for_observability_and_completeness_to_be_preserved_by_compositionx2ex5cn____The_proof_for_observability_also_requires_completeness_of_the_lower_implementationx2ex22x29}Fran\c{c}ois{-}Ren\'{e} Rideau. Towers of Implementations in Cubical Category Theory. \BibtexGroup{Cubical Agda} library, 2026. \href{https://github.com/fare/towers}{\Snolinkurl{https://github.com/fare/towers}}     Formalizes implementations as spans of categories,
    interpreting concrete paths between observable states as abstract paths.
    Proves sufficient conditions for observability and completeness to be preserved by composition.
    The proof for observability also requires completeness of the lower implementation.}\end{Autobibentry}

\begin{Autobibentry}\Autobibtarget{\label{t:x28autobib_x22Franxe7oisx2dRenxe9_Rideau_and_othersThe_TUNES_Project1995httpx3ax2fx2ftunesx2eorgx5cn____My_old_dream_for_changing_how_software_is_developedx2ex5cn____Useful_information_is_mostly_in_the_mailingx2dlist_archives_and_the_wikix2ex22x29}Fran\c{c}ois{-}Ren\'{e} Rideau and others. The \BibtexGroup{TUNES} Project. 1995. \href{http://tunes.org}{\Snolinkurl{http://tunes.org}}     My old dream for changing how software is developed.
    Useful information is mostly in the mailing{-}list archives and the wiki.}\end{Autobibentry}

\begin{Autobibentry}\Autobibtarget{\label{t:x28autobib_x22Franziska_Roesnerx2c_Tadayoshi_Kohnox2c_Alex_Moshchukx2c_Bryan_Parnox2c_Helen_Jx2e_Wangx2c_and_Crispin_CowanUserx2dDriven_Access_Controlx3a_Rethinking_Permission_Granting_in_Modern_Operating_SystemsIn_Procx2e_2012_IEEE_Symposium_on_Security_and_Privacyx2e_IEEE2012doix3a10x2e1109x2fSPx2e2012x2e24x5cn____A_userx2019s_ordinary_interactions_with_trusted_interface_elementsx5cn____can_authorize_access_to_particular_resourcesx2ex5cn____Selecting_a_file_can_designate_the_file_and_grant_access_in_a_single_gesturex2ex22x29}Franziska Roesner, Tadayoshi Kohno, Alex Moshchuk, Bryan Parno, Helen J. Wang, and Crispin Cowan. User{-}Driven Access Control: Rethinking Permission Granting in Modern Operating Systems. In Proc. \textit{2012 IEEE Symposium on Security and Privacy}. IEEE, 2012. \pseudodoi{doi:\href{https://doi.org/10.1109/SP.2012.24}{\Snolinkurl{10.1109/SP.2012.24}}}.     A user{'}s ordinary interactions with trusted interface elements
    can authorize access to particular resources.
    Selecting a file can designate the file and grant access in a single gesture.}\end{Autobibentry}

\begin{Autobibentry}\Autobibtarget{\label{t:x28autobib_x22Joanna_Rutkowska_and_Rafal_WojtczukQubes_OS_ArchitectureInvisible_Things_Labx2c_Version_0x2e32010httpsx3ax2fx2fwwwx2equbesx2dosx2eorgx2fattachmentx2fdocx2farchx2dspecx2d0x2e3x2epdfx5cn____Describes_a_securityx2doriented_operating_system_using_hardwarex5cn____virtualization_to_isolate_mutually_distrustful_applicationsx5cn____into_separate_security_domainsx2c_with_a_privileged_administrativex5cn____domain_controlling_their_execution_and_mediating_user_interactionx2ex5cn____An_example_of_separating_control_planes_using_conventionalx5cn____virtualization_technologyx2ex22x29}Joanna Rutkowska and Rafal Wojtczuk. \BibtexGroup{Qubes OS} Architecture. Invisible Things Lab, Version 0.3, 2010. \href{https://www.qubes-os.org/attachment/doc/arch-spec-0.3.pdf}{\Snolinkurl{https://www.qubes-os.org/attachment/doc/arch-spec-0.3.pdf}}     Describes a security{-}oriented operating system using hardware
    virtualization to isolate mutually distrustful applications
    into separate security domains, with a privileged administrative
    domain controlling their execution and mediating user interaction.
    An example of separating control planes using conventional
    virtualization technology.}\end{Autobibentry}

\begin{Autobibentry}\Autobibtarget{\label{t:x28autobib_x22Jerome_Hx2e_SaltzerThe_x201cPrinciple_of_Least_Privilegex201d_and_MulticsMassachusetts_Institute_of_Technologyx2c_Project_MACx2c_CSRx2dRFC_351973httpsx3ax2fx2fwebx2emitx2eedux2fSaltzerx2fwwwx2fpublicationsx2frfcx2fcsrx2drfcx2d035x2epdfx5cn____An_early_explicit_statement_of_the_principle_of_least_privilegex2cx5cn____in_the_context_of_the_Multics_protection_systemx2c_which_Saltzer_credits_to_David_Jx2e_Edwardsx2ex5cn____It_predates_Saltzer_and_Schroederx2019s_influential_1975_presentation_of_least_privilegex5cn____as_one_of_the_fundamental_design_principles_for_protection_systemsx2ex5cn____The_principle_was_later_generalized_as_the_Principle_of_Least_Authorityx5cn____x28POLAx29_in_capabilityx2dsecurity_literaturex2ex5cn__x22x29}Jerome H. Saltzer. The {``}Principle of Least Privilege{''} and Multics. Massachusetts Institute of Technology, Project MAC, CSR{-}RFC 35, 1973. \href{https://web.mit.edu/Saltzer/www/publications/rfc/csr-rfc-035.pdf}{\Snolinkurl{https://web.mit.edu/Saltzer/www/publications/rfc/csr-rfc-035.pdf}}     An early explicit statement of the principle of least privilege,
    in the context of the Multics protection system, which Saltzer credits to David J. Edwards.
    It predates Saltzer and Schroeder{'}s influential 1975 presentation of least privilege
    as one of the fundamental design principles for protection systems.
    The principle was later generalized as the Principle of Least Authority
    (POLA) in capability{-}security literature.}\end{Autobibentry}

\begin{Autobibentry}\Autobibtarget{\label{t:x28autobib_x22Brian_Cantwell_SmithReflection_and_Semantics_in_LispIn_Procx2e_Proceedings_of_the_11th_ACM_SIGACTx2dSIGPLAN_Symposium_on_Principles_of_Programming_Languagesx2c_ppx2e_23x2dx2d35x2e_ACM1984doix3a10x2e1145x2f800017x2e800513x5cn____In_3x2dLispx2c_a_reflective_procedure_can_examine_the_expression_being_evaluatedx2c_its_environmentx5cn____and_its_continuationx2e_The_evaluator_itself_is_written_in_the_language_whose_semantics_it_definesx2ex5cn__x22x29}Brian Cantwell Smith. Reflection and Semantics in \BibtexGroup{Lisp}. In Proc. \textit{Proceedings of the 11th ACM SIGACT{-}SIGPLAN Symposium on Principles of Programming Languages}, pp. 23{--}35. ACM, 1984. \pseudodoi{doi:\href{https://doi.org/10.1145/800017.800513}{\Snolinkurl{10.1145/800017.800513}}}.     In \BibtexGroup{3{-}Lisp}, a reflective procedure can examine the expression being evaluated, its environment
    and its continuation. The evaluator itself is written in the language whose semantics it defines.}\end{Autobibentry}

\begin{Autobibentry}\Autobibtarget{\label{t:x28autobib_x22Ken_ThompsonReflections_on_Trusting_TrustCommunications_of_the_ACM_27x288x29x2c_ppx2e_761x2dx2d7631984doix3a10x2e1145x2f358198x2e358210x5cn____In_his_Turing_Award_lecturex2c_Thompson_describes_how_a_malicious_compilerx5cn____can_perpetuate_its_own_corruption_across_successive_recompilationsx2cx5cn____even_after_all_traces_of_the_corruption_have_been_removed_from_the_source_codex2ex5cn____In_my_terminologyx2c_a_malicious_antex2dprogram_can_compromisex5cn____an_otherwise_trustworthy_postx2dprogramx2ex5cn____The_integrity_of_a_computation_may_similarly_depend_onx5cn____its_hypox2dprograms_and_backx2dprogramsx2ex22x29}Ken Thompson. Reflections on Trusting Trust. \textit{Communications of the ACM} 27(8), pp. 761{--}763, 1984. \pseudodoi{doi:\href{https://doi.org/10.1145/358198.358210}{\Snolinkurl{10.1145/358198.358210}}}.     In his Turing Award lecture, Thompson describes how a malicious compiler
    can perpetuate its own corruption across successive recompilations,
    even after all traces of the corruption have been removed from the source code.
    In my terminology, a malicious ante{-}program can compromise
    an otherwise trustworthy post{-}program.
    The integrity of a computation may similarly depend on
    its hypo{-}programs and back{-}programs.}\end{Autobibentry}

\begin{Autobibentry}\Autobibtarget{\label{t:x28autobib_x22Andrea_Vezzosix2c_Anders_Mxf6rtbergx2c_and_Andreas_AbelCubical_Agdax3a_A_Dependently_Typed_Programming_Language_with_Univalence_and_Higher_Inductive_TypesProceedings_of_the_ACM_on_Programming_Languages_3x28ICFPx292019doix3a10x2e1145x2f3341691x5cn____Gives_univalence_computational_content_in_Cubical_Agdax2ex5cn____Given_an_equivalence_between_typesx2c_one_can_obtainx5cn____a_path_along_which_to_transport_data_and_proofsx2ex5cn____Higher_inductive_types_also_admit_path_constructorsx2ex22x29}Andrea Vezzosi, Anders M\"{o}rtberg, and Andreas Abel. \BibtexGroup{Cubical Agda}: A Dependently Typed Programming Language with Univalence and Higher Inductive Types. \textit{Proceedings of the ACM on Programming Languages} 3(ICFP), 2019. \pseudodoi{doi:\href{https://doi.org/10.1145/3341691}{\Snolinkurl{10.1145/3341691}}}.     Gives univalence computational content in \BibtexGroup{Cubical Agda}.
    Given an equivalence between types, one can obtain
    a path along which to transport data and proofs.
    Higher inductive types also admit path constructors.}\end{Autobibentry}

\begin{Autobibentry}\Autobibtarget{\label{t:x28autobib_x22Mitchell_Wand_and_Daniel_Px2e_FriedmanThe_Mystery_of_the_Tower_Revealedx3a_A_Nonreflective_Description_of_the_Reflective_TowerLisp_and_Symbolic_Computation_1x281x29x2c_ppx2e_11x2dx2d371988doix3a10x2e1007x2fBF01806174x5cn____Gives_a_nonreflective_semantics_for_a_conceptually_infinite_tower_of_interpretersx2ex5cn____The_trick_is_to_only_represent_as_much_of_the_tower_as_the_computation_demandsx2ex22x29}Mitchell Wand and Daniel P. Friedman. The Mystery of the Tower Revealed: A Nonreflective Description of the Reflective Tower. \textit{Lisp and Symbolic Computation} 1(1), pp. 11{--}37, 1988. \pseudodoi{doi:\href{https://doi.org/10.1007/BF01806174}{\Snolinkurl{10.1007/BF01806174}}}.     Gives a nonreflective semantics for a conceptually infinite tower of interpreters.
    The trick is to only represent as much of the tower as the computation demands.}\end{Autobibentry}

\begin{Autobibentry}\Autobibtarget{\label{t:x28autobib_x22Yasuhiko_YokoteThe_Apertos_Reflective_Operating_Systemx3a_The_Concept_and_Its_ImplementationIn_Procx2e_Proceedings_of_the_Seventh_Annual_Conference_on_Objectx2dOriented_Programming_Systemsx2c_Languagesx2c_and_Applicationsx2c_ppx2e_414x2dx2d434x2e_ACM1992doix3a10x2e1145x2f141937x2e141970Section_2x2e3_defines_object_migration_as_a_change_of_metaspacex2ex5cn____An_object_can_thus_change_the_services_governing_its_executionx2ex5cn____Section_3x2e2x2e2_distinguishes_a_change_of_metaspacex5cn____from_the_physical_transfer_of_the_objectx2019s_contentsx2ex22x29}Yasuhiko Yokote. The \BibtexGroup{Apertos} Reflective Operating System: The Concept and Its Implementation. In Proc. \textit{Proceedings of the Seventh Annual Conference on Object{-}Oriented Programming Systems, Languages, and Applications}, pp. 414{--}434. ACM, 1992. \pseudodoi{doi:\href{https://doi.org/10.1145/141937.141970}{\Snolinkurl{10.1145/141937.141970}}}. Section 2.3 defines object migration as a change of metaspace.
    An object can thus change the services governing its execution.
    Section 3.2.2 distinguishes a change of metaspace
    from the physical transfer of the object{'}s contents.}\end{Autobibentry}\end{SingleColumn}\end{AutoBibliography}

\postDoc
\end{document}